\documentclass[letterpaper]{article} % DO NOT CHANGE THIS
\let\SavedAddContentsLine\addcontentsline
\usepackage{aaai2027}  % DO NOT CHANGE THIS

\usepackage[hyphens]{url}  % DO NOT CHANGE THIS
\usepackage{graphicx} % DO NOT CHANGE THIS
\usepackage{natbib}  % DO NOT CHANGE THIS AND DO NOT ADD ANY OPTIONS TO IT
\usepackage{caption} % DO NOT CHANGE THIS AND DO NOT ADD ANY OPTIONS TO IT
\usepackage{algorithm}
\usepackage{algorithmic}
\usepackage{multirow} % added
\usepackage{booktabs}
\usepackage{amsmath}
\usepackage{amssymb}
\usepackage{amsthm}
\usepackage{bm}

\def \Pb {\mathbb{P}}
\def \Eb {\mathbb{E}}

\def \q {\mathrm{Quantile}}

\def \ical {\mathcal{I}_{\mathrm{cal}}}
\def \itra {\mathcal{I}_{\mathrm{tra}}}
\def \ncal {n_{\mathrm{cal}}}

\def \mis {\mathrm{mis}}
\def \obs {\mathrm{obs}}
\def \tra {\mathrm{tra}}
\def \cal {\mathrm{cal}}
\def \imis {\mathcal I_{\mis}}
\def \iobs {\mathcal I_{\obs}}

\def \Nmis {N_{\rm mis}}
\def \Nobs {N_{\rm obs}}
\def \nsub {n_{\mathrm{sub}}}

\def \amis {\mathcal A_{T, r}^\mis}
\def \asub {\alpha_{\mathrm{sub}}}

\newcommand{\iid}{\stackrel{\mathrm{iid}}{\sim}}
\DeclareMathOperator*{\argmin}{arg\,min}

\theoremstyle{plain}
\newtheorem{thm}{Theorem}

\theoremstyle{definition}

\title{Conformalized Projection Intervals for Downstream Functionals of Partially Observed Matrices}
\author{Chihoon Lee, Kyoowon Kim, Sungkyu Jung}
\affiliations{
    Department of Statistics, Seoul National University\\
    \{chihuni0922, kwkim1224, sungkyu\}@snu.ac.kr
}

\theoremstyle{plain}
\newtheorem{theorem}{Theorem}[section]
\newtheorem{apxlemma}[theorem]{Lemma}
\newtheorem{apxthm}[theorem]{Theorem}
\newtheorem{apxprop}[theorem]{Proposition}
\def\itmis{\mathcal I_{T, \mis}}
\newcommand{\indep}{\mathrel{\perp\!\!\!\perp}}

\begin{document}

\maketitle

%TL;DR
%We introduce MFCP, the first distribution-free framework for constructing confidence intervals for downstream functionals of partially observed matrices, with validity guarantees.

\begin{abstract}
In many applications involving partially observed matrices, matrix completion is often an intermediate step, while the ultimate goal is inference on downstream functionals, such as differences in mean ratings across user groups in recommender systems.
However, most existing methods focus on matrix completion itself and are extremely sensitive to model misspecification.
Moving beyond matrix completion, we propose Matrix Functional Conformal Projection (MFCP), the first distribution-free framework for constructing confidence intervals for \(T(X)\), where \(T\) is a general downstream functional of the unknown complete matrix \(X\).
MFCP obtains such intervals by projecting a joint confidence region for the missing entries through \(T\).
We develop MFCP-Full for small missing fractions and MFCP-Maj, a scalable randomized majority-vote method, for moderate missing fractions, and establish validity guarantees up to observation-probability estimation error.
We also develop functional-adapted nonconformity scores to improve interval efficiency.
Empirical results on synthetic and real data show that MFCP is robust to model misspecification and, for linear functionals, achieves performance comparable to model-based methods when the model is correctly specified.
\end{abstract}

% \begin{abstract}
% For partially observed matrices, most existing work focuses on completing the missing entries.
% In many applications, however, the resulting matrix estimate is used for downstream analysis, such as comparing mean ratings across user groups in recommender systems.
% Motivated by this, we construct confidence intervals for a downstream functional \(T(X)\) of the unknown complete matrix \(X\).
% We propose Matrix Functional Conformal Projection (MFCP), a framework that constructs a joint confidence region for missing entries and projects it through \(T\) to obtain a confidence interval for \(T(X)\).
% We develop MFCP-Full for small missing fractions and MFCP-Maj, a scalable randomized majority-vote method, for moderate missing fractions.
% We also develop functional-adapted nonconformity scores that incorporate information about \(T\) to improve interval efficiency.
% MFCP provides finite-sample coverage guarantees up to observation-probability estimation error.
% Empirical results on synthetic and real data show that MFCP maintains valid coverage under model misspecification, whereas model-based methods can fail to provide valid confidence intervals.
% \end{abstract}

\begin{links}
    \link{Code}{https://github.com/chihoonlee-snu/MFCP}
\end{links}

\section{Introduction}

Partially observed data matrices are ubiquitous in modern data analysis, appearing in recommender systems~\citep{rennie2005fast}, gene--disease association analysis~\citep{natarajan2014inductive}, panel-data causal inference~\citep{amjad2018robust,athey2021matrix,bai2021matrix}, and fairness auditing with missing data~\citep{zhang2021assessing}.
Although matrix completion has been widely studied for estimating unobserved entries~\citep{candes2010matrix,keshavan2010matrix,jain2013low}, the completed matrix is often only an intermediate output used to form recommendation summaries, prioritize candidate associations, or estimate counterfactual outcomes and causal effects.
Accordingly, the inferential target is frequently not an individual missing entry, but a complete-data quantity \(T(X)\), where \(T\) is a downstream functional of the unknown complete matrix \(X\).
Our goal is to construct a valid confidence interval for \(T(X)\) while accounting for uncertainty from unobserved entries.

Constructing such an interval requires quantifying how uncertainty in the missing entries propagates to \(T(X)\).
However, most matrix completion methods are developed primarily for estimation, and uncertainty quantification for matrix completion remains underexplored.
Existing uncertainty guarantees, when available, typically rely on asymptotic normality under assumptions such as low-rank structure, incoherence, or Gaussian noise~\citep{chen2019inference, chen2020noisy}.
Recently, some works have focused on inference for specific downstream functionals, such as linear forms~\citep{xia2021statistical} and causal estimands~\citep{agarwal2023causal,choi2024inference}, but they also rely on strong assumptions.
This raises a natural question: Can we construct valid confidence intervals for a general downstream functional \(T(X)\) that are agnostic to both the choice of matrix completion algorithm and its model assumptions?

To address this question, we build on the conformal prediction (CP) framework, which offers a model-agnostic approach to distribution-free uncertainty quantification~\citep{vovk2005algorithmic}.
For partially observed matrices, conformalized matrix completion (CMC) constructs confidence intervals for missing entries using a black-box completion algorithm and provides an average entrywise coverage guarantee~\citep{gui2023conformalized}.
Recent work extends this idea to joint inference for structured subsets of missing entries, but provides only average joint coverage across such subsets~\citep{liang2026structured}.
In contrast, constructing a valid confidence interval for \(T(X)\) generally requires a joint confidence region for all missing entries on which \(T(X)\) depends, which neither approach provides.

In this work, we propose Matrix Functional Conformal Projection (MFCP), the first distribution-free framework for constructing valid confidence intervals for downstream functionals of partially observed matrices.
We treat the unknown complete matrix \(X\) as fixed, use a black-box matrix completion algorithm to obtain fitted values \(\widehat X_{ij}\) and uncertainty estimates \(\widehat s_{ij}\), and separately estimate the observation probabilities \(\widehat p_{ij}\).
Using these quantities, MFCP applies a subset-wise extension of CMC to construct a joint confidence region for what we call the \(T\)-relevant missing entries, namely, the missing entries involved in computing \(T(X)\).
We then project this region through \(T\) to obtain a confidence interval for \(T(X)\).
Importantly, the validity of MFCP does not depend on the choice of matrix completion method.

Theoretically, MFCP applies to any real-valued functional \(T\).
In practice, however, the optimization required in the projection step is the main computational bottleneck.
This optimization can become demanding when the number of \(T\)-relevant missing entries is large or \(T\) is complex.
In the main paper, we therefore focus on representative linear and quadratic functionals for which this projection is relatively tractable.
When the number of \(T\)-relevant missing entries is small, MFCP can also be computationally feasible for more demanding functionals.
Appendix~D discusses such examples, including regression-based and spectral functionals, as well as a possible extension to vector-valued functionals.

Our main contributions are summarized as follows.
\begin{itemize}
    \item We propose MFCP, the first distribution-free framework for constructing valid confidence intervals for downstream functionals of partially observed matrices.

    % \item To construct these intervals, we apply \(T\)-relevant subset-wise CMC to obtain a joint confidence region for all \(T\)-relevant missing entries and project it through \(T\).

    \item We introduce MFCP-Full for small missing fractions and MFCP-Maj for moderate missing fractions, both with distribution-free validity guarantees that are agnostic to the choice of matrix completion algorithm.

    \item We develop nonconformity scores adapted to the functional \(T\) to yield shorter confidence intervals for \(T(X)\).
\end{itemize}

\section{Related Work}

Conformal prediction (CP) is a distribution-free, model-agnostic framework for converting a predictive model into a set-valued predictor with finite-sample validity under exchangeability~\citep{vovk2005algorithmic}.
In practice, split CP is widely used for computational efficiency by separating model fitting from calibration~\citep{papadopoulos2002inductive,lei18distribution}.
Recent work has extended CP beyond exchangeability, including weighted CP (WCP), which accounts for covariate shift~\citep{wcp}.

Conformal methods have also been developed specifically for matrix completion.
Conformalized matrix completion (CMC) targets uncertainty quantification for missing entries in partially observed matrices, wrapping arbitrary matrix completion algorithms with average entrywise coverage guarantees~\citep{gui2023conformalized}.
\citet{liang2026structured} extend CMC to structured subsets of missing entries, providing average joint coverage across such subsets.
Such coverage does not generally ensure joint coverage of \(T\)-relevant missing entries required for valid projection.
Building on CMC, we construct a joint region for these entries and project it through \(T\) to obtain a confidence interval for \(T(X)\).

More broadly, matrix completion has been extensively studied under low-rank structural assumptions, using convex relaxation methods of rank~\citep{candes2010matrix,candestao2010power,negahban2012restricted,chen2020noisy} and nonconvex optimization methods~\citep{keshavan2010matrix,jain2013low,sun2016guaranteed}.
Existing uncertainty quantification methods include entrywise confidence intervals and distributional approximations for missing entries~\citep{chen2019inference,farias2022uncertainty}.
Beyond entrywise inference, \citet{cai2016geometric} and \citet{xia2021statistical} construct asymptotic confidence intervals for linear forms, while \citet{choi2024inference} and \citet{agarwal2023causal} focus on treatment effects and other causal estimands.
These approaches target specific functionals and rely on structural and noise-model assumptions.
In contrast, we treat matrix completion as a black box and provide distribution-free validity for general downstream functionals \(T(X)\), without requiring the completion model to be correctly specified.

\section{Problem Setup and Preliminaries}

\paragraph{Notation and Setup.}
Let \(X \in \mathbb R^{n \times m}\) be the fixed complete data matrix, with known entrywise bounds
\begin{equation} \label{eqn:det-bound}
    \ell_{ij} \le X_{ij} \le u_{ij}, \quad \forall (i,j)\in[n]\times[m].
\end{equation}
Such bounds arise in many applications such as bounded rating matrices and normalized measurements.
Let \(A\in\{0,1\}^{n\times m}\) be the observation indicator matrix, where \(A_{ij}=1\) if and only if \(X_{ij}\) is observed.
Following \citet{gui2023conformalized}, we assume that the entries of \(A\) are independent, with \(A_{ij}\sim\mathrm{Bernoulli}(p_{ij})\).
Thus, the data-generating randomness comes only from the missingness pattern \(A\), while \(X\) is fixed throughout.
Define the observed random index set as \(\iobs:=\{(i,j)\in[n]\times[m]:A_{ij}=1\}\), and let \(\imis:=([n]\times[m])\setminus\iobs\) be the missing random index set.
For any \(Z\in\mathbb R^{n\times m}\) and any \(\mathcal S \subseteq [n] \times [m]\), let \(Z_{\mathcal S} := (Z_{ij})_{(i,j)\in\mathcal S}\) denote the entries of \(Z\) indexed by \(\mathcal S\).

Let \(T(X)\in\mathbb R\) denote a downstream functional of $X$ and let \(\mathcal I_T \subseteq [n]\times[m]\) denote the set of entries on which \(T\) depends, referred to as the \(T\)-relevant entries.
For example, if \(T(X)\) is a mean difference between two groups, then \(\mathcal I_T\) consists of the entries associated with those groups.
Let \(\mathcal I_{T,\obs} := \mathcal I_T \cap \iobs\) and \(\mathcal I_{T,\mis} := \mathcal I_T \cap \imis\) denote the \(T\)-relevant observed and missing index sets, respectively.
For any \(Z \in \mathbb R^{n \times m}\), write \(Z_{T,\obs}:=Z_{\mathcal I_{T,\obs}}\), \(Z_{T,\mis}:=Z_{\mathcal I_{T,\mis}}\), \(Z_\obs := Z_{\iobs}\), and \(Z_\mis := Z_{\imis}\).
Given a target miscoverage level \(\alpha\in(0,1)\), our goal is to construct a confidence interval \(\widehat C_T(X_\obs)\) for \(T(X)\) based on \(X_\obs\) such that
\begin{equation} \label{eqn:objective}
    \Pb\left(T(X)\in\widehat C_T(X_\obs)\right)\ge 1-\alpha.
\end{equation}

%Let \(\widehat X \in \mathbb R^{n \times m}\) be a fitted matrix obtained from a black-box matrix completion algorithm.

\paragraph{Projection principle.}
A useful route is to first quantify joint uncertainty over the \(T\)-relevant missing entries and then project this uncertainty through \(T\).
Suppose we have a joint confidence region \(\widehat C_{T, \mis}(X_\obs)\) for \(X_{T, \mis}\) satisfying
\begin{equation} \label{eqn:joint-conf}
    \Pb\left(X_{T, \mis}\in\widehat C_{T, \mis}(X_\obs)\right)\ge 1-\alpha.
\end{equation}
Define the projection operator \(\operatorname{Proj}_T\) as
\begin{equation} \label{eqn:projection}
    \operatorname{Proj}_T(\mathcal R):=
    \left[
    \inf_{Z\in\mathcal R}T(Z),
    \sup_{Z\in\mathcal R}T(Z)
    \right], \ \ \forall \mathcal R \subseteq \mathbb R^{n \times m}.
\end{equation}
Equivalently, \(\operatorname{Proj}_T(\mathcal R)\) is the interval spanned by \(T(Z)\) over candidate completions \(Z\in\mathcal R\).
Computing \(\operatorname{Proj}_T(\mathcal R)\) amounts to solving two endpoint optimizations over \(\mathcal R\).
For the induced region \(\mathcal R_T(X_\obs):=\{Z\in\mathbb R^{n\times m}:Z_{\obs}=X_{\obs},\ Z_{T, \mis}\in\widehat C_{T, \mis}(X_\obs)\}\), let \(\widehat C_T(X_\obs) = \operatorname{Proj}_T(\mathcal R_T(X_\obs))\).
Then \eqref{eqn:objective} directly follows from \eqref{eqn:joint-conf}.
Thus, it remains to construct a joint confidence region for \(X_{T, \mis}\).

\subsection{Conformalized Matrix Completion}

Conformalized matrix completion (CMC)~\citep{gui2023conformalized} serves as the building block for constructing joint confidence regions for \(X_{T,\mis}\).
Given \(X_\obs\) and $\iobs$, CMC constructs entrywise confidence intervals \(\widehat C_{ij}(X_\obs)\) for all missing entries \(X_{ij}\), \((i,j)\in\imis\), and provides a guarantee in expectation for the average coverage rate defined as
\begin{equation} \label{eqn:avgcov}
    \texttt{AvgCov}(\widehat C, \iobs) := \frac{1}{|\imis|} \sum_{(i, j) \in \imis} \mathbf 1\{X_{ij} \in \widehat C_{ij}(X_\obs)\}.
\end{equation}

CMC uses a black-box matrix completion algorithm to obtain point estimates \(\widehat X_{ij}\) together with corresponding uncertainty estimates \(\widehat s_{ij}\), which define calibration nonconformity scores \(R_{ij}=|X_{ij}-\widehat X_{ij}|/\widehat s_{ij}\).
The observation probabilities \(\widehat p_{ij}\) are estimated by a separate procedure and used to define conformal weights.
CMC then computes a weighted conformal quantile of the calibration scores and forms entrywise intervals around \(\widehat X_{ij}\) for \((i,j)\in\imis\).
Importantly, CMC is model-agnostic with respect to the matrix completion algorithm: the completion method affects interval efficiency through \(\widehat X_{ij}\) and \(\widehat s_{ij}\), but the validity guarantee does not rely on the completion model being correctly specified.

However, because CMC controls only average entrywise coverage, it does not provide joint coverage over \(X_{T,\mis}\) and thus cannot be directly projected through \(T\).

\section{Methods}

The proposed MFCP framework addresses this limitation in two stages.
First, we construct subset-wise confidence regions for subsets of \(T\)-relevant missing entries.
Second, we assemble these subset-wise regions into a joint confidence region for \(X_{T,\mis}\) and project it through \(T\).
Let \(N_{T, \rm obs}:=|\mathcal I_{T, \obs}|\) and \(N_{T, \rm mis}:=|\mathcal I_{T, \mis}|\). 
For \(1\le r\le N_{T, \rm mis}\), let \(\amis:=\{\mathcal S\subseteq\mathcal I_{T, \mis}:|\mathcal S|=r\}\) denote the collection of all size-\(r\) subsets of \(T\)-relevant missing entries.

\subsection{\(T\)-Relevant Subset-Wise Conformalized Matrix Completion}

We extend entrywise CMC to \(T\)-relevant subset-wise CMC by treating subsets of entries as calibration and test units.
For \(\mathcal S \subset [n] \times [m]\) with \(|\mathcal S|=r\), let \(\rho_{\mathcal S}(z \, ; \widehat X, \widehat s)\in\mathbb R\) denote a nonconformity score for \(\mathcal S\), where smaller values indicate that \(z \in \mathbb R^r\) is more consistent with \(\widehat X_{\mathcal S}\).
The choice of \(\rho_{\mathcal S}\) affects the efficiency of the resulting confidence region; possible choices are discussed in Section~\ref{sec:score}.
Given \(X_\obs\) and \(\iobs\), our goal is to construct subset-wise confidence regions \(\widehat C_{\mathcal S}(X_\obs)\) for \(X_{\mathcal S}\), for all \(\mathcal S \in \amis\).
Analogously to \eqref{eqn:avgcov}, for any candidate matrix \(Z \in \mathbb R^{n \times m}\), define
\begin{equation} \label{eqn:subset-avgcov}
    H_{T, r}(Z; \widehat C, \iobs) := \frac{1}{|\amis|} \sum_{\mathcal S \in \amis} \mathbf 1\{Z_{\mathcal S} \in \widehat C_{\mathcal S}(X_\obs)\}.
\end{equation}
Evaluating \eqref{eqn:subset-avgcov} at the true unknown complete matrix \(X\) gives the proportion of \(T\)-relevant missing subsets of size $r$ covered by their corresponding confidence regions.
Note that \eqref{eqn:avgcov} coincides with \(H_{T,1}(X;\widehat C,\iobs)\) when \(\mathcal I_T=[n]\times[m]\).
% We then state the subset-wise CMC guarantee in expectation for \(H_{T,r}(X;\widehat C,\iobs)\), obtained by evaluating \eqref{eqn:subset-avgcov} at the true unknown complete matrix \(X\).
% Note that \eqref{eqn:avgcov} coincides with \(H_{T,1}(X;\widehat C,\iobs)\) when \(\mathcal I_T=[n]\times[m]\).

\begin{algorithm}[t]
\caption{\(T\)-Relevant Subset-Wise CMC}
\label{alg:subset-cmc}
\textbf{Input}: Observed entries \(X_\obs\), observed indices \(\iobs\), \(T\)-relevant index set \(\mathcal I_T\), subset size \(r\), miscoverage level \(\alpha_{\rm sub} \in (0, 1)\), score \(\rho_{\mathcal S}\), data splitting proportion \(c \in (0, 1)\).\\
\textbf{Output}: Regions for all \(\mathcal S\in\amis\).
\begin{algorithmic}[1]
\STATE Set \(n_{\rm cal}:=\lfloor cN_{T, \rm obs}/r\rfloor\). Sample disjoint calibration subsets \(\mathcal S_1,\ldots,\mathcal S_{n_{\rm cal}}\) from \(\mathcal I_{T, \obs}\), each of size \(r\), uniformly without replacement, and let \(\ical := \cup_{\ell=1}^{\ncal} \mathcal S_\ell\).
\STATE Set the training index set as \(\mathcal I_{\tra} := \iobs \setminus \ical\).
\STATE Estimate \(\widehat X_{ij}\), \(\widehat s_{ij}\), and \(\widehat p_{ij}\) from \(X_{\itra}\) for all \((i,j)\).
\STATE Compute \(R_\ell=\rho_{\mathcal S_\ell}(X_{\mathcal S_\ell};\widehat X,\widehat s)\) for \(\ell=1,\ldots,n_{\rm cal}\).
\STATE For any subset \(\mathcal S'\), define \(\widehat h_{\mathcal S'}:=\prod_{(i,j)\in\mathcal S'}\frac{1-\widehat p_{ij}}{\widehat p_{ij}}\).
\FOR{each test subset \(\mathcal S\in\amis\)}
    \STATE Set calibration weights \(\widehat w_\ell=\frac{\widehat h_{\mathcal S_\ell}}{\sum_{\ell'=1}^{n_{\rm cal}}\widehat h_{\mathcal S_{\ell'}}+\widehat h_{\mathcal S}}\), \(\ell=1,\ldots,\ncal\), and test weight \(\widehat w_{\mathcal S}=\frac{\widehat h_{\mathcal S}}{\sum_{\ell'=1}^{n_{\rm cal}}\widehat h_{\mathcal S_{\ell'}}+\widehat h_{\mathcal S}}\).
    \STATE Set \(\widehat q_{\mathcal S}=\q_{1-\alpha_{\rm sub}}\left(\sum_{\ell=1}^{n_{\rm cal}}\widehat w_\ell\delta_{R_\ell}+\widehat w_{\mathcal S}\delta_{+\infty}\right)\).
    \STATE Construct
    \[
    \widehat C_{\mathcal S}(X_\obs):=
    \left\{z\in\mathbb R^r:
    \rho_{\mathcal S}(z;\widehat X,\widehat s)
    \le \widehat q_{\mathcal S}\right\}.
    \]
\ENDFOR
\STATE \textbf{return} \(\{\widehat C_{\mathcal S}(X_\obs):\mathcal S\in\amis\}\).
\end{algorithmic}
\end{algorithm}

% \STATE For each subset \(\mathcal S'\), define \(\widehat h_{\mathcal S'}:=\prod_{(i,j)\in\mathcal S'}\frac{1-\widehat p_{ij}}{\widehat p_{ij}}\).
% \STATE For each test subset \(\mathcal S\in\amis\), compute the calibration weights \(\widehat w_\ell=\frac{\widehat h_{\mathcal S_\ell}}{\sum_{\ell'=1}^{n_{\rm cal}}\widehat h_{\mathcal S_{\ell'}}+\widehat h_{\mathcal S}}\) for \(\ell=1,\ldots,\ncal\), and the test weight \(\widehat w_{\mathcal S}=\frac{\widehat h_{\mathcal S}}{\sum_{\ell'=1}^{n_{\rm cal}}\widehat h_{\mathcal S_{\ell'}}+\widehat h_{\mathcal S}}\).
% \STATE Set \(\widehat q_{\mathcal S}=\q_{1-\alpha_{\rm sub}}(\sum_{\ell=1}^{n_{\rm cal}}\widehat w_\ell\delta_{R_\ell}+\widehat w_{\mathcal S}\delta_{+\infty})\).
% \STATE For each \(\mathcal S\in\amis\), output
% \[
% \widehat C_{\mathcal S}(X_\obs):=\left\{z \in \mathbb R^r :\rho_{\mathcal S}(z;\widehat X,\widehat s)\le \widehat q_{\mathcal S}\right\}.
% \]

Algorithm~\ref{alg:subset-cmc} presents the construction of the subset-wise CMC regions.
To ensure subset-level weighted exchangeability, the calibration subsets \(\mathcal S_1,\dots,\mathcal S_{n_\cal}\) are sampled from \(\mathcal I_{T, \obs}\) to be mutually disjoint.
Define \(\mathcal A_{\rm cal}:=\{\mathcal S_1,\ldots,\mathcal S_{n_{\rm cal}}\}\).
For the random test subset \(\mathcal S^*\mid\iobs\sim{\rm Unif}(\amis)\), the collection \(\mathcal A_{\rm cal} \cup \{\mathcal S^*\}\) satisfies weighted exchangeability, conditional on \(\itra\) and \(N_{T, \obs}\).
This yields the following guarantee, which extends Theorem~3.2 of \citet{gui2023conformalized} to subsets of missing entries; its proof is provided in Appendix~A.1.

\begin{thm}[Average Subset-Wise Coverage Guarantee]
\label{thm:subset-cmc}
For each subset $\mathcal S \subset [n] \times [m]$, define \(h_{\mathcal S}:=\prod_{(i,j)\in \mathcal S} \frac{1-p_{ij}}{p_{ij}}\) and \(\widehat h_{\mathcal S}:=\prod_{(i,j)\in \mathcal S}\frac{1-\widehat p_{ij}}{\widehat p_{ij}}\).
Then, for the estimation gap term
\begin{equation} \label{eqn:delta-r}
    \Delta_{T, r}:=
    \frac12\sum_{\mathcal S\in\mathcal A_{\rm cal}'} \left|\frac{\widehat h_{\mathcal S}}{\sum_{\mathcal S' \in \mathcal A_{\rm cal}'} \widehat h_{\mathcal S'}} - \frac{h_{\mathcal S}}{\sum_{\mathcal S' \in \mathcal A_{\rm cal}'} h_{\mathcal S'}}\right|,
\end{equation}
where $\mathcal A_{\rm cal}' := \mathcal A_{\cal} \cup \{\mathcal S^*\}$, the subset-wise confidence regions from Algorithm~\ref{alg:subset-cmc} satisfy
\begin{equation} \label{eqn:subset}
    \Eb\left[H_{T, r}(X; \widehat C, \iobs)
    \right]
    \ge
    1-\alpha_{\rm sub}-\Eb[\Delta_{T, r}].
\end{equation}
\end{thm}

Under homogeneous missingness, \(\widehat p_{ij}\equiv\widehat p\), and hence \(\Delta_{T,r}=0\). For heterogeneous missingness, Appendix~B.5 provides an upper bound for the slack term \(\Eb[\Delta_{T,r}]\) under the logistic model used in our simulations and examines the effect of missingness-model misspecification on coverage.

% The proof follows the same weighted conformal argument as Theorem~\ref{thm:cmc}, with individual entries replaced by subsets of entries. Details are deferred to the appendix.

\subsection{Full-Block Projection (MFCP-Full)} \label{sec-mfcp-full}

A direct way to obtain the joint guarantee in \eqref{eqn:joint-conf} from Theorem~\ref{thm:subset-cmc} is to set \(r=N_{T, \rm mis}\) and \(\alpha_{\rm sub}=\alpha\) in Algorithm~\ref{alg:subset-cmc}.
Then \(\mathcal A_{T, N_{T, \rm mis}}^{\rm mis}=\{\mathcal I_{T, \mis}\}\), so \eqref{eqn:subset} reduces to 
\[
\Pb(X_{T, \mis}\in\widehat C_{T, \mis}(X_\obs))\ge1-\alpha-\Eb[\Delta_{T, N_{T, \rm mis}}],
\]
giving a joint confidence guarantee for the \(T\)-relevant missing entries $X_{T, \mis}$.
Using the entrywise bounds in \eqref{eqn:det-bound}, define 
\begin{equation} \label{eqn:full-block-region}
\begin{split}
    \mathcal R_{T}^{\rm full}(X_\obs)
    :=
    \bigl\{Z\in  &\ \mathbb R^{n \times m}:
    \ Z_{\obs}=X_{\obs},\\
    Z_{T, \mis}\in \widehat C_{T, \mis}&(X_\obs), 
    \ \ell_{ij}\le Z_{ij}\le u_{ij}\ \, \forall (i,j)
    \bigr\}.
\end{split}
\end{equation}
The projection $\widehat C_T^{\rm full}(X_\obs) := \operatorname{Proj}_T(\mathcal R_{T}^{\rm full}(X_\obs))$ then satisfies \(\Pb(T(X)\in\widehat C_T^{\rm full}(X_\obs))\ge1-\alpha-\Eb[\Delta_{T, N_{T, \rm mis}}]\).
We refer to this full-block approach as MFCP-Full.

MFCP-Full is simple but often impractical, because subset-wise CMC becomes vacuous when there are too few calibration subsets of size \(N_{T, \rm mis}\).
Specifically, the conformal threshold in Algorithm~\ref{alg:subset-cmc} becomes \(\widehat q_{\mathcal S} = +\infty\) if and only if \(\widehat w_{\mathcal S} > \alpha\).
Under homogeneous missingness, \(\widehat w_1 = \cdots = \widehat w_{\ncal} = \widehat w_{\mathcal S} = 1/(\ncal + 1)\), and thus \(\widehat q_{\mathcal S} = +\infty\) if and only if \(\ncal < 1/\alpha - 1\), which is equivalent to \(N_{T, \rm obs}/N_{T, \rm mis} < \lceil 1/\alpha-1\rceil/c\).
For \(\alpha=0.1\) and \(c = 0.5\), this is equivalent to a \(T\)-relevant missing fraction \(N_{T, \rm mis}/(N_{T, \rm obs}+N_{T, \rm mis})>1/19\approx5.26\%\).
The issue can be even more pronounced under heterogeneous missingness.
Because \(\widehat h_{\mathcal S}\) aggregate observation-odds terms across many entries, heterogeneity in \(\widehat p_{ij}\) can be amplified at the subset level.
Consequently, some test subsets \(\mathcal S\) may receive much larger weights than the calibration subsets, making \(\widehat q_{\mathcal S}=+\infty\) more likely than in the homogeneous case.

Thus, MFCP-Full is mainly useful when the \(T\)-relevant missing fraction is very small and the subset-wise CMC threshold remains finite.
This motivates using smaller \(r<N_{T,\rm mis}\) under higher missingness.

% In particular, under homogeneous missingness, we have \(\widehat p_{ij} \equiv \widehat p\) and \(\widehat h_{\mathcal S} \equiv (1-\widehat p)^{N_{T, \mis}}/\widehat p^{N_{T, \mis}}\).
% Then, \(\widehat w_1 = \cdots = \widehat w_{\ncal} = \widehat w_{\mathrm{test}} = 1/(\ncal + 1)\), and the threshold \(\widehat q\) in Algorithm~\ref{alg:subset-cmc} becomes the \(\lceil(\ncal+1)(1-\alpha)\rceil\)-th smallest value among \(\{R_1, \dots, R_{\ncal}, +\infty\}\).
% Thus, \(\widehat q = +\infty\) whenever \((\ncal+1)(1-\alpha) > \ncal\), which is equivalent to \(N_{T, \rm mis}/N_{T, \rm obs}>1/(2\lceil 1/\alpha-1\rceil)\).
% For \(\alpha=0.1\), this is equivalent to a $T$-relevant missing fraction \(N_{T, \rm mis}/(N_{T, \rm obs}+N_{T, \rm mis})>1/19\approx5.26\%\).

% In this case, the conformal constraint is vacuous and \eqref{eqn:full-block-region} reduces to the region determined only by the entrywise bounds.

\subsection{Majority-Vote Projection (MFCP-Maj)} \label{sec-mfcp-maj}

\paragraph{Exact majority-vote projection.}
For \(r<N_{T, \rm mis}\), subset-wise CMC provides lower-dimensional confidence regions for \(X_{\mathcal S}\), for each test subset \(\mathcal S \in \amis\), but does not provide a joint region for the \(T\)-relevant missing entries \(X_{T, \mis}\).
We therefore merge these regions by majority vote~\citep{cherubin2019majority, gasparin2024merginguncertaintysetsmajority}.
For the subset-wise confidence regions \(\{\widehat C_{\mathcal S}(X_\obs) : \mathcal S \in \amis\}\) output by Algorithm~\ref{alg:subset-cmc} and a candidate completion \(Z \in \mathbb R^{n \times m}\), \(H_{T, r}(Z; \widehat C, \iobs)\) in \eqref{eqn:subset-avgcov} can be viewed as a \emph{vote fraction}: the fraction of subsets \(\mathcal S\in\amis\) for which \(Z_{\mathcal S}\in\widehat C_{\mathcal S}(X_\obs)\).
The majority-vote region then consists of candidate completions \(Z\) accepted by more than half of the subset-wise regions:
\begin{equation} \label{eqn:majority-vote}
\begin{split}
    \mathcal R_{T, r}(X_\obs)
    :=
    \bigl\{Z\in & \ \mathbb R^{n \times m}:
    \ Z_{\obs} = X_{\obs},\\ 
    H_{T, r}(Z; \widehat C, \iobs) > & \ \frac12 , 
     \ \ell_{ij} \le Z_{ij} \le u_{ij} \ \, \forall (i,j)
    \bigr\}.
\end{split}
\end{equation}

The majority-vote region \(\mathcal R_{T, r}(X_\obs)\) satisfies the following coverage guarantee, which follows directly from Theorem~\ref{thm:subset-cmc} and Markov's inequality.

\begin{thm}[Coverage Guarantee of \(\mathcal R_{T, r}(X_\obs)\)] 
\label{thm:majority-vote}
For subset-wise regions constructed by Algorithm~\ref{alg:subset-cmc} at level \(\alpha_{\rm sub}\),
\begin{equation} \label{eqn:majority-coverage-exact}
    \Pb\left(X \in \mathcal R_{T, r}(X_\obs)\right) \ge 1- 2\alpha_{\rm sub} - 2\Eb[\Delta_{T, r}].
\end{equation}
\end{thm}

% By Theorem~\ref{thm:majority-vote}, setting \(\alpha_{\rm sub}=\alpha/2\), the resulting projected interval $\widehat C_{T,r}(X_\obs) := \operatorname{Proj}_T(\mathcal R_{T, r}(X_\obs))$ satisfies \(\Pb(T(X)\in\widehat C_{T,r}(X_\obs))\ge 1- \alpha - 2\Eb[\Delta_{T, r}]\).

However, this exact majority-vote projection is computationally impractical because it requires evaluating all \(|\amis|=\binom{N_{T,\mis}}{r}\) subsets for each candidate \(Z\), and a direct application of Markov's inequality can make the resulting region \eqref{eqn:majority-vote} overly conservative.
We therefore use subset sampling for scalability and randomized sharpening for improved efficiency.
The resulting randomized, subset-sampled majority-vote projection is referred to as MFCP-Maj.

\paragraph{Subset sampling.}
To make majority-vote projection computationally scalable, we replace \eqref{eqn:subset-avgcov} with a sampled version.
Specifically, we sample $\nsub$ subsets \(\mathcal B_1,\dots,\mathcal B_{\nsub}\) from \(\amis\) and, for any \(Z \in \mathbb R^{n \times m}\), define
\begin{equation} \label{eqn:estimate-vote}
    \widehat H_{T, r}(Z;\widehat C, \iobs) := \frac{1}{\nsub} \sum_{\ell=1}^{\nsub} \mathbf 1\{ Z_{\mathcal B_\ell} \in \widehat C_{\mathcal B_\ell}(X_\obs) \}.
\end{equation}
To make this approximation informative across the \(T\)-relevant missing entries, the sampled subsets should be well dispersed.
We sample subsets so that \(\mathcal B_\ell\) is marginally uniform over \(\amis\), that is,
\(\Pb(\mathcal B_\ell = \mathcal S \mid \iobs) = 1/|\amis|\) for all \(\ell = 1, \dots, \nsub\) and \(\mathcal S \in \amis\), while ensuring that
\begin{equation*} 
    \left|\cup_{\ell=1}^{\nsub} \mathcal B_\ell\right| = \min\{N_{T, \mis}, \nsub r\}.
\end{equation*}
This encourages the sampled subsets to cover as many distinct \(T\)-relevant missing entries as possible.
% A simple implementation is to randomly permute \(\mathcal I_{T,\mis}\): when \(\nsub r<N_{T,\mis}\), we partition the first \(\nsub r\) entries into disjoint blocks of size \(r\); when \(\nsub r\ge N_{T,\mis}\), we assign the permuted entries cyclically across the \(\nsub\) subsets and then fill each subset to size \(r\) by sampling additional entries not already in that subset.
Details of the sampling procedure are provided in Appendix~C.4.

\paragraph{Randomized sharpening.}
To reduce conservativeness, we sharpen the sampled majority-vote region using additive randomization~\citep{gasparin2024merginguncertaintysetsmajority}.
Let \(U\sim{\rm Unif}(0,1)\) be independent of all other randomness and define
\begin{equation} \label{eqn:rand-region}
\begin{split}
    \mathcal R^{\mathrm{maj}}_{T, r}(X_\obs)
    := 
    \bigl\{Z\in & \ \mathbb R^{n \times m}:
    \ Z_{\obs} = X_{\obs},\\ 
    \widehat H_{T, r}(Z; \widehat C, \iobs) > & \ \frac{1+U}{2} , 
     \ \ell_{ij} \le Z_{ij} \le u_{ij} \ \, \forall (i,j)
    \bigr\}.
\end{split}
\end{equation} 

Since each sampled subset is uniformly distributed over \(\amis\) conditional on \(\iobs\), we have \(\Eb[\widehat H_{T,r}(X;\widehat C,\iobs) \mid \iobs, \widehat C] = H_{T,r}(X;\widehat C,\iobs)\).
Combined with the additive-randomized Markov inequality, this yields the same coverage guarantee as in Theorem~\ref{thm:majority-vote}.

\begin{thm}[Coverage Guarantee of $\mathcal R^{\mathrm{maj}}_{T, r}(X_\obs)$] \label{thm:mfcp-maj}
For subset-wise regions constructed by Algorithm~\ref{alg:subset-cmc} at level \(\alpha_{\rm sub}\),
\begin{equation} \label{eqn:mfcp-maj-coverage}
    \Pb\left(X \in \mathcal R^{\mathrm{maj}}_{T, r}(X_\obs)\right) \ge 1- 2\alpha_{\rm sub} - 2\Eb[\Delta_{T, r}].
\end{equation}
\end{thm}

By Theorem~\ref{thm:mfcp-maj}, setting \(\asub=\alpha/2\), the MFCP-Maj projected interval \(\widehat C_{T,r}^{\mathrm{maj}}(X_\obs) := \operatorname{Proj}_T(\mathcal R^{\mathrm{maj}}_{T,r}(X_\obs))\) satisfies \(\Pb(T(X)\in \widehat C_{T,r}^{\mathrm{maj}}(X_\obs)) \ge 1-\alpha-2\Eb[\Delta_{T,r}]\).

Analogously to Section~\ref{sec-mfcp-full}, \(\widehat q_{\mathcal S} < +\infty\) if and only if \(\widehat w_{\mathcal S} \le \alpha/2\).
Under homogeneous missingness, this condition is equivalent to \(r \le cN_{T, \obs}/\lceil 2/\alpha - 1 \rceil\).
Thus, although MFCP-Maj can be more conservative than MFCP-Full due to majority-vote merging, it can be applied regardless of the \(T\)-relevant missing fraction by choosing \(1 \le r \le \min\{N_{T, \mis}, cN_{T, \obs}/\lceil 2/\alpha - 1 \rceil\}\).
All proofs are provided in Appendix~A.

\section{Choice of the Nonconformity Scores} \label{sec:score}

\subsection{\(\ell_\infty\) and \(\ell_2\) Scores}

The validity guarantees of MFCP do not depend on the subset-wise score \(\rho_{\mathcal S}(\cdot \, ; \widehat X, \widehat s)\), but this choice determines the geometry of the subset-wise confidence regions and thus the efficiency, especially the length, of the projected interval.
Natural choices are the \(\ell_\infty\) and \(\ell_2\) scores, defined as \(\rho_{\mathcal S, \infty}(Z_{\mathcal S}; \widehat X, \widehat s) := \max_{(i, j) \in \mathcal S} |Z_{ij} - \widehat X_{ij}|/\widehat s_{ij}\) and \(\rho_{\mathcal S, 2}(Z_{\mathcal S}; \widehat X, \widehat s) := \bigl(\sum_{(i, j) \in \mathcal S} (Z_{ij} - \widehat X_{ij})^2/\widehat s_{ij}^2\bigr)^{1/2}\), respectively.
The \(\ell_\infty\) score is worst-case across entries and therefore generally more conservative than the \(\ell_2\) score.
However, neither score uses information about the downstream functional \(T\), which can yield longer confidence intervals for \(T(X)\).

\subsection{Functional-Adapted Scores} \label{sec:functional-scores}

To incorporate information about \(T\), one may directly score a subset by the change it induces in the downstream functional.
For \(Z \in \mathbb R^{n \times m}\) , let \(Z^{(\mathcal S)}\) denote the matrix obtained by setting $Z^{(\mathcal S)}_{\mathcal S} = Z_{\mathcal S}$, $Z^{(\mathcal S)}_{\mathcal I_{\tra}} = X_{\mathcal I_{\tra}}$, and all remaining entries to those of \(\widehat X\).
Let \(\widetilde X \in \mathbb R^{n \times m}\) be the corresponding baseline imputed matrix such that \(\widetilde X_{\mathcal I_\tra} = X_{\mathcal I_{\tra}}\) and \(\widetilde X_{\mathcal I_\tra^c} =\widehat X_{\mathcal I_\tra^c}\).
Thus, the comparison of \(Z^{(\mathcal S)}\) and $\widetilde X$ isolates the effect of perturbing \(\mathcal S\) relative to the baseline imputation.
A direct functional score would then be \(|T(Z^{(\mathcal S)})-T(\widetilde X)|\).

However, the induced confidence region for \(X_{T, \mis}\) can be highly complex and difficult to optimize over.
We therefore use a first-order Taylor approximation of \(|T(Z^{(\mathcal S)})-T(\widetilde X)|\) around \(\widetilde X\).
For each \(\mathcal S\subseteq\mathcal I_{\rm cal}\cup\mathcal I_{T, \mis}\) and \(Z \in \mathbb R^{n \times m}\), define $v_{\mathcal S}(Z):=((Z_{ij} - \widehat X_{ij})/\widehat s_{ij})_{(i, j) \in \mathcal S}$. Then,
\begin{align*}
\bigl|T(Z^{(\mathcal S)})-T(\widetilde X)\bigr|
&\approx
\Bigl|\sum_{(i,j)\in \mathcal S}
[\nabla T(\widetilde X)]_{ij}(Z_{ij}-\widehat X_{ij})\Bigr| \\
&= \left|\tilde g_{\mathcal S}^\top v_{\mathcal S}(Z)\right| =: \rho_{\mathcal S,\mathrm{grad}}(Z_{\mathcal S};\widehat X,\widehat s),
\end{align*}
where $\widetilde g_{\mathcal S}
:=
(
\widehat s_{ij}[\nabla T(\widetilde X)]_{ij}
)_{(i,j)\in \mathcal S}$ is the corresponding gradient direction in the normalized coordinates \(v_{\mathcal S}(Z)\).
This grad score $\rho_{\mathcal S,\mathrm{grad}}(Z_{\mathcal S};\widehat X,\widehat s)$ is especially useful in MFCP-Full when \(T\) is linear in the entries of \(X\).
Let \(X^{\rm plug}\) be the plug-in matrix with \(X^{\rm plug}_{\obs}=X_{\obs}\) and \(X^{\rm plug}_{\mis}=\widehat X_{\mis}\).
Then the first-order approximation is exact, and we have
\[
\rho_{\mathcal I_{T,\mis},\mathrm{grad}}(X_{\mathcal I_{T,\mis}};\widehat X,\widehat s)
=
|T(X)-T(X^{\rm plug})|.
\]
Thus, for linear \(T\), the grad score with MFCP-Full directly yields a confidence interval for \(T(X)\) without projection.

However, using only the grad score \(\left|\tilde g_{\mathcal S}^\top v_{\mathcal S}(Z)\right|\) would leave directions orthogonal to \(\tilde g_{\mathcal S}\) unconstrained.
We therefore combine this gradient component with an \(\ell_2\) constraint to incorporate functional information while obtaining a bounded subset-wise confidence region \(\widehat C_{\mathcal S}(X_\obs)\), and define the gradient-adapted \(\ell_2\) (grad-\(\ell_2\)) score.
Specifically, if \(\widetilde g_{\mathcal S}\neq 0\), let \(u_{\mathcal S}:=\widetilde g_{\mathcal S}/\|\widetilde g_{\mathcal S}\|_2\), and define
\begin{equation*}
\rho_{\mathcal S,\mathrm{grad}-\ell_2}(Z_{\mathcal S};\widehat X,\widehat s, t)
:=
\max\left\{
\|v_{\mathcal S}(Z)\|_2,\,
\frac{|u_{\mathcal S}^\top v_{\mathcal S}(Z)|}{t}
\right\}
\end{equation*}
for \(0 < t \le 1\).
Since \(|u_{\mathcal S}^\top v_{\mathcal S}(Z)| \le \|v_{\mathcal S}(Z)\|_2\), the grad-\(\ell_2\) score reduces to the \(\ell_2\) score when \(t=1\).
More generally, the constraint \(\rho_{\mathcal S,\mathrm{grad}-\ell_2}(Z_{\mathcal S};\widehat X,\widehat s, t)\le \widehat q_{\mathcal S}\) is equivalent to
\(\|v_{\mathcal S}(Z)\|_2\le \widehat q_{\mathcal S}\) and
\(|u_{\mathcal S}^\top v_{\mathcal S}(Z)|\le t\widehat q_{\mathcal S}\).
Thus, \(t<1\) tightens the region along the first-order direction most relevant to \(T\), while the \(\ell_2\) component keeps it bounded.

\begin{table*}[t]
\centering
\small
\setlength{\tabcolsep}{2pt}
\begin{tabular}{@{}c|c|c|cc|cc|cc|cc@{}}
\specialrule{0.12em}{\abovetopsep}{\belowrulesep}
\multirow{3}{*}{\begin{tabular}{@{}c@{}}ALS\\rank\end{tabular}}
& \multirow{3}{*}{Score}
& \multirow{3}{*}{\begin{tabular}{@{}c@{}}MFCP\\method\end{tabular}}
& \multicolumn{4}{c|}{Group mean difference \(T_{\mathrm{mean}}(X)\)}
& \multicolumn{4}{c}{Group variance difference \(T_{\mathrm{var}}(X)\)} \\
\cmidrule(r){4-7}
\cmidrule(l){8-11}
&
&
& \multicolumn{2}{c|}{$p_{ij}\equiv 0.8$}
& \multicolumn{2}{c|}{$p_{ij}\equiv 0.98$}
& \multicolumn{2}{c|}{$p_{ij}\equiv 0.8$}
& \multicolumn{2}{c}{$p_{ij}\equiv 0.98$} \\
\cmidrule(r){4-5}
\cmidrule{6-7}
\cmidrule{8-9}
\cmidrule(l){10-11}
&
&
& Coverage (\%) & Length
& Coverage (\%) & Length
& Coverage (\%) & Length
& Coverage (\%) & Length \\
\specialrule{0.1em}{\aboverulesep}{\belowrulesep}

Base
& \multicolumn{2}{c|}{Bound}
& $100.0 \pm 0.0$ & $8.01 \pm 0.73$
& $100.0 \pm 0.0$ & $0.78 \pm 0.26$
& $100.0 \pm 0.0$ & $40.23 \pm 3.67$
& $100.0 \pm 0.0$ & $4.11 \pm 1.29$ \\

\specialrule{0.1em}{\aboverulesep}{\belowrulesep}

\multirow{7}{*}{20}
& \multicolumn{2}{c|}{ALS}
& $90.5 \pm 2.1$ & $0.03 \pm 0.00$
& $89.0 \pm 2.2$ & $0.01 \pm 0.00$
& $70.0 \pm 3.2^\dagger$ & $0.25 \pm 0.02$
& $71.0 \pm 3.2^\dagger$ & $0.08 \pm 0.02$ \\

\cmidrule(r){2-11}

& \multirow{2}{*}{$\ell_2$}
& Full
& $100.0 \pm 0.0$ & $8.01 \pm 0.73$
& $100.0 \pm 0.0$ & $0.03 \pm 0.01$
& $100.0 \pm 0.0$ & $40.23 \pm 3.67$
& $99.5 \pm 0.5$ & $0.21 \pm 0.09$ \\
&
& Maj
& $100.0 \pm 0.0$ & $1.47 \pm 0.76$
& $100.0 \pm 0.0$ & $0.03 \pm 0.01$
& $\mathbf{100.0 \pm 0.0}$ & $\mathbf{9.37 \pm 4.78}$
& $99.5 \pm 0.5$ & $0.26 \pm 0.12$ \\

\cmidrule(r){2-11}

& \multirow{2}{*}{grad}
& Full
& $100.0 \pm 0.0$ & $8.01 \pm 0.73$
& $\mathbf{89.5 \pm 2.2}$ & $\mathbf{0.01 \pm 0.00}$
& $100.0 \pm 0.0$ & $40.23 \pm 3.67$
& $100.0 \pm 0.0$ & $4.00 \pm 1.33$ \\
&
& Maj
& $100.0 \pm 0.0$ & $3.58 \pm 0.77$
& $99.0 \pm 0.7$ & $0.08 \pm 0.04$
& $100.0 \pm 0.0$ & $39.97 \pm 3.72$
& $100.0 \pm 0.0$ & $3.12 \pm 1.36$ \\

\cmidrule(r){2-11}

& \multirow{2}{*}{grad-$\ell_2$}
& Full
& $100.0 \pm 0.0$ & $8.01 \pm 0.73$
& $96.0 \pm 1.4$ & $0.01 \pm 0.01$
& $100.0 \pm 0.0$ & $40.23 \pm 3.67$
& $\mathbf{93.0 \pm 1.8}$ & $\mathbf{0.14 \pm 0.06}$ \\
&
& Maj
& $\mathbf{100.0 \pm 0.0}$ & $\mathbf{1.42 \pm 0.78}$
& $100.0 \pm 0.0$ & $0.02 \pm 0.01$
& $100.0 \pm 0.0$ & $9.58 \pm 5.35$
& $97.5 \pm 1.1$ & $0.19 \pm 0.08$ \\

\specialrule{0.1em}{\aboverulesep}{\belowrulesep}

\multirow{7}{*}{40}
& \multicolumn{2}{c|}{ALS}
& $38.0 \pm 3.4^\dagger$ & $0.03 \pm 0.00$
& $73.0 \pm 3.1^\dagger$ & $0.01 \pm 0.00$
& $41.0 \pm 3.5^\dagger$ & $0.21 \pm 0.03$
& $63.5 \pm 3.4^\dagger$ & $0.07 \pm 0.02$ \\

\cmidrule(r){2-11}

& \multirow{2}{*}{$\ell_2$}
& Full
& $100.0 \pm 0.0$ & $8.01 \pm 0.73$
& $99.0 \pm 0.7$ & $0.12 \pm 0.11$
& $100.0 \pm 0.0$ & $40.23 \pm 3.67$
& $\mathbf{98.0 \pm 1.0}$ & $\mathbf{1.17 \pm 1.26}$ \\
&
& Maj
& $100.0 \pm 0.0$ & $3.19 \pm 1.26$
& $99.0 \pm 0.7$ & $0.18 \pm 0.16$
& $\mathbf{100.0 \pm 0.0}$ & $\mathbf{23.66 \pm 9.60}$
& $98.5 \pm 0.9$ & $1.71 \pm 1.55$ \\

\cmidrule(r){2-11}

& \multirow{2}{*}{grad}
& Full
& $100.0 \pm 0.0$ & $8.01 \pm 0.73$
& $\mathbf{91.0 \pm 2.0}$ & $\mathbf{0.05 \pm 0.04}$
& $100.0 \pm 0.0$ & $40.23 \pm 3.67$
& $100.0 \pm 0.0$ & $4.04 \pm 1.32$ \\
&
& Maj
& $100.0 \pm 0.0$ & $4.07 \pm 0.82$
& $99.5 \pm 0.5$ & $0.14 \pm 0.08$
& $100.0 \pm 0.0$ & $40.18 \pm 3.66$
& $100.0 \pm 0.0$ & $3.67 \pm 1.49$ \\

\cmidrule(r){2-11}

& \multirow{2}{*}{grad-$\ell_2$}
& Full
& $100.0 \pm 0.0$ & $8.01 \pm 0.73$
& $96.5 \pm 1.3$ & $0.06 \pm 0.06$
& $100.0 \pm 0.0$ & $40.23 \pm 3.67$
& $95.0 \pm 1.5$ & $1.24 \pm 1.51$ \\
&
& Maj
& $\mathbf{100.0 \pm 0.0}$ & $\mathbf{2.80 \pm 1.11}$
& $99.0 \pm 0.7$ & $0.11 \pm 0.10$
& $100.0 \pm 0.0$ & $25.51 \pm 11.09$
& $98.0 \pm 1.0$ & $1.90 \pm 1.85$ \\

\specialrule{0.12em}{\aboverulesep}{\belowbottomsep}
\end{tabular}

\caption{Coverage (\%) ($\pm$ binomial standard error) and interval length (mean $\pm$ standard deviation) under homogeneous missingness at $\alpha=0.1$. Bold marks the shortest MFCP interval at each rank; \(\dagger\) denotes undercoverage if \(\widehat{\mathrm{Cov}}+1.96\,\mathrm{SE}<90\).}
\label{tab:homo-results}
\end{table*}

\begin{table*}[t]
\centering
\small
\setlength{\tabcolsep}{2pt}
\begin{tabular}{@{}c|c|c|cc|cc|cc|cc@{}}
\specialrule{0.12em}{\abovetopsep}{\belowrulesep}
\multirow{3}{*}{\begin{tabular}{@{}c@{}}ALS\\rank\end{tabular}}
& \multirow{3}{*}{Score}
& \multirow{3}{*}{\begin{tabular}{@{}c@{}}MFCP\\method\end{tabular}}
& \multicolumn{4}{c|}{Group mean difference \(T_{\mathrm{mean}}(X)\)}
& \multicolumn{4}{c}{Group variance difference \(T_{\mathrm{var}}(X)\)} \\
\cmidrule(r){4-7}
\cmidrule(l){8-11}
&
&
& \multicolumn{2}{c|}{$\tau = 2$}
& \multicolumn{2}{c|}{$\tau = 4$}
& \multicolumn{2}{c|}{$\tau = 2$}
& \multicolumn{2}{c}{$\tau = 4$} \\
\cmidrule(r){4-5}
\cmidrule{6-7}
\cmidrule{8-9}
\cmidrule(l){10-11}
&
&
& Coverage (\%) & Length
& Coverage (\%) & Length
& Coverage (\%) & Length
& Coverage (\%) & Length \\
\specialrule{0.1em}{\aboverulesep}{\belowrulesep}

Base
& \multicolumn{2}{c|}{Bound}
& $100.0 \pm 0.0$ & $4.85 \pm 0.62$
& $100.0 \pm 0.0$ & $0.73 \pm 0.24$
& $100.0 \pm 0.0$ & $24.41 \pm 3.12$
& $100.0 \pm 0.0$ & $3.75 \pm 1.21$ \\

\specialrule{0.1em}{\aboverulesep}{\belowrulesep}

\multirow{7}{*}{20}
& \multicolumn{2}{c|}{ALS}
& $92.5 \pm 1.9$ & $0.02 \pm 0.00$
& $89.5 \pm 2.2$ & $0.01 \pm 0.00$
& $77.0 \pm 3.0^\dagger$ & $0.19 \pm 0.02$
& $79.0 \pm 2.9^\dagger$ & $0.07 \pm 0.02$ \\

\cmidrule(r){2-11}

& \multirow{2}{*}{$\ell_2$}
& Full
& $100.0 \pm 0.0$ & $3.21 \pm 2.33$
& $100.0 \pm 0.0$ & $0.07 \pm 0.20$
& $100.0 \pm 0.0$ & $16.32 \pm 11.53$
& $99.5 \pm 0.5$ & $0.43 \pm 1.00$ \\
&
& Maj
& $100.0 \pm 0.0$ & $1.47 \pm 1.01$
& $100.0 \pm 0.0$ & $0.07 \pm 0.09$
& $100.0 \pm 0.0$ & $8.49 \pm 5.28$
& $100.0 \pm 0.0$ & $0.43 \pm 0.48$ \\

\cmidrule(r){2-11}

& \multirow{2}{*}{grad}
& Full
& $86.5 \pm 2.4$ & $3.18 \pm 2.37$
& $\mathbf{90.0 \pm 2.1}$ & $\mathbf{0.06 \pm 0.20}$
& $100.0 \pm 0.0$ & $24.41 \pm 3.12$
& $100.0 \pm 0.0$ & $3.63 \pm 1.25$ \\
&
& Maj
& $100.0 \pm 0.0$ & $2.51 \pm 0.86$
& $100.0 \pm 0.0$ & $0.10 \pm 0.12$
& $100.0 \pm 0.0$ & $23.90 \pm 3.31$
& $100.0 \pm 0.0$ & $1.92 \pm 1.32$ \\

\cmidrule(r){2-11}

& \multirow{2}{*}{grad-$\ell_2$}
& Full
& $100.0 \pm 0.0$ & $3.19 \pm 2.35$
& $96.5 \pm 1.3$ & $0.06 \pm 0.20$
& $100.0 \pm 0.0$ & $16.16 \pm 11.73$
& $\mathbf{95.0 \pm 1.5}$ & $\mathbf{0.37 \pm 1.02}$ \\
&
& Maj
& $\mathbf{100.0 \pm 0.0}$ & $\mathbf{1.44 \pm 1.02}$
& $100.0 \pm 0.0$ & $0.06 \pm 0.09$
& $\mathbf{100.0 \pm 0.0}$ & $\mathbf{8.35 \pm 5.32}$
& $98.5 \pm 0.9$ & $0.40 \pm 0.48$ \\

\specialrule{0.1em}{\aboverulesep}{\belowrulesep}

\multirow{7}{*}{40}
& \multicolumn{2}{c|}{ALS}
& $41.0 \pm 3.5^\dagger$ & $0.02 \pm 0.00$
& $76.0 \pm 3.0^\dagger$ & $0.01 \pm 0.00$
& $36.5 \pm 3.4^\dagger$ & $0.17 \pm 0.03$
& $68.5 \pm 3.3^\dagger$ & $0.07 \pm 0.02$ \\

\cmidrule(r){2-11}

& \multirow{2}{*}{$\ell_2$}
& Full
& $100.0 \pm 0.0$ & $3.36 \pm 2.14$
& $99.0 \pm 0.7$ & $0.16 \pm 0.22$
& $100.0 \pm 0.0$ & $17.62 \pm 9.97$
& $\mathbf{99.0 \pm 0.7}$ & $\mathbf{1.17 \pm 1.35}$ \\
&
& Maj
& $100.0 \pm 0.0$ & $2.28 \pm 1.06$
& $100.0 \pm 0.0$ & $0.20 \pm 0.17$
& $\mathbf{100.0 \pm 0.0}$ & $\mathbf{15.11 \pm 6.41}$
& $100.0 \pm 0.0$ & $1.49 \pm 1.36$ \\

\cmidrule(r){2-11}

& \multirow{2}{*}{grad}
& Full
& $89.5 \pm 2.2$ & $3.20 \pm 2.34$
& $\mathbf{89.0 \pm 2.2}$ & $\mathbf{0.09 \pm 0.20}$
& $100.0 \pm 0.0$ & $24.41 \pm 3.12$
& $100.0 \pm 0.0$ & $3.66 \pm 1.24$ \\
&
& Maj
& $100.0 \pm 0.0$ & $2.77 \pm 0.85$
& $100.0 \pm 0.0$ & $0.18 \pm 0.15$
& $100.0 \pm 0.0$ & $24.26 \pm 3.15$
& $99.5 \pm 0.5$ & $2.82 \pm 1.56$ \\

\cmidrule(r){2-11}

& \multirow{2}{*}{grad-$\ell_2$}
& Full
& $99.0 \pm 0.7$ & $3.27 \pm 2.25$
& $93.0 \pm 1.8$ & $0.11 \pm 0.20$
& $99.5 \pm 0.5$ & $17.24 \pm 10.43$
& $95.5 \pm 1.5$ & $1.21 \pm 1.50$ \\
&
& Maj
& $\mathbf{100.0 \pm 0.0}$ & $\mathbf{2.08 \pm 1.03}$
& $100.0 \pm 0.0$ & $0.15 \pm 0.14$
& $100.0 \pm 0.0$ & $16.12 \pm 7.14$
& $99.5 \pm 0.5$ & $1.66 \pm 1.61$ \\

\specialrule{0.12em}{\aboverulesep}{\belowbottomsep}
\end{tabular}

\caption{Coverage (\%) ($\pm$ binomial standard error) and interval length (mean $\pm$ standard deviation) under heterogeneous missingness at $\alpha=0.1$. Bold marks the shortest MFCP interval at each rank; \(\dagger\) denotes undercoverage if \(\widehat{\mathrm{Cov}}+1.96\,\mathrm{SE}<90\).}
\label{tab:hetero-results}
\end{table*}

\section{Experiments}

We evaluate the proposed MFCP-Full and MFCP-Maj confidence intervals using synthetic and real data.

\subsection{Synthetic Data Analysis} \label{sec-synthetic}

\paragraph{Data Generation.}
We generate \(X \in \mathbb R^{500 \times 500}\) from a noisy low-rank model.
First, we draw \(L,F\in\mathbb R^{500\times 20}\) with independent \(\mathcal N(0,1^2)\) entries and \(E\in\mathbb R^{500\times 500}\) with independent \(\mathcal N(0,0.1^2)\) entries, set \(Z=LF^\top+E\), and obtain \(X\) by clipping each entry of \(Z\) to \([-10,10]\).

For the missingness mechanism, we consider (i) homogeneous missingness, where \(p_{ij}\equiv p\) with \(p\in\{0.8,0.98\}\), and (ii) heterogeneous missingness, where \(\log(p_{ij}/(1-p_{ij})) = \tau + \gamma_i + \delta_j\), with \(\gamma_i, \delta_j \iid \mathrm{Unif}(-0.25, 0.25)\) and \(\tau \in \{2,4\}\).
In both settings, these parameter values correspond to moderate and small missing fractions, respectively.

% For the missingness mechanism, we consider (i) homogeneous missingness, where \(p_{ij} \equiv p\) with \(p \in \{0.9, 0.98\}\), and (ii) heterogeneous missingness, where \(\log\{p_{ij}/(1-p_{ij})\} = \gamma_i + \delta_j\), with \(\gamma_i\) and \(\delta_j\) drawn i.i.d. from \(U[a,b]\) for \((a,b)\in\{(0,2),(1,3)\}\).

\paragraph{Target Functionals.}
We consider group-level linear and quadratic functionals.
Let \(\mathcal I_1 = \{1, \dots, 25\}\), \(\mathcal I_2 = \{26, \dots, 50\}\), and \(\mathcal J=\{1,\ldots,10\}\).
For each row group \(g\in\{1,2\}\), let \(\bar X_g := (|\mathcal I_g||\mathcal J|)^{-1}\sum_{(i,j)\in\mathcal I_g\times\mathcal J}X_{ij}\) and \(V_g(X) := (|\mathcal I_g||\mathcal J|)^{-1}\sum_{(i,j)\in\mathcal I_g\times\mathcal J}(X_{ij}-\bar X_g)^2\) denote the empirical mean and variance over \(\mathcal I_g\times\mathcal J\), respectively.
We then consider the following group-difference functionals:
\begin{align*}
    &T_{\mathrm{mean}}(X) := \bar X_1-\bar X_2, \\
    &T_{\mathrm{var}}(X) := V_1(X)-V_2(X).
\end{align*}

\paragraph{Experimental Setup.}

We set \(c=0.8\) in Algorithm~\ref{alg:subset-cmc} and estimate \(\widehat X_{ij}\), \(\widehat s_{ij}\), and \(\widehat p_{ij}\) as in \citet{gui2023conformalized}.
Specifically, \(\widehat X_{ij}\) is obtained by alternating least squares (ALS)~\citep{jain2013low} using ranks \(20\) (true) and \(40\) (over-specified), with fitted entries clipped to \([-10,10]\), and \(\widehat s_{ij}\) is estimated using the same low-rank model~\citep{chen2019inference}.
Under homogeneous missingness, we set \(\widehat p_{ij}\equiv \Nobs/(N_\obs+N_\mis)\); under heterogeneous missingness, we use maximum-likelihood estimates.
Implementation details are provided in Appendix~C.

We set \(\alpha=0.1\) and evaluate empirical coverage and interval length over 200 independent generations of the data matrix \(X\) and missingness mask \(A\).
All projection optimization problems are solved using Gurobi optimizer, with certified bounds used for the interval endpoints; see Appendix~B.1.
% All projection optimization problems are solved using the Gurobi optimizer.

% For the local uncertainty estimate $\widehat s$, again as in \citet{gui2023conformalized}, for the SVD $\widehat X = \widehat U \widehat \Sigma \widehat V^\top$, we use $\widehat s_{ij} = (\widehat \theta_{ij}^2 + \widehat \sigma^2)^{1/2}$, where $\widehat \sigma^2 = \|X_{\Oc_\tra} - \widehat X_{\Oc_\tra}\|_F^2/|\Oc_\tra|$ and $\widehat \theta_{ij}^2 = (\widehat \sigma^2/\widehat p)(\|\widehat U_{i, \cdot}\|^2 + \|\widehat V_{\cdot. j}\|^2)$.

\paragraph{Scores and Methods.}
We use the \(\ell_2\), grad, and grad-\(\ell_2\) scores, with \(t=0.5\); sensitivity to \(t\) is examined in Appendix~B.3.
We set \(\nsub=20\).
To ensure enough calibration subsets, we set \(r=\lceil 0.8r_{\max}\rceil\) under homogeneous missingness and \(r=\min\{\lceil 0.5r_{\max}\rceil,10\}\) under heterogeneous missingness, where \(r_{\max}:=\lfloor\min\{N_{T,\mis},cN_{T,\obs}/\lceil 2/\alpha-1\rceil\}\rfloor\) (see Section~\ref{sec-mfcp-maj}).

\paragraph{Baselines.}

We compare with a naive baseline (Bound), which uses only the entrywise bounds \([-10,10]\), and a model-based ALS method based on the low-rank asymptotic theory of \citet{chen2019inference}. The latter uses the estimated asymptotic distribution of \(\widehat X_{T,\mis}-X_{T,\mis}\) to construct a confidence interval for \(T(X)\); see Appendix~C.3 for details. Appendix~B.7 additionally compares MFCP with a Bonferroni-corrected CMC baseline.

% Using this distribution and an estimate of its variance, we construct an asymptotic confidence interval for \(T(X)\) and refer to this method as ALS.

\paragraph{Results.}

In Tables~\ref{tab:homo-results} and~\ref{tab:hetero-results}, we report the results under homogeneous and heterogeneous missingness, respectively.
All MFCP methods remain valid under rank misspecification for both functionals.
By contrast, when the hypothesized rank is over-specified, ALS tends to overfit the noise and underestimate the noise level, leading to substantial undercoverage.
ALS also suffers from undercoverage for \(T_{\rm var}(X)\), indicating that its asymptotic approximation can be inaccurate for nonlinear functionals.
Thus, ALS may fail to provide valid confidence intervals under model misspecification or for nonlinear functionals.
Moreover, for the linear functional \(T_{\rm mean}(X)\) with \(p_{ij}\equiv0.98\), when the hypothesized rank equals the true rank, MFCP-Full with the grad score and ALS both achieve coverage near the target level of \(0.9\) with similar interval lengths, consistent with the discussion in Section~\ref{sec:functional-scores}.

When \(p_{ij}\equiv0.8\) or \(\tau=2\), MFCP-Full almost matches the baseline (Bound).
Comparing \(p_{ij}\equiv0.98\) and \(\tau=4\), MFCP-Full yields shorter intervals than MFCP-Maj under homogeneous missingness, but comparable or longer intervals under heterogeneous missingness.
As explained in Section~\ref{sec-mfcp-full}, both phenomena result from infinite conformal thresholds in MFCP-Full: the former occurs because there are too few calibration subsets, while the latter arises because heterogeneity can amplify test subset weights even at small missing fractions.
These results demonstrate the broader applicability of MFCP-Maj relative to MFCP-Full under moderate missing fractions or heterogeneous missingness.

MFCP intervals can be conservative, but remain substantially more informative than the entrywise-bound baseline (Bound). For example, under the correctly specified rank and \(p_{ij}\equiv0.8\), MFCP-Maj with the grad-\(\ell_2\) score reduces the Bound interval length for \(T_{\rm mean}(X)\) by \(82.3\%\). This conservativeness can arise from the majority-vote merging and projection steps, as illustrated empirically through a coverage decomposition in Appendix~B.6. Increasing \(r\) or \(n_{\mathrm{sub}}\) can further reduce the conservativeness of MFCP-Maj; scalability and sensitivity results are provided in Appendix~B.2.

% Table~\ref{tab:overcoverage-diagnostic} examines the sources of the remaining conservativeness for \(T_{\rm mean}(X)\). The subset-wise CMC step attains coverage close to its target level: \(0.9\) for MFCP-Full and \(0.95\) for MFCP-Maj. For MFCP-Maj, additional conservativeness arises from majority-vote merging and subsequent projection through \(T\), since the projection is not one-to-one. For MFCP-Full, only projection contributes to conservativeness with the grad-\(\ell_2\) score, whereas the grad score avoids projection-induced conservativeness and yields a tight interval. This explains why MFCP-Full generally yields shorter intervals than MFCP-Maj at small missing fractions. 

Despite this conservativeness, under small missing fractions and correct rank specification, both MFCP methods can achieve interval lengths broadly comparable to those of ALS, particularly with the grad-\(\ell_2\) score. Across settings, the grad score often yields inefficient intervals, especially for MFCP-Maj and for the nonlinear functional \(T_{\rm var}(X)\). In contrast, the \(\ell_2\) and grad-\(\ell_2\) scores yield bounded subset-wise regions and more efficient intervals, with the grad-\(\ell_2\) score generally producing shorter intervals than the plain \(\ell_2\) score. Appendix~B.4 provides experiments under larger missing fractions.

\subsection{Real Data Analysis}

\begin{figure}[t]
\centering
\includegraphics[width=\columnwidth]
{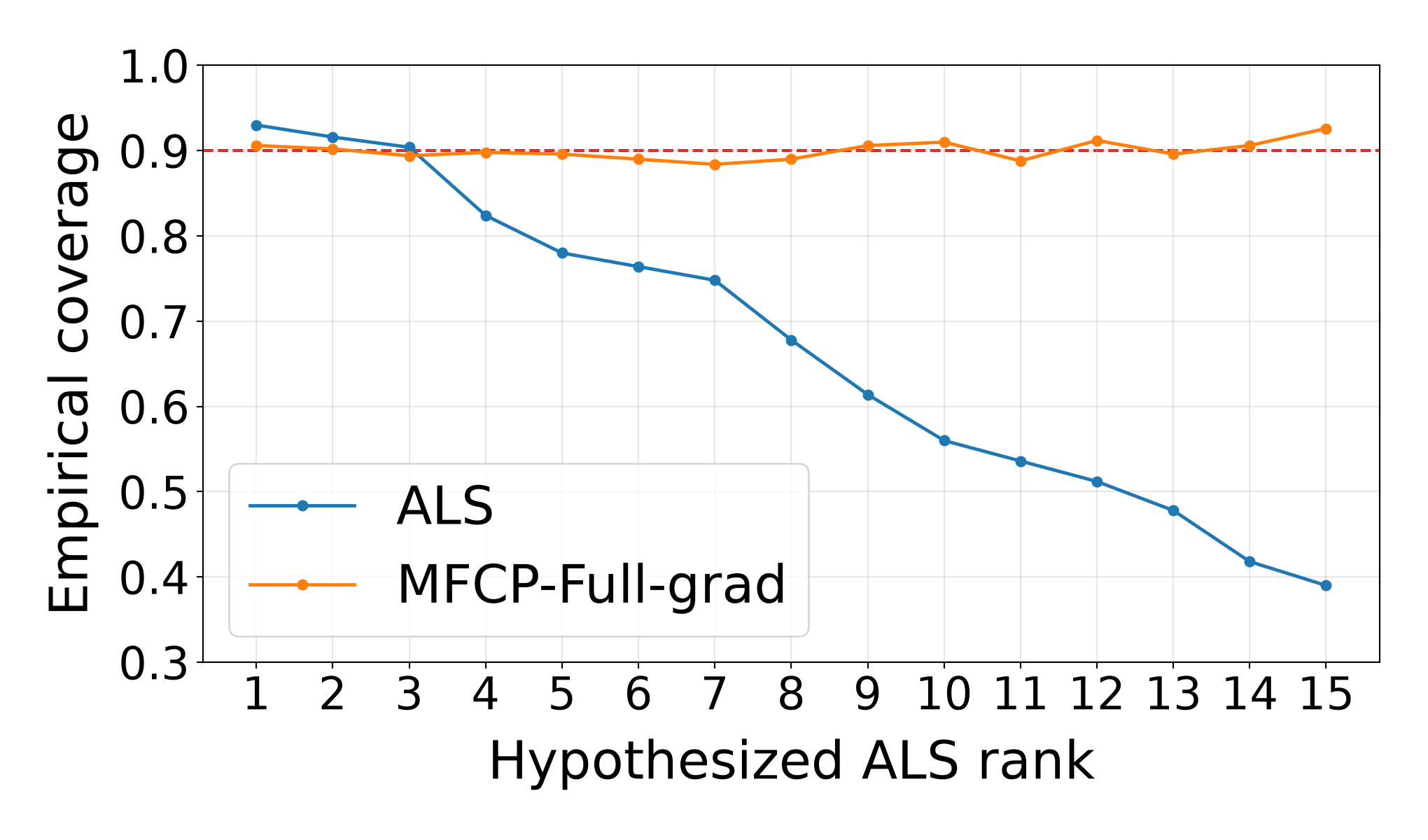}
\caption{Empirical coverage of ALS and MFCP-Full-grad across hypothesized ranks under \(p_{ij}\equiv0.98\) at \(\alpha=0.1\).}
\label{fig:real-homo}
\end{figure}

\paragraph{Dataset.}
We use the \emph{KuaiRec} small matrix dataset~\citep{gao2022kuairec}, with 1,411 users, 3,327 videos, and a 99.62\% observation rate, enabling direct coverage evaluation under artificial missingness.
Each entry is a video watch ratio, defined as play duration divided by video duration.

Our target \(T(X)\) is the male-minus-female mean difference in watch ratios for Medical Care videos among users aged 41 or older.
We form a user--item matrix for the 55 Health-category videos, 13 of which are Medical Care videos, using the 1,405 users with observed watch ratios for all 13 Medical Care videos.
We set the originally missing entries to zero and clip entries to \([0,10]\), with clipping affecting only \(0.056\%\) of the entries, to obtain \(X\in\mathbb R^{1405\times55}\).
The \(T\)-relevant entries correspond to the 13 Medical Care videos and the 30 male and 36 female users aged 41 or older, giving \(66\times13=858\) entries and \(T(X)=-0.0267\).

% 관측 99.66%

\paragraph{Experimental Setup.}

We set \(\alpha=0.1\) and generate homogeneous missingness with \(p_{ij}\equiv0.98\). We compare ALS with MFCP-Full using the grad score (MFCP-Full-grad) and compute empirical coverage over 500 missingness masks, while varying the ALS rank from 1 to 15. All other details are identical to those in Section~\ref{sec-synthetic}.

\paragraph{Results.}

Figure~\ref{fig:real-homo} reports empirical coverage across hypothesized ranks. For interpretation, we also estimate the rank by minimizing the 10-fold cross-validated RMSE, which gives rank \(1\). Consistent with Table~\ref{tab:homo-results}, MFCP-Full-grad maintains coverage near the target \(0.9\) across all ranks, whereas ALS exhibits increasingly severe undercoverage as the hypothesized rank increases.

\section{Conclusion and Limitations}

We proposed MFCP, the first distribution-free framework for confidence intervals on functionals of partially observed matrices.
MFCP-Full is effective under homogeneous missingness with small missing fractions and can match model-based performance for linear functionals, whereas MFCP-Maj applies broadly to moderate missing fractions and heterogeneous missingness.
Unlike the model-based method, both remain valid under low-rank model misspecification and for nonlinear functionals, including \(T_{\rm var}(X)\).

A main practical limitation of MFCP is the computational cost of optimizing \(T\) over the joint confidence region for \(X_{T,\mis}\), particularly for MFCP-Maj when many \(T\)-relevant entries are missing or \(T\) is complex. In such settings, optimization may be computationally demanding or may fail to certify optimality; heuristic interval choices for these cases are discussed in Appendix~B.1.
MFCP intervals can also be conservative.
Developing tighter, more scalable intervals for broader classes of functionals and larger missing fractions remains an important direction for future work.

% A main practical limitation of MFCP is the computational cost of optimizing \(T\) over the joint confidence region for \(X_{T,\mis}\).
% This is especially challenging for MFCP-Maj because of the majority-vote constraint, particularly when many \(T\)-relevant entries are missing or \(T\) is complex, such as a spectral functional.
% In such cases, the optimizer may fail to certify optimality or require excessive computation time.
% Certified optimization bounds yield conservative endpoints that preserve coverage, whereas best feasible solutions or their midpoints provide heuristic approximations; we compare these choices in Appendix~B.1.
% Beyond computation, MFCP intervals can be conservative, as observed in the experiments.
% Developing tighter and more scalable intervals for broader classes of downstream functionals and settings with larger missing fractions remains an important direction for future work.

%We proposed conformal projection inference for downstream matrix functionals under missingness. The method extends conformalized matrix completion to subset-wise regions, merges them via majority vote, and projects the resulting completion regions through downstream functionals. This yields finite-sample coverage guarantees for quantities computed from incomplete matrices, while supporting functional-adaptive scores and scalable subset-sampling approximations. Future work includes tighter optimization relaxations, adaptive subset sampling, and applications to recommender systems and graph-structured matrix data.

\section*{Acknowledgments}
This work was supported by the National Research Foundation of Korea (NRF) grant funded by the Korea government (MSIT) (RS-2024-00333399, RS-2023-00301976, RS-2026-25607210).

\bibliography{References}

% Supplementary material
\onecolumn
\appendix
\linespread{1.10}\selectfont
\pagestyle{plain}
\let\addcontentsline\SavedAddContentsLine
\setcounter{tocdepth}{2}
\numberwithin{equation}{section}
\counterwithin{algorithm}{section}
\allowdisplaybreaks
\setlength{\jot}{5pt}

\setcounter{figure}{0}
\renewcommand{\thefigure}{S\arabic{figure}}
\setcounter{table}{0}
\renewcommand{\thetable}{S\arabic{table}}

\begin{center}
    \Large\bfseries
    Supplementary Materials for\\
    \textquotedblleft Conformalized Projection Intervals for Downstream Functionals of Partially Observed Matrices\textquotedblright
\end{center}
\makeatletter
\@starttoc{toc}
\makeatother

\section{Proofs}

\subsection{Proof of Theorem 1}

We first establish the following lemma, which adapts the weighted conformal argument of Lemma~3.1 in \citet{gui2023conformalized} to our subset-wise framework.

\begin{apxlemma} \label{lem:1}
Conditional on $\itra$ and $|\mathcal I_{T, \obs}| = N_{T, \obs}$, let $\mathcal B_1, \dots, \mathcal B_{\ncal + 1}$ be mutually disjoint subsets of $\mathcal I_T \setminus \itra$ of size $1 \le r \le N_{T, \mis}$.
For the random test subset $\mathcal S^* \mid \iobs \sim \mathrm{Unif}(\amis)$, we have
\begin{equation} \label{eqn:lem-weight}
\Pb\left(\mathcal S^* = \mathcal B_k \mid \mathcal A_\cal \cup \left\{\mathcal S^*\right\} = \left\{\mathcal B_1, \dots, \mathcal B_{\ncal + 1}\right\}, \itra, |\mathcal I_{T, \obs}| = N_{T, \obs} \right) = w_{\mathcal B_k},
\end{equation}
for each $k = 1, \dots, \ncal + 1$, where the weights are defined as \(w_{\mathcal B_k} := \tfrac{h_{\mathcal B_k}}{\sum_{\ell = 1}^{\ncal + 1} h_{\mathcal B_\ell}}\).
\end{apxlemma}

\begin{proof}
First, define $\mathcal I_{T, \tra} := \mathcal I_T \cap \itra$ and $\mathcal I_{T^c, \tra} := \mathcal I_T^c \cap \itra$.
Since $\mathcal I_{T^c, \tra}$ is independent of $\mathcal I_{T, \obs}, \mathcal I_{T, \tra}, \mathcal A_{\cal}$, and $\mathcal S^*$, the left-hand side of \eqref{eqn:lem-weight} is equal to
\[
\Pb\left(\mathcal S^* = \mathcal B_k \mid \mathcal A_\cal \cup \left\{\mathcal S^*\right\} = \left\{\mathcal B_1, \dots, \mathcal B_{\ncal + 1}\right\}, \mathcal I_{T, \tra}, |\mathcal I_{T, \obs}| = N_{T, \obs} \right).
\]
By the definition of conditional probability,
\begin{align}
&\Pb\left(\mathcal S^* = \mathcal B_k \mid \mathcal A_\cal \cup \left\{\mathcal S^*\right\} = \left\{\mathcal B_1, \dots, \mathcal B_{\ncal + 1}\right\}, \mathcal I_{T, \tra} = \mathcal I_0, |\mathcal I_{T, \obs}| = N_{T, \obs} \right) \nonumber \\
&= \frac{\Pb\left(\mathcal S^* = \mathcal B_k, \mathcal A_{\cal} = \left\{\mathcal B_1, \dots, \mathcal B_{k-1}, \mathcal B_{k+1}, \dots, \mathcal B_{\ncal + 1}\right\} \mid \mathcal I_{T, \tra} = \mathcal I_0, |\mathcal I_{T, \obs}| = N_{T, \obs} \right)}{\Pb\left(\mathcal A_\cal \cup \left\{\mathcal S^*\right\} = \left\{\mathcal B_1, \dots, \mathcal B_{\ncal + 1}\right\} \mid \mathcal I_{T, \tra} = \mathcal I_0, |\mathcal I_{T, \obs}| = N_{T, \obs}\right)} \nonumber \\
&= \frac{\Pb\left(\mathcal S^* = \mathcal B_k, \mathcal A_{\cal} = \left\{\mathcal B_1, \dots, \mathcal B_{k-1}, \mathcal B_{k+1}, \dots, \mathcal B_{\ncal + 1}\right\} \mid \mathcal I_{T, \tra} = \mathcal I_0, |\mathcal I_{T, \obs}| = N_{T, \obs} \right)}{\sum_{\ell = 1}^{\ncal + 1} \Pb\left(\mathcal S^* = \mathcal B_\ell, \mathcal A_{\cal} = \left\{\mathcal B_1, \dots, \mathcal B_{\ell-1}, \mathcal B_{\ell+1}, \dots, \mathcal B_{\ncal + 1}\right\} \mid \mathcal I_{T, \tra} = \mathcal I_0, |\mathcal I_{T, \obs}| = N_{T, \obs} \right) }. \label{eqn:lem-eq-1}
\end{align}
It therefore suffices to compute
\[
\Pb\left(\mathcal S^* = \mathcal B_\ell, \mathcal A_{\cal} = \left\{\mathcal B_1, \dots, \mathcal B_{\ell-1}, \mathcal B_{\ell+1}, \dots, \mathcal B_{\ncal + 1}\right\} \mid \mathcal I_{T, \tra} = \mathcal I_0, |\mathcal I_{T, \obs}| = N_{T, \obs} \right)
\]
for each $\ell = 1, \dots, \ncal + 1$. Define $\mathcal I_1 := \left(\bigcup_{\ell'=1}^{\ncal + 1} \mathcal B_{\ell'}\right) \setminus \mathcal B_\ell$. Then,
\begin{align}
&\Pb\left(\mathcal S^* = \mathcal B_\ell, \mathcal A_{\cal} = \left\{\mathcal B_1, \dots, \mathcal B_{\ell-1}, \mathcal B_{\ell+1}, \dots, \mathcal B_{\ncal + 1}\right\} \mid \mathcal I_{T, \tra} = \mathcal I_0, |\mathcal I_{T, \obs}| = N_{T, \obs} \right) \nonumber \\
&= \Pb\left(\mathcal S^* = \mathcal B_\ell \mid \mathcal A_{\cal} = \left\{\mathcal B_1, \dots, \mathcal B_{\ell-1}, \mathcal B_{\ell+1}, \dots, \mathcal B_{\ncal + 1}\right\},  \mathcal I_{T, \tra} = \mathcal I_0, |\mathcal I_{T, \obs}| = N_{T, \obs} \right) \nonumber \\
& \qquad \cdot \, \Pb\left( \mathcal A_{\cal} = \left\{\mathcal B_1, \dots, \mathcal B_{\ell-1}, \mathcal B_{\ell+1}, \dots, \mathcal B_{\ncal + 1}\right\} \mid \mathcal I_{T, \tra} = \mathcal I_0, |\mathcal I_{T, \obs}| = N_{T, \obs} \right) \nonumber \\
&= \frac{1}{|\amis|} \cdot \Pb\left( \mathcal A_{\cal} = \left\{\mathcal B_1, \dots, \mathcal B_{\ell-1}, \mathcal B_{\ell+1}, \dots, \mathcal B_{\ncal + 1}\right\} \mid \mathcal I_{T, \tra} = \mathcal I_0, |\mathcal I_{T, \obs}| = N_{T, \obs} \right) \nonumber \\
&= \frac{1}{|\amis|} \cdot \frac{\Pb\left(\mathcal A_{\cal} = \left\{\mathcal B_1, \dots, \mathcal B_{\ell-1}, \mathcal B_{\ell+1}, \dots, \mathcal B_{\ncal + 1}\right\}, \mathcal I_{T, \tra} = \mathcal I_0, |\mathcal I_{T, \obs}| = N_{T, \obs}\right)}{\Pb\left(\mathcal I_{T, \tra} = \mathcal I_0, |\mathcal I_{T, \obs}| = N_{T, \obs}\right)} \nonumber \\
&= \frac{1}{|\amis|} \cdot \frac{\Pb\left(\mathcal A_{\cal} = \left\{\mathcal B_1, \dots, \mathcal B_{\ell-1}, \mathcal B_{\ell+1}, \dots, \mathcal B_{\ncal + 1}\right\}, \mathcal I_{T, \obs} = \mathcal I_0 \cup \mathcal I_1\right)}{\Pb\left(\mathcal I_{T, \tra} = \mathcal I_0, |\mathcal I_{T, \obs}| = N_{T, \obs}\right)} \label{eqn:lem-eq-2}
\end{align}
where the second equality follows from $\mathcal S^* \mid \iobs \sim \mathrm{Unif}(\amis)$.

\medskip
\noindent
Because $\mathcal S_1,\dots, \mathcal S_{\ncal}$ are sampled uniformly without replacement from $\mathcal I_{T, \obs}$, we have
\begin{gather}
    \Pb\left(\mathcal A_{\cal} = \left\{\mathcal B_1, \dots, \mathcal B_{\ell-1}, \mathcal B_{\ell+1}, \dots, \mathcal B_{\ncal + 1}\right\} \mid \mathcal I_{T, \obs} = \mathcal I_0 \cup \mathcal I_1\right) = \frac{(N_{T, \obs} - N_{\cal})! \cdot (r!)^{\ncal} \cdot \ncal !}{N_{T, \obs}!}, \label{eqn:lem-eq-3} \\
    \Pb\left(\mathcal I_{T, \tra} = \mathcal I_0 \mid \mathcal I_{T, \obs} = \mathcal I_0 \cup \mathcal I_1\right) = \frac{(N_{T, \obs} - N_{\cal})! \cdot N_\cal !}{N_{T, \obs}!} \label{eqn:lem-eq-4},
\end{gather}
where $N_\cal := |\mathcal I_1| = r\ncal$.
It follows from \eqref{eqn:lem-eq-3} that
\begin{align*}
&\Pb\left(\mathcal A_{\cal} = \left\{\mathcal B_1, \dots, \mathcal B_{\ell-1}, \mathcal B_{\ell+1}, \dots, \mathcal B_{\ncal + 1}\right\}, \mathcal I_{T, \obs} = \mathcal I_0 \cup \mathcal I_1\right) \\
&= \Pb\left(\mathcal I_{T, \obs} = \mathcal I_0 \cup \mathcal I_1\right) \cdot \frac{(N_{T, \obs} - N_{\cal})! \cdot (r!)^{\ncal} \cdot \ncal !}{N_{T, \obs}!},
\end{align*}
while \eqref{eqn:lem-eq-4} gives
\begin{align*}
\Pb\left(\mathcal I_{T, \tra} = \mathcal I_0, |\mathcal I_{T, \obs}| = N_{T, \obs}\right) &= \sum_{\substack{ \mathcal C \subseteq \mathcal I_T \setminus \mathcal I_0 \\ |\mathcal C| = N_{\cal}}} \Pb\left(\mathcal I_{T, \tra} = \mathcal I_0, \mathcal I_{T, \obs} = \mathcal I_0 \cup \mathcal C\right) \\
&= \sum_{\substack{ \mathcal C \subseteq \mathcal I_T \setminus \mathcal I_0 \\ |\mathcal C| = N_{\cal}}} \Pb\left(\mathcal I_{T, \obs} = \mathcal I_0 \cup \mathcal C\right) \cdot \Pb\left(\mathcal I_{T, \tra} = \mathcal I_0 \mid \mathcal I_{T, \obs} = \mathcal I_0 \cup \mathcal C\right) \\
&= \frac{(N_{T, \obs} - N_{\cal})! \cdot N_\cal !}{N_{T, \obs}!} \cdot \sum_{\substack{ \mathcal C \subseteq \mathcal I_T \setminus \mathcal I_0 \\ |\mathcal C| = N_{\cal}}} \Pb\left(\mathcal I_{T, \obs} = \mathcal I_0 \cup \mathcal C\right).
\end{align*}
Therefore, by \eqref{eqn:lem-eq-2},
\begin{align*}
&\Pb\left(\mathcal S^* = \mathcal B_\ell, \mathcal A_{\cal} = \left\{\mathcal B_1, \dots, \mathcal B_{\ell-1}, \mathcal B_{\ell+1}, \dots, \mathcal B_{\ncal + 1}\right\} \mid \mathcal I_{T, \tra} = \mathcal I_0, |\mathcal I_{T, \obs}| = N_{T, \obs} \right) \\
&= \frac{(r!)^{\ncal} \cdot \ncal !}{|\amis| \cdot N_{\cal}!} \cdot \frac{\Pb\left(\mathcal I_{T, \obs} = \mathcal I_0 \cup \mathcal I_1\right)}{\sum_{\substack{ \mathcal C \subseteq \mathcal I_T \setminus \mathcal I_0 \\ |\mathcal C| = N_{\cal}}} \Pb\left(\mathcal I_{T, \obs} = \mathcal I_0 \cup \mathcal C\right)} \\
&= \frac{(r!)^{\ncal} \cdot \ncal !}{|\amis| \cdot N_{\cal}!} \cdot \frac{\prod_{(i, j) \in (\mathcal I_0 \cup \mathcal I_1)} p_{ij} \cdot \prod_{(i, j) \in \mathcal I_T \setminus (\mathcal I_0 \cup \mathcal I_1)} (1-p_{ij})}{\sum_{\substack{ \mathcal C \subseteq \mathcal I_T \setminus \mathcal I_0 \\ |\mathcal C| = N_{\cal}}} \prod_{(i, j) \in (\mathcal I_0 \cup \mathcal C)} p_{ij} \cdot \prod_{(i, j) \in \mathcal I_T \setminus (\mathcal I_0 \cup \mathcal C)} (1-p_{ij})} \\
&= \frac{(r!)^{\ncal} \cdot \ncal !}{|\amis| \cdot N_{\cal}!} \cdot \frac{\prod_{(i, j) \in \mathcal I_1} \frac{p_{ij}}{1-p_{ij}}}{\sum_{\substack{ \mathcal C \subseteq \mathcal I_T \setminus \mathcal I_0 \\ |\mathcal C| = N_{\cal}}} \prod_{(i, j) \in \mathcal C} \frac{p_{ij}}{1-p_{ij}}} \\
&= \frac{(r!)^{\ncal} \cdot \ncal !}{|\amis| \cdot N_{\cal}!} \cdot \frac{\prod_{(i, j) \in \cup_{\ell'=1}^{\ncal + 1} \mathcal B_{\ell'}} \frac{p_{ij}}{1-p_{ij}}}{\sum_{\substack{ \mathcal C \subseteq \mathcal I_T \setminus \mathcal I_0 \\ |\mathcal C| = N_{\cal}}} \prod_{(i, j) \in \mathcal C} \frac{p_{ij}}{1-p_{ij}}} \cdot \prod_{(i, j) \in \mathcal B_\ell} \frac{1-p_{ij}}{p_{ij}}.
\end{align*}
Finally, by \eqref{eqn:lem-eq-1},
\begin{align*}
&\Pb\left(\mathcal S^* = \mathcal B_k \mid \mathcal A_\cal \cup \left\{\mathcal S^*\right\} = \left\{\mathcal B_1, \dots, \mathcal B_{\ncal + 1}\right\}, \mathcal I_{T, \tra} = \mathcal I_0, |\mathcal I_{T, \obs}| = N_{T, \obs} \right) \\
&= \frac{ \prod_{(i, j) \in \mathcal B_k} \frac{1-p_{ij}}{p_{ij}}}{\sum_{\ell=1}^{\ncal + 1} \prod_{(i, j) \in \mathcal B_\ell} \frac{1-p_{ij}}{p_{ij}}} = \frac{h_{\mathcal B_k}}{\sum_{\ell=1}^{\ncal + 1} h_{\mathcal B_\ell}} = w_{\mathcal B_k}.
\end{align*}
\end{proof}

The proof of Theorem~1 follows the argument used in the proof of Theorem~2 of \citet{gui2023conformalized}, adapted to our subset-wise framework.

\begin{proof}[Proof of Theorem 1]
First, observe that
\begin{align*}
\Eb\left[H_{T, r}(X; \widehat C, \iobs)\right] &= \Eb\left[\frac{1}{|\amis|} \sum_{\mathcal S \in \amis} \mathbf 1\left\{X_{\mathcal S} \in \widehat C_{\mathcal S}(X_\obs)\right\}\right] \\
&= \Pb\left(X_{\mathcal S^*} \in \widehat C_{\mathcal S^*}(X_\obs)\right) = \Pb\left(R_{\mathcal S^*} \le \widehat q_{\mathcal S^*}\right),
\end{align*}
where $R_{\mathcal S} := \rho_{\mathcal S}(X_{\mathcal S}; \widehat X, \widehat s)$ and $\widehat w_{\mathcal S} := \frac{\widehat h_{\mathcal S}}{\sum_{\mathcal S' \in \mathcal A_\cal \cup \{\mathcal S^*\}} \widehat h_{\mathcal S'}}$ for each $\mathcal S \in \mathcal A_\cal \cup \{\mathcal S^*\}$, and
\[
\widehat q_{\mathcal S^*} := \q_{1-\asub}\left(\sum_{\mathcal S \in \mathcal A_\cal} \widehat w_{\mathcal S} \cdot \delta_{R_{\mathcal S}} + \widehat w_{\mathcal S^*} \cdot \delta_{+\infty} \right).
\]
By Lemma~\ref{lem:1} and Corollary~1 of \citet{wcp}, for any $\alpha' \in (0, 1)$,
\begin{align*}
\Pb\left( R_{\mathcal S^*} \le \q_{1-\alpha'}\left(\sum_{\mathcal S \in \mathcal A_\cal \cup \{\mathcal S^*\}} w_{\mathcal S} \cdot \delta_{R_{\mathcal S}} \right) \, \middle| \, \itra, \mathcal A_{\cal} \cup \{\mathcal S^*\} \right) \ge 1-\alpha',
\end{align*}
where $w_{\mathcal S} := \frac{h_{\mathcal S}}{\sum_{\mathcal S' \in \mathcal A_\cal \cup \{\mathcal S^*\}} h_{\mathcal S'}}$ for each $\mathcal S \in \mathcal A_\cal \cup \{\mathcal S^*\}$.
Moreover, we have
\[
d_{\rm TV}\left(\sum_{\mathcal S \in \mathcal A_\cal \cup \{\mathcal S^*\}} \widehat w_{\mathcal S} \cdot \delta_{R_{\mathcal S}}, \sum_{\mathcal S \in \mathcal A_\cal \cup \{\mathcal S^*\}} w_{\mathcal S} \cdot \delta_{R_{\mathcal S}}\right) \le \frac12 \sum_{\mathcal S \in \mathcal A_\cal \cup \{\mathcal S^*\}} \left|\widehat w_{\mathcal S} - w_{\mathcal S}\right| = \Delta_{T, r},
\]
and consequently,
\begin{align*}
    \widehat q_{\mathcal S^*} = \q_{1-\asub}\left(\sum_{\mathcal S \in \mathcal A_\cal} \widehat w_{\mathcal S} \cdot \delta_{R_{\mathcal S}} + \widehat w_{\mathcal S^*} \cdot \delta_{+\infty} \right) 
    & \ge \q_{1-\asub}\left(\sum_{\mathcal S \in \mathcal A_\cal \cup \{\mathcal S^*\}} \widehat w_{\mathcal S} \cdot \delta_{R_{\mathcal S}} \right) \\
    &\ge \underbrace{\q_{1-\asub - \Delta_{T, r}}\left(\sum_{\mathcal S \in \mathcal A_\cal \cup \{\mathcal S^*\}} w_{\mathcal S} \cdot \delta_{R_{\mathcal S}}\right)}_{(*)},
\end{align*}
where $(*)$ is interpreted as $-\infty$ if $\asub + \Delta_{T, r} > 1$.
Therefore, setting $\alpha' = \asub + \Delta_{T, r}$ yields
\begin{align*}
\Pb\left(R_{\mathcal S^*} \le \widehat q_{\mathcal S^*}\right) &= \Eb\left[\Pb\left(R_{\mathcal S^*} \le \widehat q_{\mathcal S^*} \mid \itra, \mathcal A_\cal \cup \{\mathcal S^*\} \right)\right] \\
&\ge \Eb\left[\Pb\left( R_{\mathcal S^*} \le \q_{1-\asub - \Delta_{T, r}}\left(\sum_{\mathcal S \in \mathcal A_\cal \cup \{\mathcal S^*\}} w_{\mathcal S} \cdot \delta_{R_{\mathcal S}} \right) \, \middle| \, \itra, \mathcal A_{\cal} \cup \{\mathcal S^*\} \right)\right] \\
&\ge \Eb[\max\{0, 1-\asub - \Delta_{T, r}\}] \ge 1-\asub - \Eb[\Delta_{T, r}],
\end{align*}
where the conditional argument is valid because $\Delta_{T, r}$ is determined by $\itra$ and $\mathcal A_\cal \cup \{\mathcal S^*\}$.
\end{proof}

\subsection{Proof of Theorem 2}

By Theorem~1 and Markov's inequality, it follows that
\begin{align*}
\Pb\left(X \notin \mathcal R_{T, r}(X_\obs)\right) &= \Pb\left(H_{T, r}(X; \widehat C, \iobs) \le \frac12\right) \\
&= \Pb\left(1 - H_{T, r}(X; \widehat C, \iobs) \ge \frac12\right) \\
&\le 2\Eb\left[1 - H_{T, r}(X; \widehat C, \iobs)\right] \le 2\asub + 2\Eb\left[\Delta_{T, r}\right],
\end{align*}
and hence $\Pb\left(X \in \mathcal R_{T, r}(X_\obs)\right) \ge 1 - 2\asub - 2\Eb\left[\Delta_{T, r}\right]$.

\subsection{Proof of Theorem 3}

For each sampled subset $\mathcal B_1, \dots, \mathcal B_{\nsub}$, since $\Pb\left(\mathcal B_\ell = \mathcal S \mid \iobs\right) = 1/|\amis|$ for all $\mathcal S \in \amis$, we have
\begin{align*}
\Eb\left[\widehat H_{T,r}(X; \widehat C, \iobs) \Bigm| \iobs, \widehat C \right] &= \frac{1}{\nsub} \sum_{\ell = 1}^{\nsub} \Pb\left(X_{\mathcal B_\ell} \in \widehat C_{\mathcal B_\ell}(X_\obs) \Bigm| \iobs, \widehat C \right) \\
&= \frac{1}{\nsub} \sum_{\ell = 1}^{\nsub} \frac{1}{|\amis|} \sum_{\mathcal S \in \amis} \mathbf 1\left\{X_{\mathcal S} \in \widehat C_{\mathcal S}(X_\obs)\right\} \\
&= \frac{1}{|\amis|} \sum_{\mathcal S \in \amis} \mathbf 1\left\{X_{\mathcal S} \in \widehat C_{\mathcal S}(X_\obs)\right\} = H_{T, r}(X; \widehat C, \iobs).
\end{align*}
Hence, Theorem~1 implies that
\[
\Eb\left[\widehat H_{T,r}(X; \widehat C, \iobs)\right] = \Eb\left[H_{T, r}(X; \widehat C, \iobs)\right] \ge 1-\asub - \Eb\left[\Delta_{T, r}\right].
\]
Since $U \sim \mathrm{Unif}(0, 1)$ is independent of $\iobs, \widehat C, \{\mathcal B_\ell\}_{\ell = 1}^{\nsub}$, we have
\begin{align*}
\Pb\left(X \notin \widehat{\mathcal R}_{T, r}(X_\obs) \Bigm| \iobs, \widehat C, \{\mathcal B_\ell\}_{\ell = 1}^{\nsub} \right) &= \Pb\left( \widehat H_{T,r}(X; \widehat C, \iobs) \le \frac12 + \frac{U}2 \Bigm| \iobs, \widehat C, \{\mathcal B_\ell\}_{\ell = 1}^{\nsub} \right) \\
&= \Pb\left( U \ge 2\widehat H_{T,r}(X; \widehat C, \iobs) - 1 \Bigm| \iobs, \widehat C, \{\mathcal B_\ell\}_{\ell = 1}^{\nsub} \right) \\
&= \min\left\{1, \, 2 - 2\widehat H_{T,r}(X; \widehat C, \iobs)\right\} \\
&\le 2 \left(1 - \widehat H_{T,r}(X; \widehat C, \iobs)\right).
\end{align*}
Taking expectations, we finally obtain
\begin{align*}
\Pb\left(X \in \widehat{\mathcal R}_{T, r}(X_\obs)\right) &= 1 - \Eb\left[\Pb\left(X \notin \widehat{\mathcal R}_{T, r}(X_\obs) \Bigm| \iobs, \widehat C, \{\mathcal B_\ell\}_{\ell = 1}^{\nsub} \right)\right] \\
&\ge 1 - 2\Eb\left[1 - \widehat H_{T,r}(X; \widehat C, \iobs)\right] \ge 1 - 2\asub - 2\Eb\left[\Delta_{T, r}\right].
\end{align*}

% ============================================================
% B. Additional Numerical Experiments
% ============================================================
\section{Additional Numerical Experiments}

\subsection{Computational Scalability and Endpoint Approximations for MFCP} \label{sec-scalability}

In this subsection, we investigate the computational scalability of MFCP, with the primary goal of identifying where its computational bottleneck arises as the overall matrix dimensions or the number of \(T\)-relevant entries increases. We separate matrix-completion and projection runtimes, compare MFCP-Full and MFCP-Maj under small missingness, and examine MFCP-Maj under moderate missingness. We also study how the choice of optimizer stopping rule and endpoint approximation affects the resulting intervals when optimality is not certified.

\subsubsection{Endpoint Approximations without Certified Optimality}

For a joint confidence region \(\mathcal R \subset \mathbb R^{n \times m}\), the exact projected interval is
\[
\widehat C_T^* := \operatorname{Proj}_T(\mathcal R) =
[L^*,U^*],
\qquad \text{where} \qquad
L^*:=\inf_{Z\in\mathcal R}T(Z),
\quad
U^*:=\sup_{Z\in\mathcal R}T(Z).
\]
If the chosen optimizer reaches the time limit before certifying optimality, it returns an incumbent objective value and a certified objective bound for each endpoint optimization.
The incumbent is the best objective value attained by any feasible solution found by the optimizer.
The objective bound is a certified lower bound on the optimal value for a minimization problem and a certified upper bound for a maximization problem.
Let \(L_{\mathrm{inc}}\) and \(L_{\mathrm{bd}}\) denote the incumbent and objective bound for the minimization problem, respectively, and let \(U_{\mathrm{inc}}\) and \(U_{\mathrm{bd}}\) denote their counterparts for the maximization problem.
It follows that
\[
L_{\mathrm{bd}}
\le
L^*
\le
L_{\mathrm{inc}},
\qquad
U_{\mathrm{inc}}
\le
U^*
\le
U_{\mathrm{bd}}.
\]

\begin{table}[!htbp]
\centering
\begin{tabular}{c|c|c|c}
\toprule
 & \texttt{incumbent} & \texttt{midpoint} & \texttt{objbound} \\
\midrule
Interval formula
&
\(\widehat C_T^{\mathrm{inc}}
:=
[L_{\mathrm{inc}},U_{\mathrm{inc}}]\)
&
\(\widehat C_T^{\mathrm{mid}}
:=
\left[
\frac{L_{\mathrm{bd}}+L_{\mathrm{inc}}}{2},
\frac{U_{\mathrm{inc}}+U_{\mathrm{bd}}}{2}
\right]\)
&
\(\widehat C_T^{\mathrm{bd}}
:=
[L_{\mathrm{bd}},U_{\mathrm{bd}}]\)
\\
\bottomrule
\end{tabular}
\caption{Three endpoint approximations without certified optimality.}
\label{tab:endpoint-approximations}
\end{table}

Using these solver outputs, we consider three choices for the projected interval endpoints listed in Table~\ref{tab:endpoint-approximations}.
By construction, these intervals are nested as
\(
\widehat C_T^{\mathrm{inc}}
\subseteq
\widehat C_T^{\mathrm{mid}}
\subseteq
\widehat C_T^{\mathrm{bd}},
\)
and hence become progressively wider in the order \texttt{incumbent}, \texttt{midpoint}, and \texttt{objbound}.
The \texttt{incumbent} interval is the shortest, but it does not preserve the coverage guarantee unless optimality is attained since \(\widehat C_T^{\mathrm{inc}} \subseteq \widehat C_T^*\).
In contrast, the \texttt{objbound} interval is a certified outer approximation because
\(
\widehat C_T^*
\subseteq
\widehat C_T^{\mathrm{bd}},
\)
and therefore preserves the coverage guarantee, although it may be conservative.
When optimality is not certified, the \texttt{midpoint} interval provides a natural heuristic compromise between \texttt{incumbent} and \texttt{objbound}.

When both endpoint problems are solved to optimality, the incumbent and objective bound coincide, and all three intervals reduce to \(\widehat C_T^*\).
Even without certified optimality, if the optimization gaps satisfy $L_{\mathrm{inc}}-L_{\mathrm{bd}}\le\varepsilon$ and $U_{\mathrm{bd}}-U_{\mathrm{inc}}\le\varepsilon$ for a small tolerance \(\varepsilon>0\), the three choices yield nearly identical intervals.
Accordingly, we use the \texttt{objbound} interval in the main experiments because it preserves the validity guarantee, although it may be more conservative than \(\widehat C_T^*\).
We compare all three choices below in terms of empirical coverage, interval length, and computational cost.

\subsubsection{Runtime Comparison under Small Missingness}

We first examine the computational cost of the MFCP methods under small missingness, where both MFCP-Full and MFCP-Maj are applicable.
We use the setup from the main experiments, with homogeneous missingness \(p_{ij}\equiv0.98\) and target \(T_{\mathrm{mean}}(X)\).
Both the true rank and the hypothesized ALS rank are set to \(20\), and we consider the grad-\(\ell_2\) score with \(t=0.5\).
For each configuration, we generate one true matrix and \(100\) independent missingness patterns.
All optimization problems are solved using Gurobi, with detailed settings provided in Appendix~\ref{sec-experiment-setup}.

Because the endpoint problems may take an unpredictable amount of time to reach optimality, or may not reach it within a practical runtime, we impose stopping rules on both the lower- and upper-endpoint optimizations.
Their absolute optimality gaps are defined as \(L_{\mathrm{inc}}-L_{\mathrm{bd}}\) and \(U_{\mathrm{bd}}-U_{\mathrm{inc}}\), respectively.
We compare the two stopping rules summarized in Table~\ref{tab:optimizer-stopping-rules}.
The first uses a fixed time limit of \(60\) seconds without an absolute-gap criterion.
The second terminates each endpoint optimization when its absolute gap falls below \(0.01\) or its runtime reaches \(300\) seconds.
For each rule, we compare the \texttt{incumbent}, \texttt{midpoint}, and \texttt{objbound} intervals from Table~\ref{tab:endpoint-approximations} in terms of empirical coverage, interval length, and computational cost.
We also compare MFCP-Full and MFCP-Maj by separately reporting matrix-completion and projection optimization times.

\begin{table}[!htbp]
\centering
\begin{tabular}{c|c|c}
\toprule
 & Time limit & Absolute-gap tolerance \\
\midrule
\texttt{60s}
& \(60\) seconds
& None \\
\texttt{300s+tol}
& \(300\) seconds
& \(0.01\) \\
\bottomrule
\end{tabular}
\caption{Two optimizer stopping rules.}
\label{tab:optimizer-stopping-rules}
\end{table}

\noindent
To distinguish the computational effects of the overall matrix dimension ($n \times m$) and the number of \(T\)-relevant entries ($|\mathcal I_T|$), we consider the following two scaling regimes.

\begin{itemize}
    \item \textbf{Increasing the overall matrix size with a fixed number of \(T\)-relevant entries.}
    We fix \(\mathcal I_1=\{1,\ldots,25\}\), \(\mathcal I_2=\{26,\ldots,50\}\), and \(\mathcal J=\{1,\ldots,10\}\), and vary
    \[
    n=m\in\{50,500,5000\}.
    \]
    Thus, the number of \(T\)-relevant entries remains fixed at \(|\mathcal I_T| = (|\mathcal I_1|+|\mathcal I_2|)|\mathcal J|=500\).
    This regime isolates the effect of the overall matrix size, which primarily influences the computational cost of matrix completion.

    \item \textbf{Increasing the number of \(T\)-relevant entries with a fixed overall matrix size.}
    We fix \(n=m=500\), \(\mathcal I_1=\{1,\ldots,25\}\), and \(\mathcal I_2=\{26,\ldots,50\}\), and vary
    \[
    \mathcal J
    \in
    \left\{
    \{1,\ldots,5\},
    \{1,\ldots,10\},
    \{1,\ldots,15\},
    \{1,\ldots,20\}
    \right\}.
    \]
    The corresponding numbers of \(T\)-relevant entries are \(250\), \(500\), \(750\), and \(1000\), respectively.
    This regime isolates the effect of the number of \(T\)-relevant entries, which directly influences the difficulty of the projection problem.
\end{itemize}

\begin{table*}[!htbp]
\centering
\resizebox{\textwidth}{!}{%
\begin{tabular}{c|c|c|ccc|ccc}
\toprule
\multirow{2}{*}{Method}
& \multirow{2}{*}{Metric}
& \multirow{2}{*}{Endpoint choice}
& \multicolumn{3}{c|}{\texttt{60s}}
& \multicolumn{3}{c}{\texttt{300s+tol}} \\
\cmidrule(r){4-6}
\cmidrule(l){7-9}
&
&
& \(n=m=50\)
& \(n=m=500\)
& \(n=m=5000\)
& \(n=m=50\)
& \(n=m=500\)
& \(n=m=5000\) \\
\midrule

\multirow{8}{*}{MFCP-Full}
& \multirow{3}{*}{Length}
& \texttt{incumbent}
& 0.189 & 0.017 & 0.012
& 0.189 & 0.017 & 0.012 \\

&
& \texttt{midpoint}
& 0.189 & 0.017 & 0.012
& 0.189 & 0.017 & 0.012 \\

&
& \texttt{objbound}
& 0.189 & 0.017 & 0.012
& 0.189 & 0.017 & 0.012 \\

\cmidrule(r){2-9}

& \multirow{3}{*}{Coverage}
& \texttt{incumbent}
& 0.96 & 0.97 & 0.97
& 0.96 & 0.97 & 0.97 \\

&
& \texttt{midpoint}
& 0.96 & 0.97 & 0.97
& 0.96 & 0.97 & 0.97 \\

&
& \texttt{objbound}
& 0.96 & 0.97 & 0.97
& 0.96 & 0.97 & 0.97 \\

\cmidrule(r){2-9}

& \multicolumn{2}{c|}{Time-limit rate}
& 0.00 & 0.00 & 0.00
& 0.00 & 0.00 & 0.00 \\

& \multicolumn{2}{c|}{Mean projection runtime (s)}
& 0.007 & 0.006 & 0.008
& 0.020 & 0.005 & 0.008 \\

\midrule

\multirow{8}{*}{MFCP-Maj}
& \multirow{3}{*}{Length}
& \texttt{incumbent}
& 0.272 & 0.026 & 0.016
& 0.268 & 0.025 & 0.015 \\

&
& \texttt{midpoint}
& 0.272 & 0.026 & 0.016
& 0.274 & 0.030 & 0.020 \\

&
& \texttt{objbound}
& 0.272 & 0.026 & 0.016
& 0.281 & 0.036 & 0.024 \\

\cmidrule(r){2-9}

& \multirow{3}{*}{Coverage}
& \texttt{incumbent}
& 1.00 & 0.99 & 1.00
& 0.99 & 0.99 & 0.99 \\

&
& \texttt{midpoint}
& 1.00 & 0.99 & 1.00
& 0.99 & 1.00 & 1.00 \\

&
& \texttt{objbound}
& 1.00 & 0.99 & 1.00
& 1.00 & 1.00 & 1.00 \\

\cmidrule(r){2-9}

& \multicolumn{2}{c|}{Time-limit rate}
& 0.00 & 0.00 & 0.00
& 0.00 & 0.00 & 0.00 \\

& \multicolumn{2}{c|}{Mean projection runtime (s)}
& 1.739 & 2.479 & 2.727
& 1.117 & 0.296 & 0.292 \\

\midrule

\multicolumn{3}{c|}{Matrix-completion time (s)}
& 0.300 & 0.492 & 13.494
& 0.300 & 0.492 & 13.494 \\

\bottomrule
\end{tabular}%
}
\caption{Interval performance and computational costs under small missingness as the overall matrix size increases with the number of \(T\)-relevant entries fixed. The time-limit rate is the proportion of replicates in which at least one endpoint optimization reaches the time limit, and the mean projection runtime is the average sum of the lower- and upper-endpoint runtimes.}
\label{tab:small-missing-matrix-size}
\end{table*}

\begin{table*}[!htbp]
\centering
\resizebox{\textwidth}{!}{%
\begin{tabular}{c|c|c|cccc|cccc}
\toprule
\multirow{2}{*}{Method}
& \multirow{2}{*}{Metric}
& \multirow{2}{*}{Endpoint choice}
& \multicolumn{4}{c|}{\texttt{60s}}
& \multicolumn{4}{c}{\texttt{300s+tol}} \\
\cmidrule(r){4-7}
\cmidrule(l){8-11}
&
&
& \(|\mathcal J|=5\)
& \(|\mathcal J|=10\)
& \(|\mathcal J|=15\)
& \(|\mathcal J|=20\)
& \(|\mathcal J|=5\)
& \(|\mathcal J|=10\)
& \(|\mathcal J|=15\)
& \(|\mathcal J|=20\) \\
\midrule

\multirow{8}{*}{MFCP-Full}
& \multirow{3}{*}{Length}
& \texttt{incumbent}
& 0.016 & 0.017 & 0.017 & 0.015
& 0.016 & 0.017 & 0.017 & 0.015 \\

&
& \texttt{midpoint}
& 0.016 & 0.017 & 0.017 & 0.015
& 0.016 & 0.017 & 0.017 & 0.015 \\

&
& \texttt{objbound}
& 0.016 & 0.017 & 0.017 & 0.015
& 0.016 & 0.017 & 0.017 & 0.015 \\

\cmidrule(r){2-11}

& \multirow{3}{*}{Coverage}
& \texttt{incumbent}
& 0.96 & 0.97 & 0.99 & 0.99
& 0.96 & 0.97 & 0.99 & 0.99 \\

&
& \texttt{midpoint}
& 0.96 & 0.97 & 0.99 & 0.99
& 0.96 & 0.97 & 0.99 & 0.99 \\

&
& \texttt{objbound}
& 0.96 & 0.97 & 0.99 & 0.99
& 0.96 & 0.97 & 0.99 & 0.99 \\

\cmidrule(r){2-11}

& \multicolumn{2}{c|}{Time-limit rate}
& 0.00 & 0.00 & 0.00 & 0.00
& 0.00 & 0.00 & 0.00 & 0.00 \\

& \multicolumn{2}{c|}{Mean projection runtime (s)}
& 0.006 & 0.007 & 0.009 & 0.010
& 0.006 & 0.007 & 0.008 & 0.010 \\

\midrule

\multirow{8}{*}{MFCP-Maj}
& \multirow{3}{*}{Length}
& \texttt{incumbent}
& 0.024 & 0.026 & 0.024 & 0.021
& 0.023 & 0.025 & 0.023 & 0.020 \\

&
& \texttt{midpoint}
& 0.024 & 0.026 & 0.024 & 0.021
& 0.026 & 0.030 & 0.029 & 0.027 \\

&
& \texttt{objbound}
& 0.024 & 0.026 & 0.024 & 0.021
& 0.030 & 0.036 & 0.036 & 0.033 \\

\cmidrule(r){2-11}

& \multirow{3}{*}{Coverage}
& \texttt{incumbent}
& 0.96 & 0.99 & 1.00 & 1.00
& 0.96 & 0.99 & 1.00 & 1.00 \\

&
& \texttt{midpoint}
& 0.96 & 0.99 & 1.00 & 1.00
& 0.97 & 1.00 & 1.00 & 1.00 \\

&
& \texttt{objbound}
& 0.96 & 0.99 & 1.00 & 1.00
& 0.97 & 1.00 & 1.00 & 1.00 \\

\cmidrule(r){2-11}

& \multicolumn{2}{c|}{Time-limit rate}
& 0.00 & 0.00 & 0.00 & 0.00
& 0.00 & 0.00 & 0.00 & 0.00 \\

& \multicolumn{2}{c|}{Mean projection runtime (s)}
& 0.192 & 1.149 & 5.527 & 10.960
& 0.120 & 0.311 & 0.591 & 0.771 \\

\midrule

\multicolumn{3}{c|}{Matrix-completion time (s)}
& 0.489 & 0.488 & 0.498 & 0.507
& 0.489 & 0.488 & 0.498 & 0.507 \\

\bottomrule
\end{tabular}%
}
\caption{Interval performance and computational costs under small missingness as the number of \(T\)-relevant entries increases with the overall matrix size fixed. The time-limit rate is the proportion of replicates in which at least one endpoint optimization reaches the time limit, and the mean projection runtime is the average sum of the lower- and upper-endpoint runtimes.}
\label{tab:small-missing-t-relevant-size}
\end{table*}

Table~\ref{tab:small-missing-matrix-size} shows that, with the number of \(T\)-relevant entries fixed, increasing the overall matrix dimensions has little effect on projection time. Under the \texttt{60s} rule, for example, the mean projection runtime of MFCP-Maj increases only from \(1.739\) seconds at \(n=m=50\) to \(2.727\) seconds at \(n=m=5000\). MFCP-Full is even faster because it does not involve the majority-vote constraints used by MFCP-Maj. In contrast, matrix-completion time increases with matrix size, although it remains manageable even at \(n=m=5000\). These results indicate that overall matrix size primarily affects matrix completion, whereas projection cost depends more strongly on the number of \(T\)-relevant entries.

Table~\ref{tab:small-missing-t-relevant-size} complements this finding by showing that, with \(n=m=500\) fixed, the projection time increases with the number of \(T\)-relevant entries. Under the \texttt{60s} rule, the mean projection runtime of MFCP-Maj increases from \(0.192\) seconds at \(|\mathcal J|=5\) to \(10.960\) seconds at \(|\mathcal J|=20\), while the matrix-completion time remains nearly constant at approximately \(0.5\) seconds. The projection runtime of MFCP-Full remains negligible throughout. Thus, the main computational bottleneck of MFCP-Maj is the number of entries involved in the target functional rather than the overall matrix dimensions.

Finally, the comparison between the two stopping rules favors the \texttt{60s} rule under small missingness.
Because the intervals are short, the absolute-gap tolerance of \(0.01\) in the \texttt{300s+tol} rule is relatively large, producing noticeable differences among the \texttt{incumbent}, \texttt{midpoint}, and \texttt{objbound} intervals.
Under the \texttt{60s} rule, the three choices are numerically identical and no run reaches the time limit.
We therefore use the \texttt{60s} rule for the \(p_{ij}\equiv0.98\) and \(\tau=4\) settings in the main experiments.
Still, a smaller tolerance would bring the \texttt{300s+tol} results closer to those of the \texttt{60s} rule.

\subsubsection{Scalability of MFCP-Maj under Moderate Missingness}

We next repeat the two scaling experiments described above under moderate missingness $p_{ij} \equiv 0.8$.
Since MFCP-Full is typically uninformative in this regime, we focus on MFCP-Maj, and all other experimental settings remain unchanged from the small-missingness experiments.

\begin{table*}[!htbp]
\centering
\resizebox{\textwidth}{!}{%
\begin{tabular}{c|c|c|ccc|ccc}
\toprule
\multirow{2}{*}{Method}
& \multirow{2}{*}{Metric}
& \multirow{2}{*}{Endpoint choice}
& \multicolumn{3}{c|}{\texttt{60s}}
& \multicolumn{3}{c}{\texttt{300s+tol}} \\
\cmidrule(r){4-6}
\cmidrule(l){7-9}
&
&
& \(n=m=50\)
& \(n=m=500\)
& \(n=m=5000\)
& \(n=m=50\)
& \(n=m=500\)
& \(n=m=5000\) \\
\midrule

\multirow{8}{*}{MFCP-Maj}
& \multirow{3}{*}{Length}
& \texttt{incumbent}
& 4.165 & 1.253 & 1.144
& 4.167 & 1.287 & 1.183 \\

&
& \texttt{midpoint}
& 4.169 & 1.353 & 1.255
& 4.173 & 1.302 & 1.199 \\

&
& \texttt{objbound}
& 4.174 & 1.452 & 1.367
& 4.179 & 1.317 & 1.214 \\

\cmidrule(r){2-9}

& \multirow{3}{*}{Coverage}
& \texttt{incumbent}
& 1.00 & 1.00 & 1.00
& 1.00 & 1.00 & 1.00 \\

&
& \texttt{midpoint}
& 1.00 & 1.00 & 1.00
& 1.00 & 1.00 & 1.00 \\

&
& \texttt{objbound}
& 1.00 & 1.00 & 1.00
& 1.00 & 1.00 & 1.00 \\

\cmidrule(r){2-9}

& \multicolumn{2}{c|}{Time-limit rate}
& 0.18 & 0.49 & 0.49
& 0.01 & 0.27 & 0.24 \\

& \multicolumn{2}{c|}{Mean projection runtime (s)}
& 38.360 & 64.983 & 65.166
& 44.467 & 204.648 & 213.390 \\

\midrule

\multicolumn{3}{c|}{Matrix-completion time (s)}
& 0.864 & 0.629 & 14.772
& 0.864 & 0.629 & 14.772 \\

\bottomrule
\end{tabular}%
}
\caption{Interval performance and computational costs of MFCP-Maj under moderate missingness as the overall matrix size increases with the number of \(T\)-relevant entries fixed. The time-limit rate is the proportion of replicates in which at least one endpoint optimization reaches the time limit, and the mean projection runtime is the average sum of the lower- and upper-endpoint runtimes.}
\label{tab:moderate-missing-matrix-size}
\end{table*}

\begin{table*}[!htbp]
\centering
\resizebox{\textwidth}{!}{%
\begin{tabular}{c|c|c|cccc|cccc}
\toprule
\multirow{2}{*}{Method}
& \multirow{2}{*}{Metric}
& \multirow{2}{*}{Endpoint choice}
& \multicolumn{4}{c|}{\texttt{60s}}
& \multicolumn{4}{c}{\texttt{300s+tol}} \\
\cmidrule(r){4-7}
\cmidrule(l){8-11}
&
&
& \(|\mathcal J|=5\)
& \(|\mathcal J|=10\)
& \(|\mathcal J|=15\)
& \(|\mathcal J|=20\)
& \(|\mathcal J|=5\)
& \(|\mathcal J|=10\)
& \(|\mathcal J|=15\)
& \(|\mathcal J|=20\) \\
\midrule

\multirow{8}{*}{MFCP-Maj}
& \multirow{3}{*}{Length}
& \texttt{incumbent}
& 1.415 & 1.253 & 1.089 & 0.964
& 1.414 & 1.287 & 1.141 & 1.036 \\

&
& \texttt{midpoint}
& 1.415 & 1.353 & 1.324 & 1.301
& 1.419 & 1.302 & 1.226 & 1.175 \\

&
& \texttt{objbound}
& 1.415 & 1.452 & 1.558 & 1.638
& 1.424 & 1.317 & 1.311 & 1.314 \\

\cmidrule(r){2-11}

& \multirow{3}{*}{Coverage}
& \texttt{incumbent}
& 1.00 & 1.00 & 1.00 & 1.00
& 1.00 & 1.00 & 1.00 & 1.00 \\

&
& \texttt{midpoint}
& 1.00 & 1.00 & 1.00 & 1.00
& 1.00 & 1.00 & 1.00 & 1.00 \\

&
& \texttt{objbound}
& 1.00 & 1.00 & 1.00 & 1.00
& 1.00 & 1.00 & 1.00 & 1.00 \\

\cmidrule(r){2-11}

& \multicolumn{2}{c|}{Time-limit rate}
& 0.00 & 0.49 & 0.55 & 0.55
& 0.00 & 0.27 & 0.43 & 0.52 \\

& \multicolumn{2}{c|}{Mean projection runtime (s)}
& 11.542 & 64.954 & 71.489 & 74.916
& 10.895 & 204.156 & 302.780 & 335.407 \\

\midrule

\multicolumn{3}{c|}{Matrix-completion time (s)}
& 0.594 & 0.628 & 0.639 & 0.639
& 0.594 & 0.628 & 0.639 & 0.639 \\

\bottomrule
\end{tabular}%
}
\caption{Interval performance and computational costs of MFCP-Maj under moderate missingness as the number of \(T\)-relevant entries increases with the overall matrix size fixed. The time-limit rate is the proportion of replicates in which at least one endpoint optimization reaches the time limit, and the mean projection runtime is the average sum of the lower- and upper-endpoint runtimes.}
\label{tab:moderate-missing-t-relevant-size}
\end{table*}

The overall pattern is similar to that under small missingness. Matrix-completion time is primarily affected by the overall matrix dimensions and remains nearly unchanged as the number of \(T\)-relevant entries increases. However, because substantially more \(T\)-relevant entries are missing, both the projected interval lengths and the projection runtimes are much larger than under small missingness. The results again indicate that the main computational bottleneck of the projection step is the number of \(T\)-relevant entries rather than the overall matrix dimensions.

Table~\ref{tab:moderate-missing-matrix-size} highlights an important difference between the two stopping rules. Under the \texttt{60s} rule, approximately half of the runs reach the time limit when \(n=m=500\) or \(5000\), indicating that optimization often terminates before sufficient progress is made. Under the \texttt{300s+tol} rule, the corresponding rates decrease to approximately \(25\%\). Consistently, the \texttt{incumbent}, \texttt{midpoint}, and \texttt{objbound} interval lengths are much closer under \texttt{300s+tol}, suggesting that the endpoint optimization is substantially more complete.
Table~\ref{tab:moderate-missing-t-relevant-size} shows a similar pattern. In particular, once \(|\mathcal J|\ge 10\), the differences among the endpoint choices become increasingly pronounced under the \texttt{60s} rule, whereas they remain considerably smaller under \texttt{300s+tol}. Therefore, despite its greater computational cost, we use the \texttt{300s+tol} rule for the moderate-missingness experiments. At the main simulation setting \(n=m=500\) and \(|\mathcal J|=10\), the three endpoint choices yield similar interval lengths under this rule, providing support for the endpoint approximation used in the main experiments.

\subsection{The Effect of the Choice of \(r\) and \(\nsub\) in MFCP-Maj}
\label{sec-r-nsub}

In Appendix~\ref{sec-scalability}, we examine how the matrix dimensions and the number of \(T\)-relevant entries affect computational cost.
MFCP-Maj, however, also involves two important tuning parameters: the subset size \(r\) and the number of sampled subsets \(\nsub\).
We therefore fix the matrix size and the number of \(T\)-relevant entries and study how the performance of MFCP-Maj changes with \(r\) and \(\nsub\).
Specifically, for \(T_{\mathrm{mean}}(X)\), we set \(n=m=500\) and \(p_{ij}\equiv0.8\), and use the \(\ell_2\) and grad-\(\ell_2\) scores, with \(t=0.5\) for the latter.
We use the \texttt{midpoint} endpoint approximation under the \texttt{300s+tol} rule defined in Table~\ref{tab:optimizer-stopping-rules}.
We consider the following two experiments:
\begin{itemize}
    \item Fix \(\nsub=20\), vary \(r_{\mathrm{frac}}\in\{0.1,0.2,\ldots,1.0\}\), and set \(r=\lceil r_{\mathrm{frac}}r_{\max}\rceil\).
    \item Set \(r=\lceil0.8r_{\max}\rceil\) and vary \(\nsub\in\{10,20,30,40,50\}\).
\end{itemize}

\begin{figure*}[!htbp]
\centering
\includegraphics[width=0.49\textwidth]{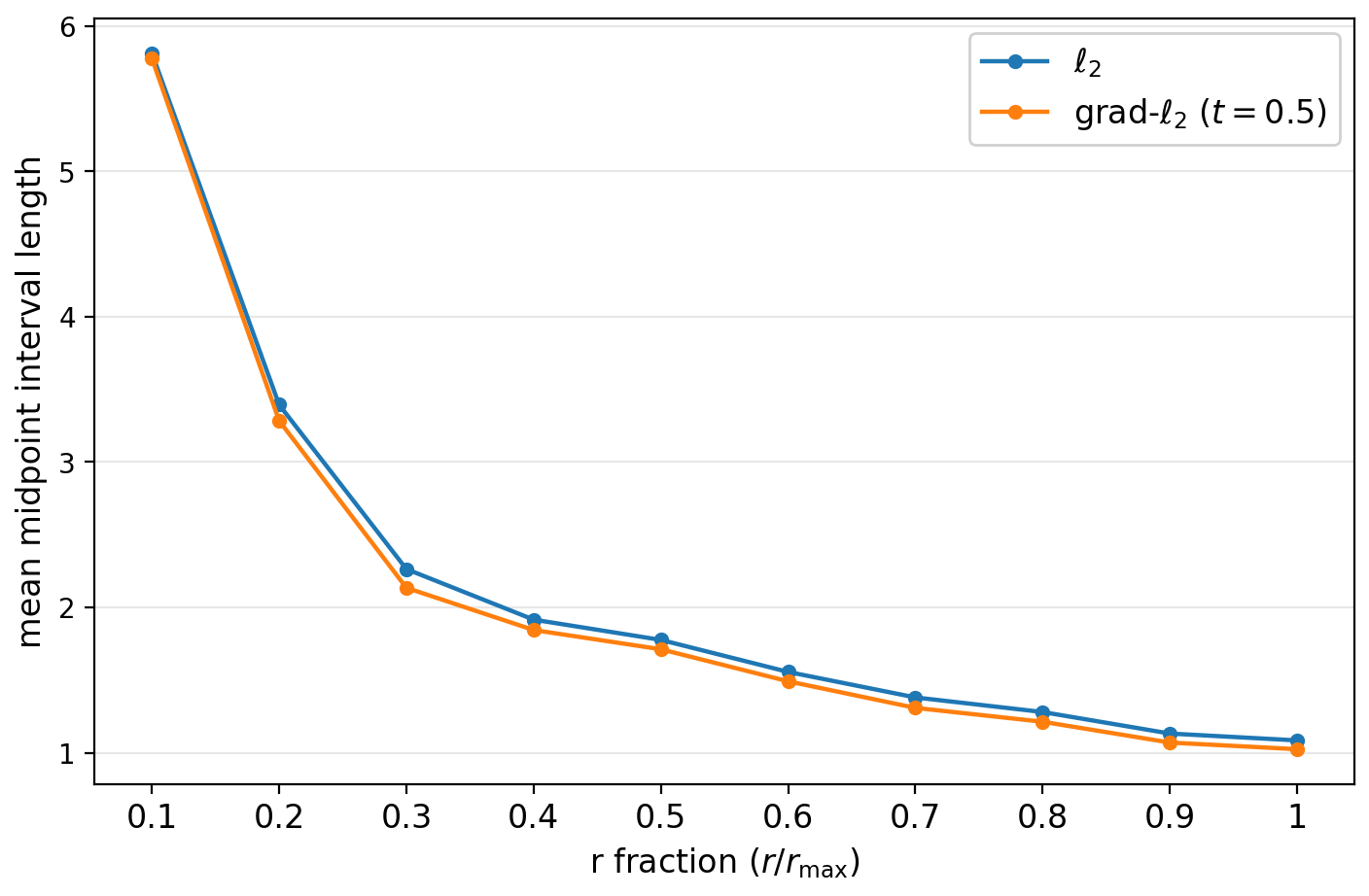}
\hfill
\includegraphics[width=0.49\textwidth]{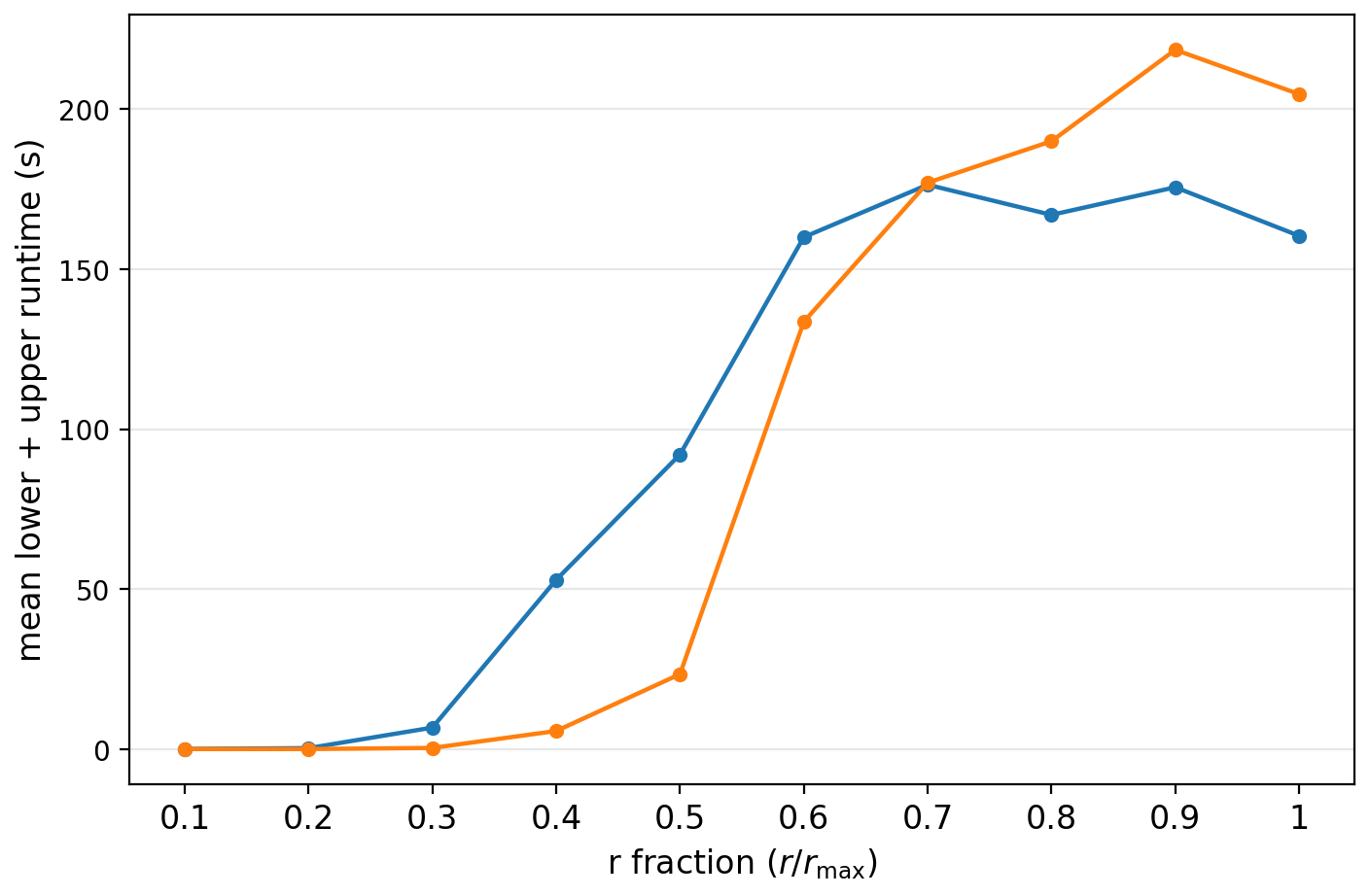}

\caption{Effect of the subset-size fraction \(r_{\rm frac}\) on the performance of MFCP-Maj: mean interval length (left) and mean total projection runtime (right). For each value of \(r_{\rm frac}\), the reported means are computed over \(20\) independent joint generations of the data matrix and missingness mask.}
\label{fig:r-fraction-sensitivity}
\end{figure*}

\begin{figure*}[!htbp]
\centering
\includegraphics[width=0.49\textwidth]{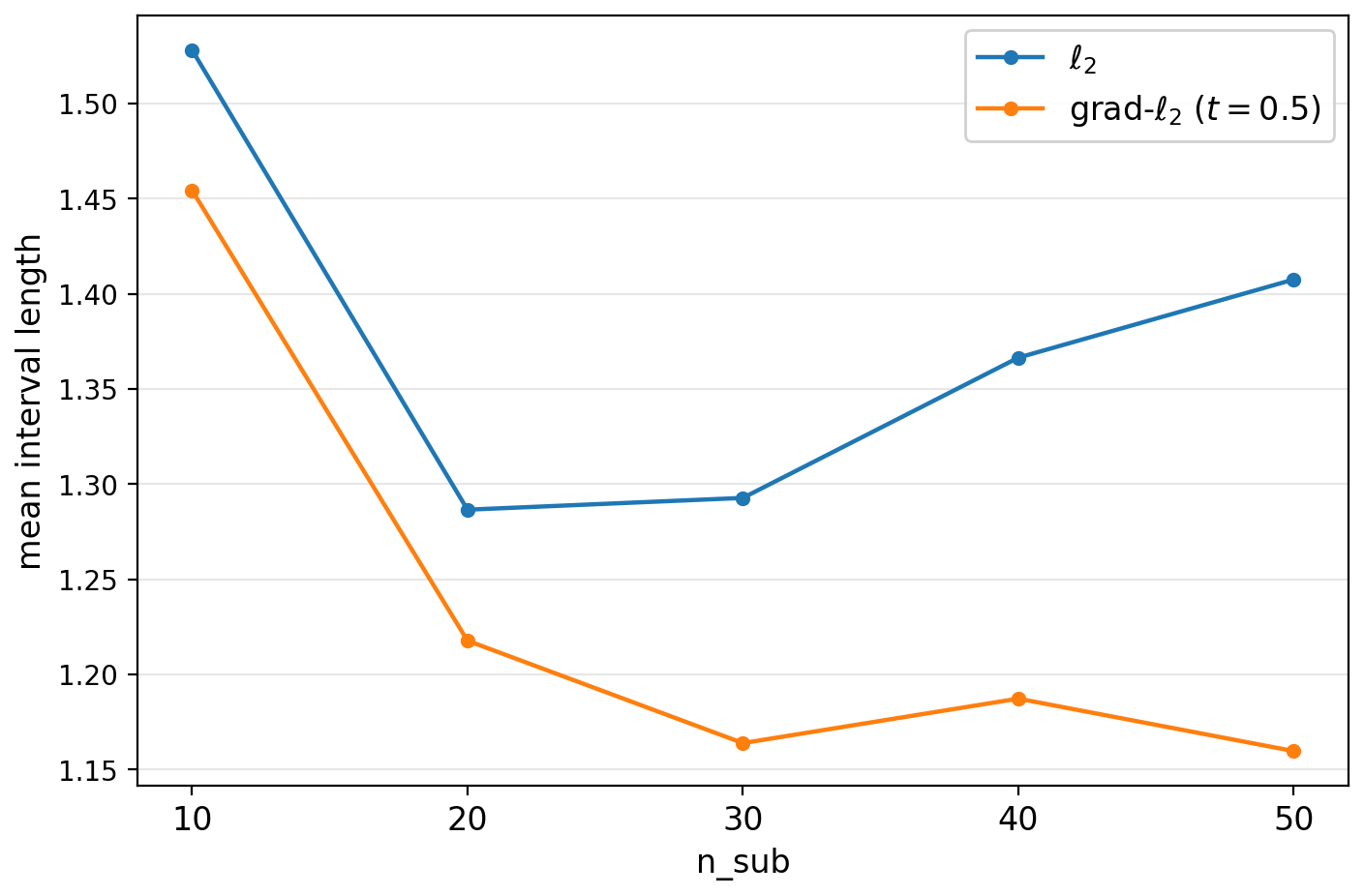}
\hfill
\includegraphics[width=0.49\textwidth]{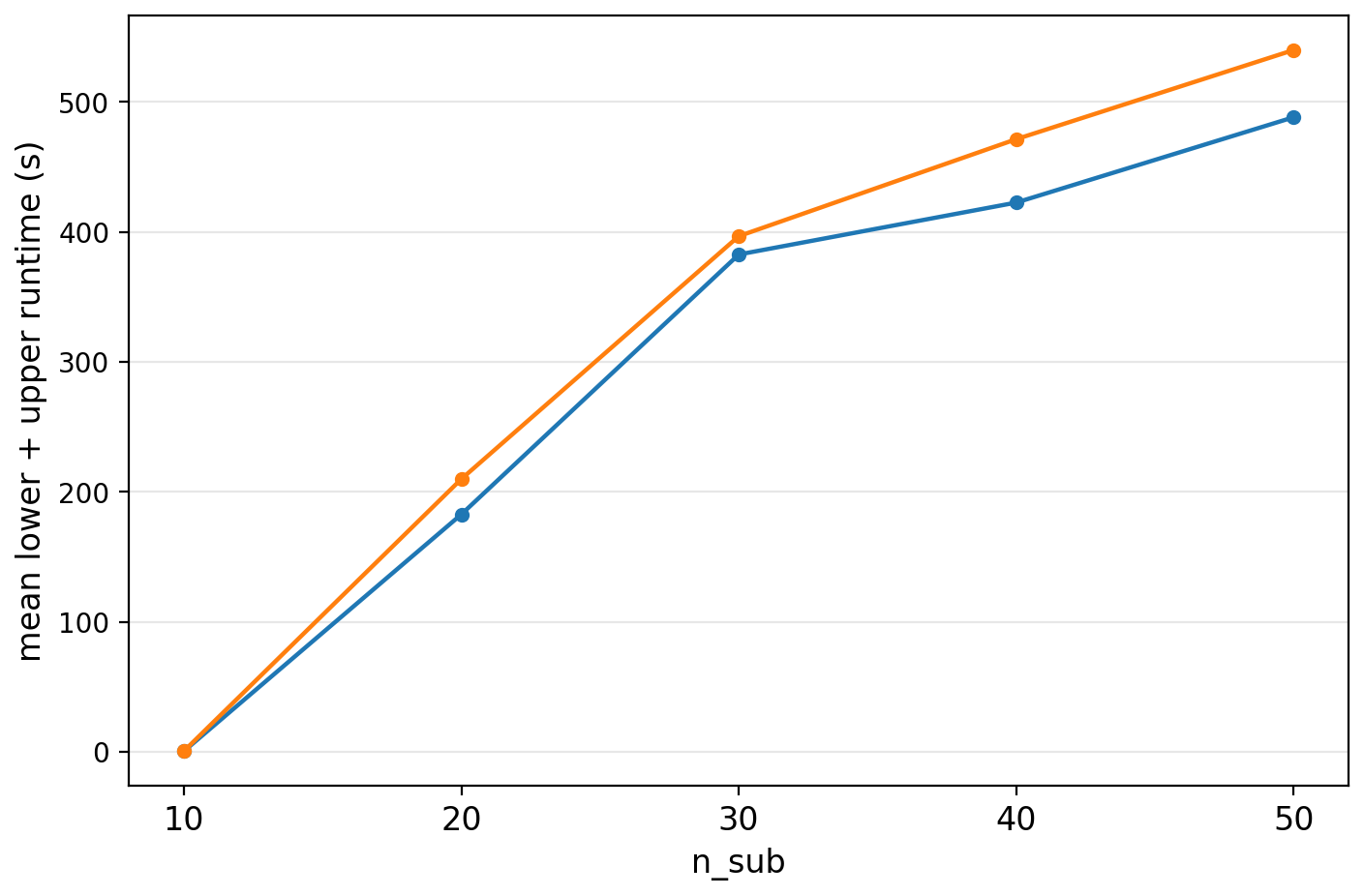}

\caption{Effect of the number of sampled subsets \(\nsub\) on the performance of MFCP-Maj: mean interval length (left) and mean total projection runtime (right). For each value of \(\nsub\), the reported means are computed over \(20\) independent joint generations of the data matrix and missingness mask.}
\label{fig:nsub-sensitivity}
\end{figure*}

Figure~\ref{fig:r-fraction-sensitivity} shows that, for both the \(\ell_2\) and grad-\(\ell_2\) scores, the mean interval length decreases as \(r\) increases because each subset-wise region jointly constrains more entries.
Since \(r_{\max}\) is the largest value for which the conformal threshold remains finite under homogeneous missingness, using a large \(r\) is preferable for interval efficiency.
However, the right panel shows a clear trade-off, as the total projection runtime for the two endpoint optimizations tends to increase with \(r\).

\begin{figure*}[!htbp]
\centering
\includegraphics[width=0.49\textwidth]{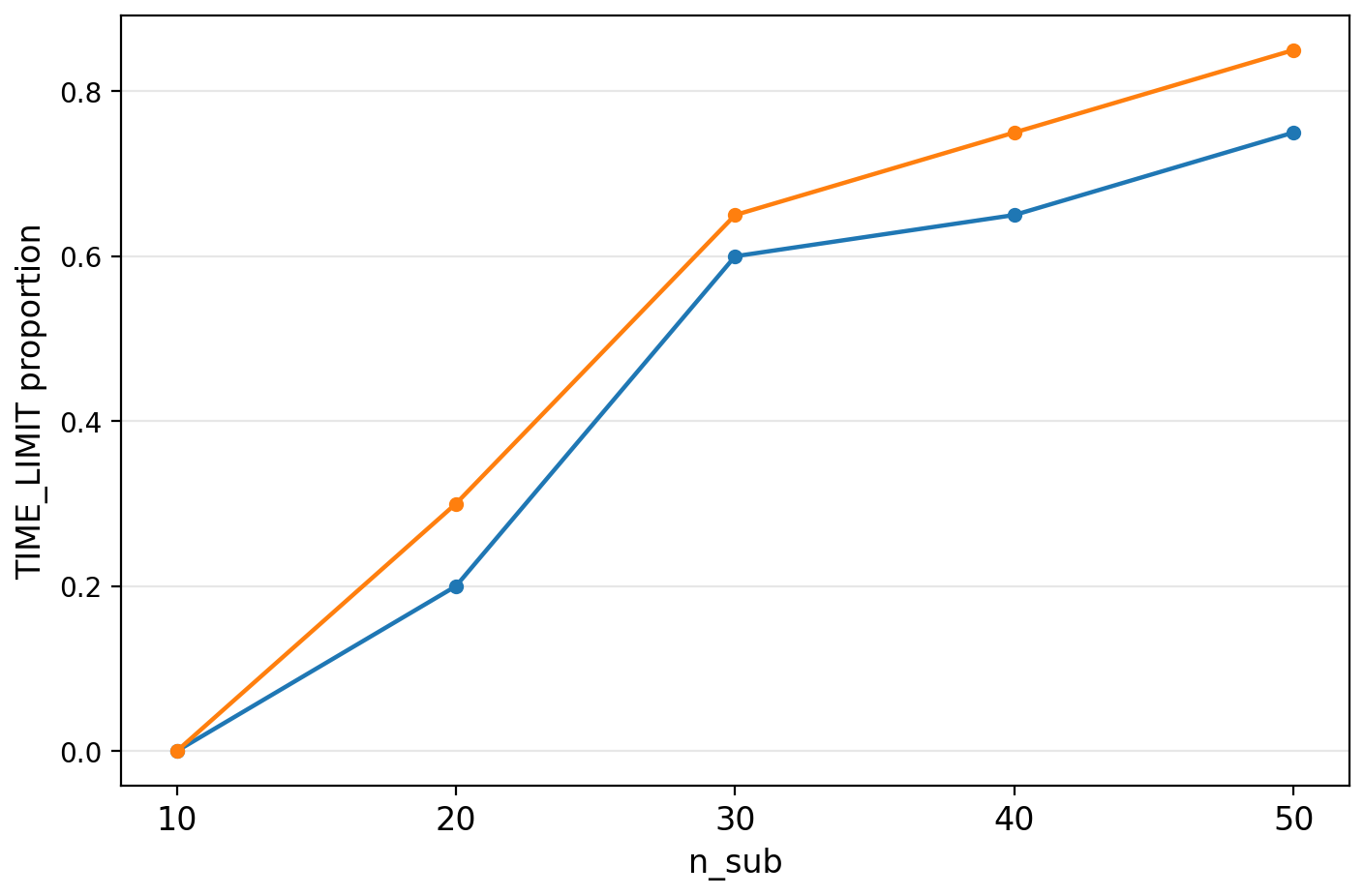}
\caption{Effect of \(\nsub\) on the proportion of runs in which at least one endpoint optimization reaches the time limit under the \texttt{300s+tol} rule.}
\label{fig:nsub-timelimit}
\end{figure*}

Figure~\ref{fig:nsub-sensitivity} shows a similar pattern for \(\nsub\).
In the small-\(\nsub\) regime, the mean interval length decreases as \(\nsub\) increases from \(10\) to \(30\), because more sampled subsets cause the vote-fraction constraint \(\widehat H_{T,r}(Z;\widehat C,\iobs)>(1+U)/2\) to involve more \(T\)-relevant missing entries.
As \(\nsub\) becomes larger, however, this gain becomes marginal, and the intervals no longer shorten substantially.
Moreover, beyond \(\nsub=30\), especially for the \(\ell_2\) score, the interval length increases, likely due to incomplete optimization.
The projection runtime grows substantially with \(\nsub\), and at \(\nsub=50\), the mean total runtime approaches the combined \(600\)-second time limit for the two endpoint problems.
Consistently, Figure~\ref{fig:nsub-timelimit} shows that, at \(\nsub=50\), most runs have at least one endpoint optimization reach the time limit, so the corresponding interval lengths should be interpreted cautiously.

\vspace{2mm}

Overall, increasing \(r\) or \(\nsub\) can improve interval efficiency in principle, but it also increases the computational cost of projection.
These tuning parameters should therefore be selected in practice by balancing interval length against the available computational budget.

\subsection{The Effect of the Choice of \(t\in(0,1]\) in the Grad-\(\ell_2\) Score}
\label{sec-t-sensitivity}

In the main experiments, we use the grad-\(\ell_2\) score with \(t=0.5\).
We now examine how the MFCP interval length changes as \(t\) varies.
The simulation setup is otherwise identical to that in Appendix~\ref{sec-r-nsub}.
We consider \(p_{ij}\equiv0.8\) and \(p_{ij}\equiv0.98\), and vary \(t\in\{0.1,0.2,\ldots,1.0\}\).
Under \(p_{ij}\equiv0.8\), we evaluate MFCP-Maj, while under \(p_{ij}\equiv0.98\), we evaluate both MFCP-Maj and MFCP-Full.

\begin{figure*}[!htbp]
\centering
\includegraphics[width=0.49\textwidth]{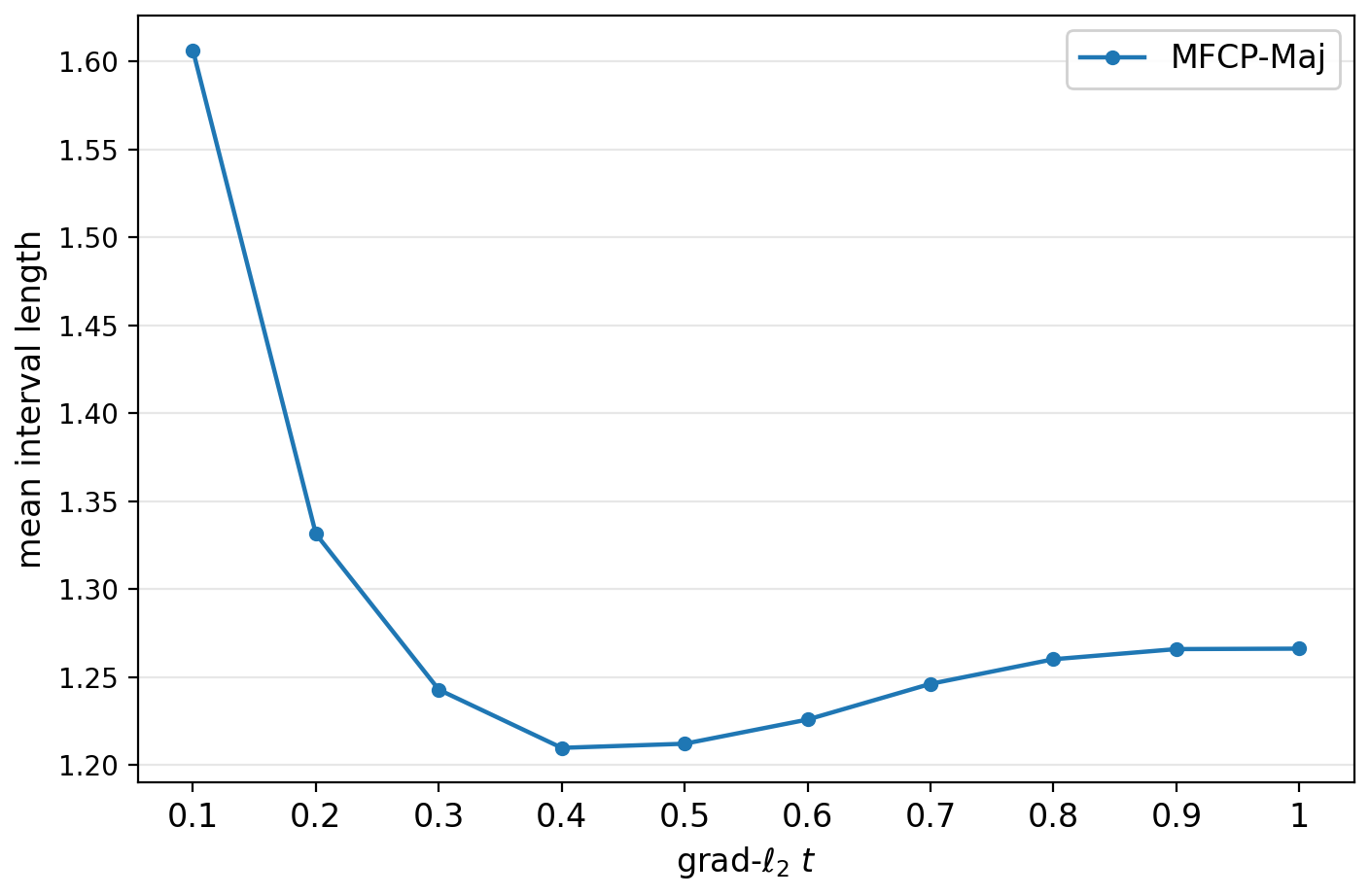}
\hfill
\includegraphics[width=0.49\textwidth]{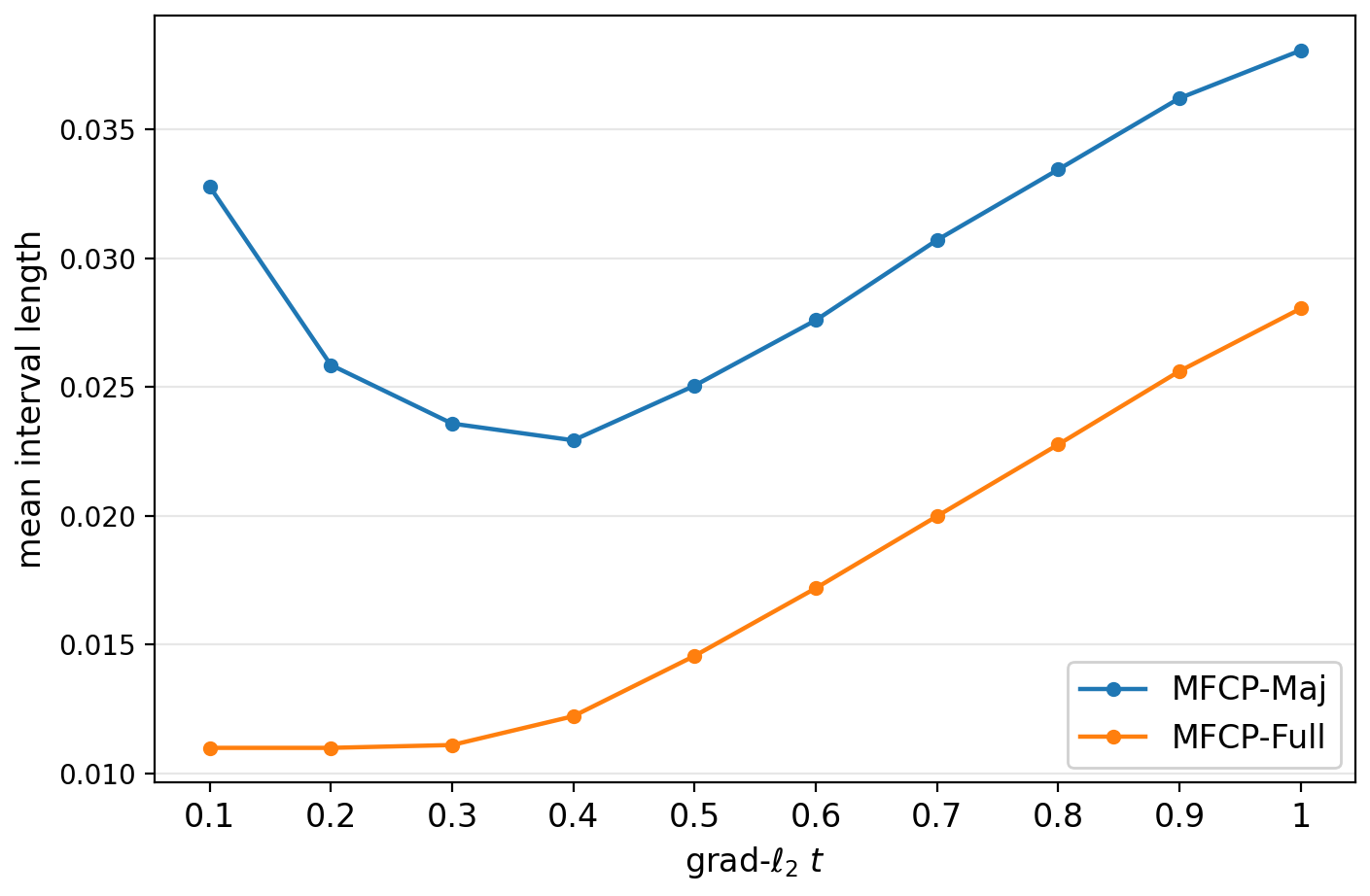}

\caption{Effect of \(t\) in the grad-\(\ell_2\) score on mean \texttt{midpoint} interval length under \(p_{ij}\equiv0.8\) for MFCP-Maj (left) and under \(p_{ij}\equiv0.98\) for MFCP-Maj and MFCP-Full (right). For each value of \(t\), the reported means are computed over \(20\) independent joint generations of the data matrix and missingness mask.}
\label{fig:t-sensitivity}
\end{figure*}

As discussed in Section~5.2 of the main paper, the grad-\(\ell_2\) score reduces to the \(\ell_2\) score when \(t=1\), while decreasing \(t\) toward zero makes the score behave more like the grad score.
For MFCP-Maj, the grad score produces unbounded subset-wise regions and substantially longer intervals than the other scores.
Consistent with this observation, the interval length increases sharply as \(t\) approaches zero.
On the other hand, setting \(t\) around \(0.3\)--\(0.5\) yields shorter intervals than \(t=1\), since the score exploits information about the functional that is ignored by the plain \(\ell_2\) score.
For MFCP-Full, the pattern is different.
Since \(T_{\mathrm{mean}}(X)\) is linear, the grad score yields the shortest interval, as discussed in Section~6.1 of the main paper.
Accordingly, the interval length increases continuously with \(t\).
Overall, \(t=0.5\) provides a practical compromise and is therefore used in the main experiments.

%\subsection{Comparison between using $T$-relevant entries and all entries}

% group_mean_diff, n = m = 500, rank = 20, homo 0.8, 0.98, MFCP-Full, MFCP-Maj, grad l2 0.5 score, nsub = 20, 0.8rmax 고정. functional 하는 거랑 전체 entry로 하는 거. length도 비교하고, time_limit 비율, 실행 시간까지 다 보고하는 걸로.

%\subsection{Simulation under a matrix generated with heavy-tailed noise}

% heavy-tailed t distribution으로 실행. homo 0.8, 0.98, mean에서만 전체 시뮬레이션 시행. (df = 3, c = 0.058)

\subsection{Simulations under Larger Missingness}

% p_obs = 0.2, 0.5 에서 MFCP-Maj. Bound 대비 길이 비율도 적기. 

The main experiments focus on small and moderate missingness.
To examine MFCP under larger missingness, we repeat the simulation study under homogeneous missingness with \(p_{\mathrm{obs}}\in\{0.5,0.8\}\) for both \(T_{\mathrm{mean}}(X)\) and \(T_{\mathrm{var}}(X)\).
We generate \(100\) independent pairs of data matrices and missingness patterns, while keeping all other settings identical to those in the main experiments.

\begin{table*}[p!]
\centering

\resizebox{\textwidth}{!}{%
\begin{tabular}{@{}c|c|c|cccc|cccc@{}}
\toprule

\multirow[c]{2}{*}[-1.0ex]{\shortstack[c]{ALS\\rank}}
& \multirow[c]{2}{*}[-1.0ex]{Score}
& \multirow[c]{2}{*}[-1.0ex]{\shortstack[c]{MFCP\\method}}
& \multicolumn{4}{c|}{\(p_{ij}\equiv 0.5\)}
& \multicolumn{4}{c}{\(p_{ij}\equiv 0.8\)} \\

\cmidrule(r){4-7}
\cmidrule(l){8-11}

&
&
& \begin{tabular}{@{}c@{}}Coverage\end{tabular}
& Length
& \begin{tabular}{@{}c@{}}Optimization\\gap\end{tabular}
& \begin{tabular}{@{}c@{}}Projection\\runtime (s)\end{tabular}
& \begin{tabular}{@{}c@{}}Coverage\end{tabular}
& Length
& \begin{tabular}{@{}c@{}}Optimization\\gap\end{tabular}
& \begin{tabular}{@{}c@{}}Projection\\runtime (s)\end{tabular} \\

\midrule

Base
& \multicolumn{2}{c|}{Bound}
& $1.00 \pm 0.00$ & $20.00 \pm 0.91$ & $0.000$ & $0.004$
& $1.00 \pm 0.00$ & $8.02 \pm 0.75$ & $0.000$ & $0.001$ \\

\midrule

\multirow{7}{*}{20}
& \multicolumn{2}{c|}{ALS}
& $0.89 \pm 0.03$ & $0.06 \pm 0.00$ & $0.000$ & $0.000$
& $0.84 \pm 0.04$ & $0.03 \pm 0.00$ & $0.000$ & $0.000$ \\

\cmidrule(r){2-11}

& \multirow{2}{*}{\(\ell_2\)}
& Full
& $1.00 \pm 0.00$ & $20.00 \pm 0.91$ & $0.000$ & $0.001$
& $1.00 \pm 0.00$ & $8.02 \pm 0.75$ & $0.000$ & $0.003$ \\

&
& Maj
& $1.00 \pm 0.00$ & $10.78 \pm 2.63$ & $0.014$ & $91.268$
& $1.00 \pm 0.00$ & $1.41 \pm 0.86$ & $0.026$ & $204.254$ \\

\cmidrule(r){2-11}

& \multirow{2}{*}{grad}
& Full
& $1.00 \pm 0.00$ & $20.00 \pm 0.91$ & $0.000$ & $0.001$
& $1.00 \pm 0.00$ & $8.02 \pm 0.75$ & $0.000$ & $0.001$ \\

&
& Maj
& $\mathbf{1.00 \pm 0.00}$ & $\mathbf{10.50 \pm 2.68}$ & $0.000$ & $0.012$
& $1.00 \pm 0.00$ & $3.50 \pm 0.88$ & $0.010$ & $0.346$ \\

\cmidrule(r){2-11}

& \multirow{2}{*}{grad-\(\ell_2\)}
& Full
& $1.00 \pm 0.00$ & $20.00 \pm 0.91$ & $0.000$ & $0.001$
& $1.00 \pm 0.00$ & $8.02 \pm 0.75$ & $0.000$ & $0.001$ \\

&
& Maj
& $1.00 \pm 0.00$ & $10.54 \pm 2.68$ & $0.000$ & $0.037$
& $\mathbf{1.00 \pm 0.00}$ & $\mathbf{1.36 \pm 0.87}$ & $0.038$ & $246.400$ \\

\midrule

\multirow{7}{*}{40}
& \multicolumn{2}{c|}{ALS}
& $0.24 \pm 0.04$ & $0.04 \pm 0.00$ & $0.000$ & $0.000$
& $0.31 \pm 0.05$ & $0.03 \pm 0.00$ & $0.000$ & $0.000$ \\

\cmidrule(r){2-11}

& \multirow{2}{*}{\(\ell_2\)}
& Full
& $1.00 \pm 0.00$ & $20.00 \pm 0.91$ & $0.000$ & $0.001$
& $1.00 \pm 0.00$ & $8.02 \pm 0.75$ & $0.000$ & $0.001$ \\

&
& Maj
& $1.00 \pm 0.00$ & $13.81 \pm 2.43$ & $0.012$ & $18.726$
& $1.00 \pm 0.00$ & $3.23 \pm 1.31$ & $0.015$ & $121.185$ \\

\cmidrule(r){2-11}

& \multirow{2}{*}{grad}
& Full
& $1.00 \pm 0.00$ & $20.00 \pm 0.91$ & $0.000$ & $0.001$
& $1.00 \pm 0.00$ & $8.02 \pm 0.75$ & $0.000$ & $0.001$ \\

&
& Maj
& $\mathbf{1.00 \pm 0.00}$ & $\mathbf{11.95 \pm 2.51}$ & $0.000$ & $0.012$
& $1.00 \pm 0.00$ & $4.02 \pm 0.92$ & $0.009$ & $0.308$ \\

\cmidrule(r){2-11}

& \multirow{2}{*}{grad-\(\ell_2\)}
& Full
& $1.00 \pm 0.00$ & $20.00 \pm 0.91$ & $0.000$ & $0.001$
& $1.00 \pm 0.00$ & $8.02 \pm 0.75$ & $0.000$ & $0.001$ \\

&
& Maj
& $1.00 \pm 0.00$ & $12.16 \pm 2.44$ & $0.000$ & $0.037$
& $\mathbf{1.00 \pm 0.00}$ & $\mathbf{2.81 \pm 1.17}$ & $0.016$ & $134.581$ \\

\bottomrule
\end{tabular}%
}

\caption{
Coverage, interval length, mean optimization gap, and mean total projection runtime (the sum of the lower- and upper-endpoint runtimes) for \(T_{\mathrm{mean}}(X)\) under homogeneous missingness at \(\alpha=0.1\). Bold entries indicate the MFCP method with the shortest interval length for each setting and hypothesized rank.
}
\label{tab:mean-results-larger-missingness}

\vspace{3em}

\resizebox{\textwidth}{!}{%
\begin{tabular}{@{}c|c|c|cccc|cccc@{}}
\toprule

\multirow[c]{2}{*}[-1.0ex]{\shortstack[c]{ALS\\rank}}
& \multirow[c]{2}{*}[-1.0ex]{Score}
& \multirow[c]{2}{*}[-1.0ex]{\shortstack[c]{MFCP\\method}}
& \multicolumn{4}{c|}{\(p_{ij}\equiv 0.5\)}
& \multicolumn{4}{c}{\(p_{ij}\equiv 0.8\)} \\

\cmidrule(r){4-7}
\cmidrule(l){8-11}

&
&
& \begin{tabular}{@{}c@{}}Coverage\end{tabular}
& Length
& \begin{tabular}{@{}c@{}}Optimization\\gap\end{tabular}
& \begin{tabular}{@{}c@{}}Projection\\runtime (s)\end{tabular}
& \begin{tabular}{@{}c@{}}Coverage\end{tabular}
& Length
& \begin{tabular}{@{}c@{}}Optimization\\gap\end{tabular}
& \begin{tabular}{@{}c@{}}Projection\\runtime (s)\end{tabular} \\

\midrule

Base
& \multicolumn{2}{c|}{Bound}
& $1.00 \pm 0.00$ & $100.13 \pm 4.56$ & $0.007$ & $2.022$
& $1.00 \pm 0.00$ & $40.22 \pm 3.74$ & $0.007$ & $0.578$ \\

\midrule

\multirow{7}{*}{20}
& \multicolumn{2}{c|}{ALS}
& $0.66 \pm 0.05$ & $0.42 \pm 0.04$ & $0.000$ & $0.000$
& $0.72 \pm 0.04$ & $0.26 \pm 0.03$ & $0.000$ & $0.000$ \\

\cmidrule(r){2-11}

& \multirow{2}{*}{\(\ell_2\)}
& Full
& $1.00 \pm 0.00$ & $100.13 \pm 4.56$ & $0.007$ & $2.193$
& $1.00 \pm 0.00$ & $40.22 \pm 3.74$ & $0.007$ & $0.553$ \\

&
& Maj
& $1.00 \pm 0.00$ & $58.30 \pm 14.50$ & $1.972$ & $589.115$
& $1.00 \pm 0.00$ & $8.87 \pm 4.90$ & $0.274$ & $303.679$ \\

\cmidrule(r){2-11}

& \multirow{2}{*}{grad}
& Full
& $1.00 \pm 0.00$ & $100.13 \pm 4.56$ & $0.007$ & $2.076$
& $1.00 \pm 0.00$ & $40.22 \pm 3.74$ & $0.007$ & $0.572$ \\

&
& Maj
& $1.00 \pm 0.00$ & $99.88 \pm 4.54$ & $0.018$ & $155.117$
& $1.00 \pm 0.00$ & $39.83 \pm 3.80$ & $0.021$ & $144.615$ \\

\cmidrule(r){2-11}

& \multirow{2}{*}{grad-\(\ell_2\)}
& Full
& $1.00 \pm 0.00$ & $100.13 \pm 4.56$ & $0.007$ & $1.991$
& $1.00 \pm 0.00$ & $40.22 \pm 3.74$ & $0.007$ & $0.551$ \\

&
& Maj
& $\mathbf{1.00 \pm 0.00}$ & $\mathbf{58.03 \pm 15.30}$ & $3.720$ & $520.236$
& $\mathbf{1.00 \pm 0.00}$ & $\mathbf{8.67 \pm 5.20}$ & $0.672$ & $298.039$ \\

\midrule

\multirow{7}{*}{40}
& \multicolumn{2}{c|}{ALS}
& $0.22 \pm 0.04$ & $0.32 \pm 0.05$ & $0.000$ & $0.000$
& $0.33 \pm 0.05$ & $0.22 \pm 0.03$ & $0.000$ & $0.000$ \\

\cmidrule(r){2-11}

& \multirow{2}{*}{\(\ell_2\)}
& Full
& $1.00 \pm 0.00$ & $100.13 \pm 4.56$ & $0.007$ & $2.015$
& $1.00 \pm 0.00$ & $40.22 \pm 3.74$ & $0.007$ & $0.559$ \\

&
& Maj
& $\mathbf{1.00 \pm 0.00}$ & $\mathbf{82.98 \pm 14.23}$ & $0.208$ & $239.054$
& $\mathbf{1.00 \pm 0.00}$ & $\mathbf{24.31 \pm 10.04}$ & $0.061$ & $137.042$ \\

\cmidrule(r){2-11}

& \multirow{2}{*}{grad}
& Full
& $1.00 \pm 0.00$ & $100.13 \pm 4.56$ & $0.007$ & $2.173$
& $1.00 \pm 0.00$ & $40.22 \pm 3.74$ & $0.007$ & $0.568$ \\

&
& Maj
& $1.00 \pm 0.00$ & $100.09 \pm 4.56$ & $0.010$ & $20.334$
& $1.00 \pm 0.00$ & $40.13 \pm 3.76$ & $0.012$ & $21.396$ \\

\cmidrule(r){2-11}

& \multirow{2}{*}{grad-\(\ell_2\)}
& Full
& $1.00 \pm 0.00$ & $100.13 \pm 4.56$ & $0.007$ & $2.029$
& $1.00 \pm 0.00$ & $40.22 \pm 3.74$ & $0.007$ & $0.555$ \\

&
& Maj
& $1.00 \pm 0.00$ & $87.48 \pm 14.55$ & $1.128$ & $292.483$
& $1.00 \pm 0.00$ & $26.75 \pm 11.81$ & $0.164$ & $207.094$ \\

\bottomrule
\end{tabular}%
}

\caption{
Coverage, interval length, mean optimization gap, and mean total projection runtime (the sum of the lower- and upper-endpoint runtimes) for \(T_{\mathrm{var}}(X)\) under homogeneous missingness at \(\alpha=0.1\). Bold entries indicate the MFCP method with the shortest interval length for each setting and hypothesized rank.
}
\label{tab:var-results-larger-missingness}

\end{table*}

Tables~\ref{tab:mean-results-larger-missingness} and~\ref{tab:var-results-larger-missingness} show the empirical results for the \texttt{midpoint} intervals under the \texttt{300s+tol} rule for \(T_{\rm mean}(X)\) and \(T_{\rm var}(X)\), respectively.
In both tables, MFCP-Full almost matches the naive baseline (Bound), whereas MFCP-Maj yields shorter intervals.
However, Table~\ref{tab:mean-results-larger-missingness} shows that, under \(p_{ij}\equiv0.5\), the MFCP-Maj intervals remain approximately half as long as the Bound intervals and are therefore still too wide to be regarded as informative.
Table~\ref{tab:var-results-larger-missingness} exhibits a similar pattern.
In particular, when the ALS rank is \(40\), the lengths of some MFCP-Maj intervals reach approximately \(80\%\) of the corresponding Bound interval lengths.
Moreover, for \(T_{\rm var}(X)\), the MFCP-Maj methods exhibit relatively large optimization gaps and longer projection runtimes, indicating that the projection problems become increasingly difficult to optimize.

\subsection{Effect of Observation-Probability Estimation}
\label{sec-prob-simul}

\subsubsection{Upper Bound on the Estimation-Gap Term
\(\Eb[\Delta_{T,r}]\)}

Here, we investigate the effect of observation-probability estimation under heterogeneous missingness. We establish an upper bound for the estimation-gap term \(\Eb[\Delta_{T,r}]\) under the logistic missingness model described in Appendix~\ref{sec-observation-probability}. Although we use \(\lambda=1\) in Appendix~\ref{sec-observation-probability} for numerical stability, we assume \(\lambda=0\) in the following theoretical analysis for simplicity. The proof adapts the argument used in the proof of Example~3.3.1 in \citet{gui2023conformalized} to our subset-wise framework.

\begin{apxprop}[Upper bound on the estimation-gap term]
\label{prop:estimation-gap-upper-bound}
Assume that the missingness mechanism is known to follow the logistic model
\(\mathrm{logit}(p_{ij}) = \tau + \gamma_i + \delta_j\), and that
\(\tau\), \(\gamma_i\), and \(\delta_j\) are estimated as described in Appendix~\ref{sec-observation-probability}.
Suppose that \(T\) depends on all matrix entries and that no ridge penalty is used,
i.e., \(\mathcal I_T=[n]\times[m]\) and \(\lambda=0\).
Assume further that
\(|\tau|+\|\gamma\|_\infty+\|\delta\|_\infty
\le\xi<\infty\) for some constant \(\xi\),
\(m\gg\sqrt n\log n\), and \(n\gg(\log m)^2\).
Let \(r\ge1\) be fixed.
Then,
\[
\Eb[\Delta_{T,r}]
\lesssim
\sqrt{\frac{\log\max\{n,m\}}{\min\{n,m\}}}.
\]
\end{apxprop}

\begin{proof}
By definition, \(\Delta_{T,r}\le1\), and
\begin{align*}
    \Delta_{T, r} &:= \frac12\sum_{\mathcal S\in\mathcal A_{\rm cal}'} \left|\frac{\widehat h_{\mathcal S}}{\sum_{\mathcal S' \in \mathcal A_{\rm cal}'} \widehat h_{\mathcal S'}} - \frac{h_{\mathcal S}}{\sum_{\mathcal S' \in \mathcal A_{\rm cal}'} h_{\mathcal S'}}\right| \\
    &= \frac12 \sum_{\mathcal S\in\mathcal A_{\rm cal}'}\frac{\left|\widehat h_{\mathcal S}\cdot\sum_{\mathcal S' \in \mathcal A_{\rm cal}'} h_{\mathcal S'} - h_{\mathcal S} \cdot \sum_{\mathcal S' \in \mathcal A_{\rm cal}'} \widehat h_{\mathcal S'} \right|}{\left(\sum_{\mathcal S' \in \mathcal A_{\rm cal}'} \widehat h_{\mathcal S'}\right)\left(\sum_{\mathcal S' \in \mathcal A_{\rm cal}'} h_{\mathcal S'}\right)} \\
    &\le \frac12 \sum_{\mathcal S\in\mathcal A_{\rm cal}'}  \frac{ \left| \widehat h_{\mathcal S} - h_{\mathcal S} \right| \cdot \sum_{\mathcal S' \in \mathcal A_{\rm cal}'} h_{\mathcal S'} }{\left(\sum_{\mathcal S' \in \mathcal A_{\rm cal}'} \widehat h_{\mathcal S'}\right)\left(\sum_{\mathcal S' \in \mathcal A_{\rm cal}'} h_{\mathcal S'}\right)} + 
    \frac12 \sum_{\mathcal S\in\mathcal A_{\rm cal}'}  \frac{ h_{\mathcal S} \cdot \sum_{\mathcal S' \in \mathcal A_{\rm cal}'} \left| \widehat h_{\mathcal S'} - h_{\mathcal S'} \right| }{\left(\sum_{\mathcal S' \in \mathcal A_{\rm cal}'} \widehat h_{\mathcal S'}\right)\left(\sum_{\mathcal S' \in \mathcal A_{\rm cal}'} h_{\mathcal S'}\right)}  \\
    &= \frac{ \sum_{\mathcal S\in\mathcal A_{\rm cal}'} \left| \widehat h_{\mathcal S} - h_{\mathcal S} \right|}{\sum_{\mathcal S' \in \mathcal A_{\rm cal}'} \widehat h_{\mathcal S'}}.
\end{align*}
Since \(\mathcal I_T=[n]\times[m]\), for the known data-splitting proportion \(c\in(0,1)\), we have
\[
\Pb((i,j)\in\mathcal I_\tra)
=
(1-c)p_{ij}
=
\frac{(1-c)\exp(\eta_{ij})}{1+\exp(\eta_{ij})},
\qquad
\forall (i,j)\in[n]\times[m],
\]
where \(\eta_{ij}:=\tau+\gamma_i+\delta_j\) and \(\widehat\eta_{ij}:=\widehat\tau+\widehat\gamma_i+\widehat\delta_j\). Let \(Z_{n,m}:=\max_{i,j}|\widehat\eta_{ij}-\eta_{ij}|\) and \(a_{n,m}:=\sqrt{\log n/m}+\sqrt{\log m/n}\). Following the proof of Theorem~6 in \citet{chen2023statistical}, there exists a universal constant \(C>0\), independent of \(n\) and \(m\), such that, for all sufficiently large \(n\) and \(m\),
\[
\Pb\left(
Z_{n,m}>Ca_{n,m}
\right)
\le
\frac{2}{n}+\frac{2}{m}.
\]
Let \(\mathcal E_{n,m}:=\{Z_{n,m}\le Ca_{n,m}\}\). Since \(a_{n,m}\to0\), we have \(Z_{n, m} \le  Ca_{n,m}\le1\) for all sufficiently large \(n\) and \(m\) on \(\mathcal E_{n,m}\). On this event, using \(|e^x-1|\le e^{|x|}|x|\), \(|\eta_{ij}|\le\xi\), and \(|\mathcal S|=r\), we obtain
\[
\max_{\mathcal S\in\amis}
\left|\widehat h_{\mathcal S}-h_{\mathcal S}\right| = \max_{\mathcal S\in\amis} e^{-\sum_{(i, j) \in \mathcal S} \eta_{ij}} \left| e^{-\sum_{(i, j) \in \mathcal S} (\widehat \eta_{ij} - \eta_{ij})} - 1\right|
\le
e^{\xi r}e^{rZ_{n,m}}rZ_{n,m}
\le
Cr e^{(\xi+1)r}a_{n,m}.
\]
On the same event, \(\widehat h_{ij}= h_{ij} \exp\{-(\widehat\eta_{ij}-\eta_{ij})\} \ge \exp(-\eta_{ij} - Z_{n, m}) \ge e^{-\xi-1}\) for every \((i,j)\), and hence \(\min_{\mathcal S\in\amis}\widehat h_{\mathcal S}\ge e^{-(\xi+1)r}\). Combining these bounds, for sufficiently large $n$ and $m$,
\begin{align*}
\Delta_{T,r}
\le
\frac{
\sum_{\mathcal S\in\mathcal A_{\rm cal}'}
|\widehat h_{\mathcal S}-h_{\mathcal S}|
}{
\sum_{\mathcal S\in\mathcal A_{\rm cal}'}
\widehat h_{\mathcal S}
}
\le
\frac{
\max_{\mathcal S\in\amis}
|\widehat h_{\mathcal S}-h_{\mathcal S}|
}{
\min_{\mathcal S\in\amis}
\widehat h_{\mathcal S}
}
\le
Cr e^{2(\xi+1)r}a_{n,m}
\end{align*}
on \(\mathcal E_{n,m}\).
Consequently, using \(\Delta_{T,r}\le1\), we have
\begin{align*}
\Eb[\Delta_{T,r}]
&=
\Eb\left[
\Delta_{T,r}\mathbf 1\{\mathcal E_{n,m}\}
\right]
+
\Eb\left[
\Delta_{T,r}\mathbf 1\{\mathcal E_{n,m}^{c}\}
\right]
\\
&\le
Cr e^{2(\xi+1)r}a_{n,m}
+
\Pb(\mathcal E_{n,m}^{c})
\\
&\le
Cr e^{2(\xi+1)r}a_{n,m}
+
\frac{2}{n}+\frac{2}{m}.
\end{align*}
Since \(r\) is fixed and \(n^{-1}+m^{-1}\lesssim a_{n,m}\) for all sufficiently large \(n\) and \(m\), it follows that
\[
\Eb[\Delta_{T,r}]
\lesssim
\sqrt{\frac{\log n}{m}}
+
\sqrt{\frac{\log m}{n}}
\lesssim
\sqrt{\frac{\log\max\{n,m\}}{\min\{n,m\}}},
\]
which completes the proof.
\end{proof}

\subsubsection{Effect of Missingness-Model Misspecification}

Here, we empirically examine how misspecification of the missingness model affects coverage.
We use the logistic missingness model from the main experiments as the correctly specified data-generating mechanism.
Because MFCP-Maj intervals are typically conservative, their coverage may obscure the effect of misspecification.
We therefore focus on MFCP-Full with the grad score (MFCP-Full-grad) for \(T_{\rm mean}(X)\), which attains coverage close to the target level in the main experiments.
We consider a high-observation regime with \(\tau = 5\) and set \(\gamma_i, \delta_j \iid U[-0.5, 0.5]\) for substantial heterogeneity.

Let \(\widehat \tau\), \(\widehat \gamma\), and \(\widehat \delta\) denote the estimates of \(\tau\), \(\gamma\), and \(\delta\), respectively, obtained as described in Appendix~\ref{sec-observation-probability}.
Under the correctly specified model, the estimated observation probabilities are
\[
\mathrm{logit}(\widehat p_{ij}) := \widehat \tau + \widehat \gamma_i + \widehat \delta_j.
\]
For controlled misspecification, we instead use the perturbed observation probabilities
\[
\mathrm{logit}(\widehat p_{ij}^{(\kappa)}) := \widehat \tau^{(\kappa)} + \kappa(\widehat \gamma_i + \widehat \delta_j),
\]
where \(\widehat \tau^{(\kappa)}\) is determined to satisfy
\[
\frac{1}{nm} \sum_{i, j} \widehat p_{ij}^{(\kappa)} = \frac{1}{nm} \sum_{i, j} \widehat p_{ij}.
\]
Thus, varying \(\kappa \ge 0\) changes only the estimated degree of row--column heterogeneity while preserving the overall estimated observation rate.
When \(\kappa=1\), \(\widehat p_{ij}^{(\kappa)}\) reduces to the correctly specified estimate \(\widehat p_{ij}\).
When \(\kappa=0\), the missingness mechanism is misspecified as homogeneous.
Values \(0<\kappa<1\) understate the degree of heterogeneity, whereas values \(\kappa>1\) overstate the degree of  heterogeneity.
Hence, deviations of \(\kappa\) from \(1\) provide a controlled measure of missingness-model misspecification.

In this simulation, we consider \(\kappa \in \{0, 0.5, 1.0, 1.5, 2.0, 3.0\}\) and evaluate empirical coverage together with the mean empirical slack term.
For MFCP-Full, the empirical slack term is defined as
\[
\widehat \Delta_{T, N_{T, \mis}}^{(\kappa)} := \frac12 \sum_{\mathcal S \in \mathcal A_\cal \cup \{\itmis\}} \left|\frac{\widehat h_{\mathcal S}^{(\kappa)}}{\sum_{\mathcal S' \in \mathcal A_\cal \cup \{\itmis\}} \widehat h_{\mathcal S'}^{(\kappa)}} - \frac{h_{\mathcal S}}{\sum_{\mathcal S' \in \mathcal A_\cal \cup \{\itmis\}} h_{\mathcal S'}}\right|,
\]
where \(\widehat h_{\mathcal S}^{(\kappa)} := \prod_{(i, j) \in \mathcal S} \frac{1 - \widehat p_{ij}^{(\kappa)}}{\widehat p_{ij}^{(\kappa)}}\) for each subset \(\mathcal S\).

\begin{figure*}[!htbp]
\centering
\includegraphics[width=0.49\textwidth]{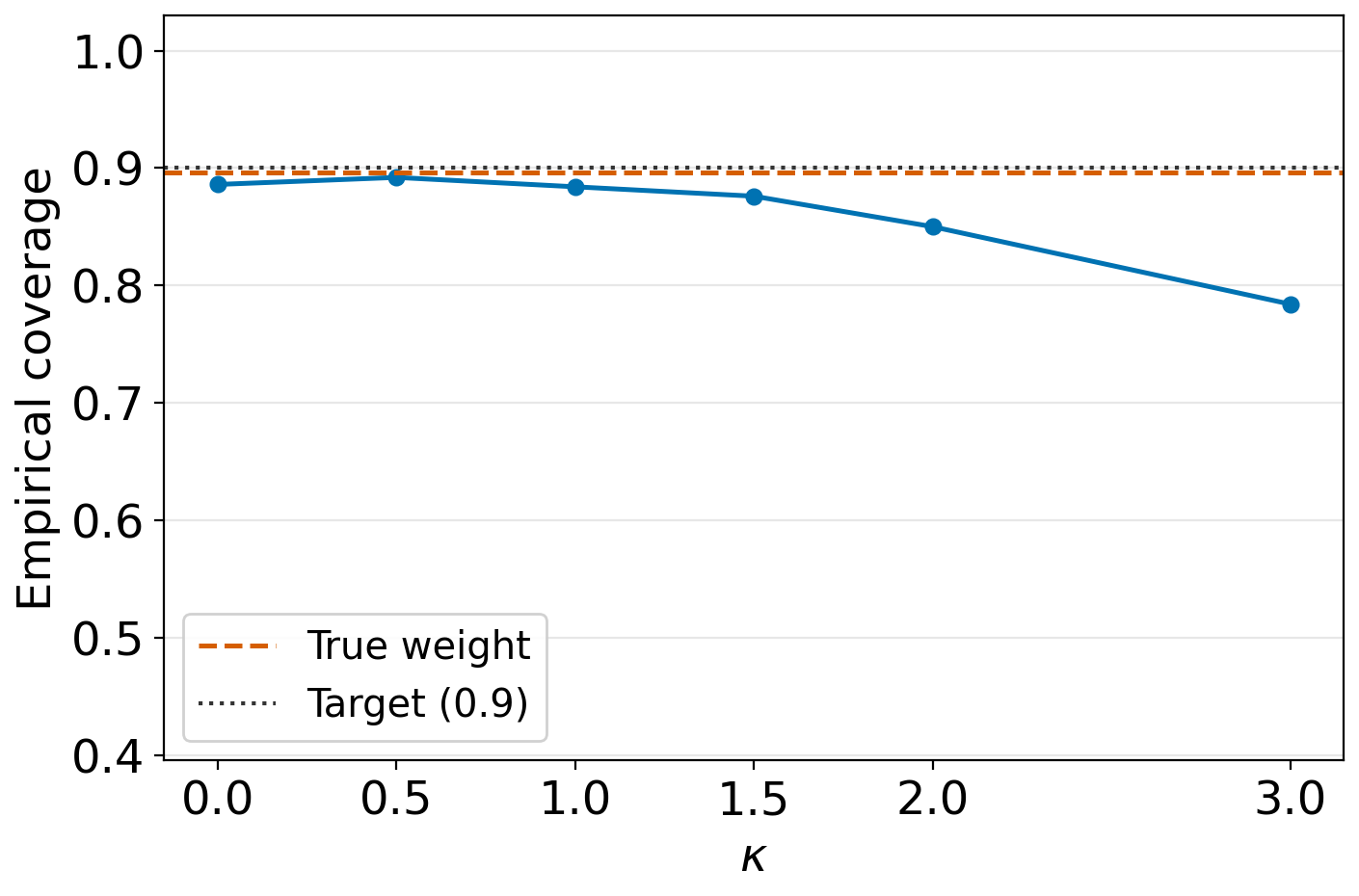}
\hfill
\includegraphics[width=0.49\textwidth]{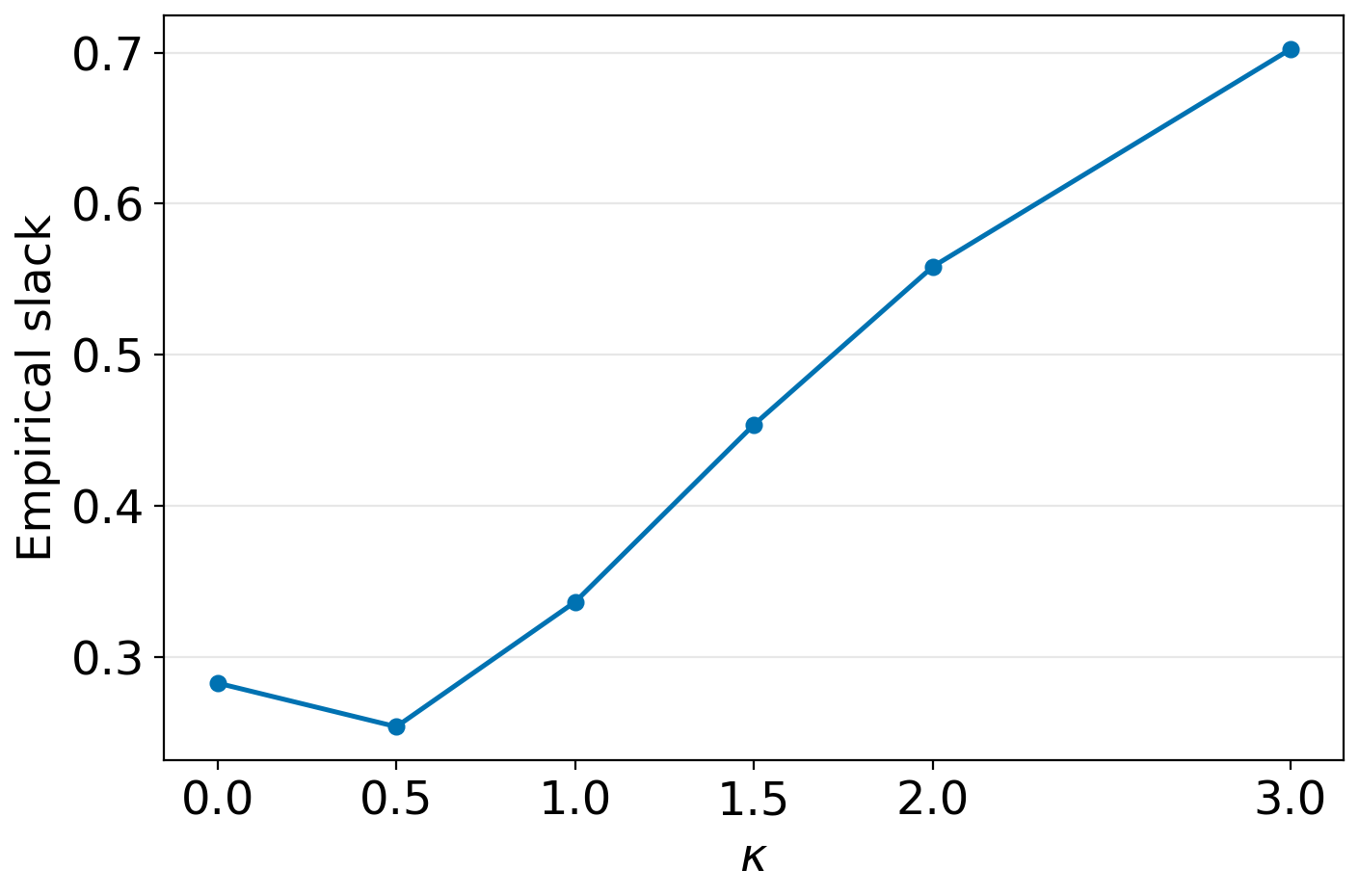}

\caption{Effect of \(\kappa\) on the performance of MFCP-Full-grad: empirical coverage (left) and mean empirical slack term (right). For each value of \(\kappa\), the reported quantities are computed over \(500\) independent joint generations of the data matrix and missingness mask.}
\label{fig:kappa}
\end{figure*}

Figure~\ref{fig:kappa} shows that using the true weights attains the target coverage of \(0.9\) almost exactly.
When \(\kappa=1\), corresponding to estimated weights under the correctly specified missingness model, coverage is slightly below \(0.9\) but remains close to the target level.
For \(0\leq\kappa\leq1\), coverage remains near \(0.9\), consistent with the empirical slack term varying only modestly over this range.
In contrast, as \(\kappa\) increases beyond \(1\), thereby overstating the degree of heterogeneity, the empirical slack term increases and coverage deteriorates progressively.
These results demonstrate that misspecification of the missingness model, particularly overestimation of 
heterogeneity, can prevent MFCP from attaining its target coverage.

\subsection{Analysis of Conservativeness via Coverage Decomposition}

In this section, we empirically investigate the sources of conservativeness in the MFCP methods through a coverage decomposition.
We use the setup from the main experiments, focusing on \(T_{\rm mean}(X)\) under \(p_{ij} \equiv 0.98\), and consider the grad and grad-\(\ell_2\) scores for both MFCP-Full and MFCP-Maj.

We assess the sources of conservativeness by comparing average subset-wise coverage, majority-vote region coverage, and final interval coverage.
For \(B\) generated datasets, these quantities are defined as
\begin{align*}
    \text{(Average subset-wise coverage)} &= \frac1B \sum_{b = 1}^B \widehat H_{T, r}(X^{(b)}; \widehat C^{(b)}, \iobs^{(b)}), \\
    \text{(Majority-vote region coverage)} &= \frac1B \sum_{b=1}^B \mathbf 1\left\{ X^{(b)} \in \mathcal R_{T, r}^{\rm maj}(X_\obs^{(b)}) \right\}, \\
    \text{(Final interval coverage)} &= \frac1B \sum_{b=1}^B \mathbf 1\left\{T(X^{(b)}) \in \widehat C_T^{(b)}(X_\obs^{(b)}) \right\}.
\end{align*}

In Table~\ref{tab:overcoverage-diagnostic}, the subset-wise CMC step attains coverage close to its target level: \(0.9\) for MFCP-Full and \(0.95\) for MFCP-Maj.
For MFCP-Maj, additional conservativeness arises from majority-vote merging and the subsequent projection through \(T\), since the projection is not one-to-one.
For MFCP-Full, projection is the only source of additional conservativeness with the grad-\(\ell_2\) score, whereas the grad score avoids projection-induced conservativeness and yields a tight interval, as demonstrated in Section~5.2 of the main paper.
This explains why MFCP-Full generally produces shorter intervals than MFCP-Maj at small missing fractions.

\vspace{2mm}

\begin{table}[!htbp]
\centering
\small
\setlength{\tabcolsep}{3pt}
\begin{tabular}{c|c|ccc}
\toprule
Score & Method
& Subset-wise CMC
& Majority-vote region
& Final interval \\
\midrule

\multirow{2}{*}{grad}
& Full
& $0.895 \pm 0.022$
& --
& $0.895 \pm 0.022$ \\
& Maj
& $0.953 \pm 0.012$
& $0.925 \pm 0.019$
& $0.990 \pm 0.007$ \\

\midrule

\multirow{2}{*}{grad-$\ell_2$}
& Full
& $0.900 \pm 0.021$
& --
& $0.960 \pm 0.014$ \\
& Maj
& $0.952 \pm 0.013$
& $0.935 \pm 0.017$
& $1.000 \pm 0.000$ \\

\bottomrule
\end{tabular}

\caption{Coverage decomposition for \(T_{\mathrm{mean}}(X)\) under homogeneous missingness with \(p_{ij}\equiv 0.98\), \(\alpha=0.1\), and hypothesized ALS rank \(20\).}
\label{tab:overcoverage-diagnostic}
\end{table}

\subsection{Bonferroni-Corrected CMC Baseline}

\subsubsection{Construction and Theoretical Properties}

In this section, we compare the proposed MFCP methods with another distribution-free baseline, CMC-Bonf, which applies a Bonferroni correction to CMC to obtain a joint confidence region for all \(T\)-relevant missing entries.
Let \(\widehat C_{ij}(X_\obs; \alpha)\) denote a CMC interval for \((i, j) \in \mathcal I_{T, \mis}\) at miscoverage level \(\alpha\), obtained by applying Algorithm~1 with \(r = 1\).
The CMC-Bonf confidence interval for \(T(X)\) is then defined as \(\widehat C_T^{\rm bonf}(X_\obs) = \mathrm{Proj}_T(\mathcal R_T^{\rm bonf}(X_\obs))\), where
\begin{equation} \label{eqn:bonf-region}
\mathcal R_T^{\rm bonf}(X_\obs) := \left\{Z \in \mathbb R^{n \times m} : Z_\obs = X_\obs, \, Z_{ij} \in \widehat C_{ij}(X_\obs, \alpha/N_{T, \mis}), \,  \forall (i, j) \in \mathcal I_{T, \mis}\right\}.
\end{equation}
The following theorem provides the coverage guarantee for \(\widehat C_T^{\rm bonf}(X_\obs)\).

\begin{apxthm}[Coverage guarantee of $\widehat C_T^{\rm bonf}(X_\obs)$] \label{thm:bonf}
For $\mathcal R_T^{\rm bonf}(X_\obs)$ defined in \eqref{eqn:bonf-region}, we have
\[
\Pb\left(X \in \mathcal R_T^{\rm bonf}(X_\obs)\right) \ge 1 - \alpha - \Eb\left[N_{T, \mis} \Delta_{T, 1}\right],
\]
and thus
\[
\Pb\left(T(X) \in \widehat C_T^{\rm bonf}(X_\obs)\right) \ge 1 - \alpha - \Eb\left[N_{T, \mis} \Delta_{T, 1}\right].
\]
\end{apxthm}

\begin{proof}
For any $\alpha \in (0, 1)$, define the $T$-relevant average entrywise coverage as
\[
\widehat H_{T, 1}(X; \widehat C, \iobs, \alpha) := \frac{1}{N_{T, \mis}} \sum_{(i, j) \in \mathcal I_{T, \mis}} \mathbf 1\left\{X_{ij} \in \widehat C_{ij}(X_\obs; \alpha)\right\}.
\]
Then, we have
\begin{align*}
    \Pb\left(X \notin R_T^{\rm bonf}(X_\obs) \right)&= \Pb\left( \exists \, (i, j) \in \mathcal I_{T, \mis} \ \text{such that} \  X_{ij} \notin \widehat C_{ij}(X_\obs, \alpha/N_{T, \mis})\right) \\
    &= \Pb\left(1 - \widehat H_{T, 1}(X; \widehat C, \iobs, \alpha/N_{T, \mis}) \ge \frac{1}{N_{T, \mis}}\right) \\
    &= \Eb\left[\Pb\left(1 - \widehat H_{T, 1}(X; \widehat C, \iobs, \alpha/N_{T, \mis}) \ge \frac{1}{N_{T, \mis}} \Bigm| \itra, |\iobs|, \mathcal A_\cal \cup \{\mathcal S^*\} \right)\right] \\
    &\le \Eb\left[ N_{T, \mis} \left(\frac{\alpha}{N_{T, \mis}} + \Delta_{T, 1}\right) \right] = \alpha + \Eb\left[N_{T, \mis}\Delta_{T, 1}\right].
\end{align*}
This proves the theorem, where the inequality follows from conditional Markov's inequality and the conditional expectation bound established in the proof of Theorem~1.
\end{proof}

If the missingness mechanism is known to be homogeneous, $\Delta_{T, 1} = 0$, and thus Theorem~\ref{thm:bonf} provides the exact validity guarantee.
Under heterogeneous missingness, however, the guarantee includes the slack term $\Eb[N_{T, \mis}\Delta_{T, 1}]$.
Because this term is multiplied by $N_{T, \mis}$, it can become large when many $T$-relevant entries are missing, resulting in a loose coverage guarantee.

Moreover, CMC-Bonf has a limitation similar to that of MFCP-Full: it yields a meaningful confidence interval only when the missing fraction is small.
Since it uses the quantile level $\alpha/N_{T, \mis}$ in the CMC step, for the conformal threshold $\widehat q_{\mathcal S}$ to be finite, the test weight must satisfy $\widehat w_{\mathcal S} \le  \alpha/N_{T, \mis}$.
Specifically, in the homogeneous case with $\alpha = 0.1$ and $c = 0.5$,
\[
\begin{aligned}
\widehat w_{\mathcal S}
= \frac{1}{\ncal+1}
=
\frac{1}{\lfloor cN_{T,\obs}\rfloor+1}
\le
\frac{\alpha}{N_{T,\mis}}
&\iff
\left\lfloor \frac{N_{T,\obs}}{2}\right\rfloor+1
\ge
10N_{T,\mis}
\\
&\iff
\frac{N_{T,\obs}}{2}
\ge
10N_{T,\mis}-1
\\
&\iff
N_{T, \obs} \ge 20N_{T, \mis} - 2.
\end{aligned}
\]
Therefore, in our main experimental setup, where $|\mathcal I_T| = N_{T, \obs} + N_{T, \mis} = 500$, CMC-Bonf requires $N_{T, \mis} \le 23$ to yield a non-vacuous conformal region.

\subsubsection{Simulation Comparison with MFCP}

We compare the proposed MFCP methods with CMC-Bonf using the same setup as in the main experiments for \(T_{\rm mean}(X)\), under homogeneous missingness with \(p_{ij} \equiv 0.98\) and heterogeneous missingness with \(\tau = 4.0\), where CMC-Bonf yields non-vacuous confidence intervals. Note that, under moderate or larger missingness, CMC-Bonf coincides with the naive baseline (Bound), as demonstrated earlier.

Table~\ref{tab:bonf-comparison} compares CMC-Bonf with the MFCP methods.
Across all settings, CMC-Bonf attains \(100\%\) coverage, whereas the MFCP methods, particularly MFCP-Full-grad, achieve coverage close to the target level of \(90\%\).
Consistent with its substantial overcoverage, CMC-Bonf produces much longer intervals than MFCP-Full and intervals that are comparable to or longer than those of MFCP-Maj, even under small missing fractions.
Moreover, CMC-Bonf is applicable only when the missing fraction is small, whereas MFCP-Maj remains applicable more broadly.
Thus, MFCP provides a more effective and broadly applicable alternative to CMC-Bonf.

\begin{table*}[!htbp]
\vspace{4mm}
\centering
\small
\setlength{\tabcolsep}{5pt}
\begin{tabular}{@{}c|c|c|cc|cc@{}}
\toprule

\multirow[c]{2}{*}[-1.0ex]{\shortstack[c]{ALS\\rank}}
& \multirow[c]{2}{*}[-1.0ex]{Score}
& \multirow[c]{2}{*}[-1.0ex]{Method}
& \multicolumn{2}{c|}{\(p_{ij}\equiv 0.98\)}
& \multicolumn{2}{c}{\(\tau=4.0\)} \\

\cmidrule(r){4-5}
\cmidrule(l){6-7}

&
&
& Coverage (\%)
& Length
& Coverage (\%)
& Length \\

\midrule

Base
& \multicolumn{2}{c|}{Bound}
& $100.0 \pm 0.0$ & $0.844 \pm 0.240$
& $100.0 \pm 0.0$ & $0.763 \pm 0.252$ \\

\midrule

\multirow{8}{*}{20}
& \multicolumn{2}{c|}{ALS}
& $90.0 \pm 2.1$ & $0.009 \pm 0.001$
& $87.0 \pm 2.4$ & $0.009 \pm 0.002$ \\

\cmidrule(r){2-7}

& \multicolumn{2}{c|}{CMC-Bonf}
& $100.0 \pm 0.0$ & $0.075 \pm 0.032$
& $100.0 \pm 0.0$ & $0.068 \pm 0.041$ \\

\cmidrule(r){2-7}

& \multirow{2}{*}{\(\ell_2\)}
& Full
& $100.0 \pm 0.0$ & $0.029 \pm 0.010$
& $99.5 \pm 0.5$ & $0.073 \pm 0.218$ \\

&
& Maj
& $100.0 \pm 0.0$ & $0.063 \pm 0.047$
& $100.0 \pm 0.0$ & $0.078 \pm 0.112$ \\

\cmidrule(r){2-7}

& \multirow{2}{*}{grad}
& Full
& $\mathbf{93.5 \pm 1.7}$ & $\mathbf{0.011 \pm 0.003}$
& $\mathbf{87.5 \pm 2.3}$ & $\mathbf{0.059 \pm 0.221}$ \\

&
& Maj
& $99.5 \pm 0.5$ & $0.106 \pm 0.094$
& $100.0 \pm 0.0$ & $0.121 \pm 0.149$ \\

\cmidrule(r){2-7}

& \multirow{2}{*}{grad-\(\ell_2\)}
& Full
& $98.5 \pm 0.9$ & $0.015 \pm 0.005$
& $96.0 \pm 1.4$ & $0.062 \pm 0.221$ \\

&
& Maj
& $99.5 \pm 0.5$ & $0.051 \pm 0.046$
& $100.0 \pm 0.0$ & $0.068 \pm 0.113$ \\

\midrule

\multirow{8}{*}{40}
& \multicolumn{2}{c|}{ALS}
& $68.0 \pm 3.3$ & $0.009 \pm 0.001$
& $70.0 \pm 3.2$ & $0.008 \pm 0.001$ \\

\cmidrule(r){2-7}

& \multicolumn{2}{c|}{CMC-Bonf}
& $100.0 \pm 0.0$ & $0.449 \pm 0.346$
& $100.0 \pm 0.0$ & $0.384 \pm 0.311$ \\

\cmidrule(r){2-7}

& \multirow{2}{*}{\(\ell_2\)}
& Full
& $99.5 \pm 0.5$ & $0.163 \pm 0.134$
& $97.5 \pm 1.1$ & $0.179 \pm 0.232$ \\

&
& Maj
& $100.0 \pm 0.0$ & $0.251 \pm 0.187$
& $100.0 \pm 0.0$ & $0.250 \pm 0.210$ \\

\cmidrule(r){2-7}

& \multirow{2}{*}{grad}
& Full
& $\mathbf{89.0 \pm 2.2}$ & $\mathbf{0.063 \pm 0.051}$
& $\mathbf{92.5 \pm 1.9}$ & $\mathbf{0.102 \pm 0.218}$ \\

&
& Maj
& $100.0 \pm 0.0$ & $0.217 \pm 0.144$
& $100.0 \pm 0.0$ & $0.227 \pm 0.182$ \\

\cmidrule(r){2-7}

& \multirow{2}{*}{grad-\(\ell_2\)}
& Full
& $95.5 \pm 1.5$ & $0.085 \pm 0.070$
& $95.0 \pm 1.5$ & $0.118 \pm 0.219$ \\

&
& Maj
& $100.0 \pm 0.0$ & $0.180 \pm 0.135$
& $100.0 \pm 0.0$ & $0.189 \pm 0.171$ \\

\bottomrule
\end{tabular}

\caption{
Comparison of CMC-Bonf, ALS, and MFCP under a small missing fraction at \(\alpha=0.1\), based on 200 generated datasets.
Coverage  and length are based on the \texttt{midpoint} endpoint approximation and are reported as percentage coverage \((\pm\) binomial standard error\( )\) and mean length \((\pm\) standard deviation\( )\), respectively.
Bold entries indicate the method with the shortest mean length among CMC-Bonf and the six MFCP methods for each setting and hypothesized rank.
}
\label{tab:bonf-comparison}
\end{table*}

% ============================================================
% C. Implementation Details
% ============================================================
\section{Implementation Details}

\subsection{Matrix Completion Model}
\label{sec-matrix-completion}

As mentioned in the main text, we use alternating least squares (ALS) \citep{jain2013low} as the matrix completion model.
Let \(r_{\mathrm{ALS}}\) denote the hypothesized ALS rank.
ALS approximates \(X\) by \(\widehat X=PQ^\top\), where
\(P\in\mathbb R^{n\times r_{\mathrm{ALS}}}\) and
\(Q\in\mathbb R^{m\times r_{\mathrm{ALS}}}\), and alternately minimizes the reconstruction error over the training entries indexed by \(\itra\).
The detailed procedure is provided in Algorithm~\ref{alg:als-completion}.

In the simulations, we use prespecified hypothesized ranks to examine the effect of rank misspecification.
In practice, \(r_{\mathrm{ALS}}\) can instead be estimated by cross-validation within the training set \(\itra\), as described in Algorithm~\ref{alg:als-rank-selection}.
Importantly, the validity guarantees of MFCP do not require the estimated rank to equal the true rank.
Therefore, inaccurate rank estimation may affect interval efficiency through \(\widehat X\) and \(\widehat s\), but not validity, provided that rank selection uses only the training entries.

\begin{algorithm}[!h]
\caption{ALS Matrix Completion}
\label{alg:als-completion}
\textbf{Input}: Training entries \(X_{\itra}\), training indices \(\itra\), and hypothesized rank \(r_{\mathrm{ALS}}\).\\
\textbf{Output}: Completed matrix \(\widehat X\).
\begin{algorithmic}[1]
\STATE Construct a zero-filled matrix \(X^{(0)}\in\mathbb R^{n\times m}\) by setting \(X^{(0)}_{ij}=X_{ij}\) for \((i,j)\in\itra\) and \(X^{(0)}_{ij}=0\) otherwise, and initialize \(P^{(0)}\) using the leading \(r_{\mathrm{ALS}}\) left singular vectors of \(X^{(0)}\).
\FOR{\(t=0,\ldots,T_{\max}-1\)}
    \STATE
    \[
    Q^{(t+1)}
    \leftarrow
    \argmin_{Q\in\mathbb R^{m\times r_{\mathrm{ALS}}}}
    \sum_{(i,j)\in\itra}
    \left(X_{ij}-p_i^{(t)\top}q_j\right)^2.
    \]
    \STATE
    \[
    P^{(t+1)}
    \leftarrow
    \argmin_{P\in\mathbb R^{n\times r_{\mathrm{ALS}}}}
    \sum_{(i,j)\in\itra}
    \left(X_{ij}-p_i^\top q_j^{(t+1)}\right)^2.
    \]
\ENDFOR
\STATE \textbf{return} \(\widehat X=P^{(t+1)}Q^{(t+1)\top}\).
\end{algorithmic}
\end{algorithm}

\begin{algorithm}[!h]
\caption{Cross-Validated ALS Rank Selection}
\label{alg:als-rank-selection}
\textbf{Input}: Training entries \(X_{\itra}\), training indices \(\itra\), candidate ranks \(\mathcal R_{\mathrm{ALS}}\), and number of folds \(K\).\\
\textbf{Output}: Selected rank \(\widehat r_{\mathrm{ALS}}\) and completed matrix \(\widehat X\).
\begin{algorithmic}[1]
\STATE Partition \(\itra\) into \(K\) disjoint folds
\(\mathcal V_1,\ldots,\mathcal V_K\).
\FOR{\(r\in\mathcal R_{\mathrm{ALS}}\)}
    \FOR{\(k=1,\ldots,K\)}
        \STATE Apply Algorithm~\ref{alg:als-completion} with rank \(r\) to the entries indexed by \(\itra\setminus\mathcal V_k\), yielding \(\widehat X^{(-k,r)}\).
    \ENDFOR
    \STATE Compute
    \[
    \operatorname{CV}(r)
    =
    \frac{1}{|\itra|}
    \sum_{k=1}^K
    \sum_{(i,j)\in\mathcal V_k}
    \left(X_{ij}-\widehat X_{ij}^{(-k,r)}\right)^2.
    \]
\ENDFOR
\STATE Select
\[
\widehat r_{\mathrm{ALS}}
\in
\argmin_{r\in\mathcal R_{\mathrm{ALS}}}
\operatorname{CV}(r).
\]
\STATE Refit Algorithm~\ref{alg:als-completion} using all entries in \(X_{\itra}\) with rank \(\widehat r_{\mathrm{ALS}}\), yielding \(\widehat X\).
\STATE \textbf{return} \(\widehat r_{\mathrm{ALS}}\) and \(\widehat X\).
\end{algorithmic}
\end{algorithm}

\subsection{Observation-Probability Estimation}
\label{sec-observation-probability}

Under homogeneous missingness, we estimate the common observation probability by
\(\widehat p_{ij}\equiv \Nobs/(\Nobs+\Nmis)\).
Under heterogeneous missingness, when the missingness mechanism is known to follow the logistic model used in the main experiments, we estimate the observation probabilities using the additive row--column logistic model
\[
\operatorname{logit}(p_{ij})=\tau+\gamma_i+\delta_j,
\qquad
\sum_{i=1}^n\gamma_i=0,
\qquad
\sum_{j=1}^m\delta_j=0,
\]
where \(\tau\) is the intercept, \(\gamma_i\) and \(\delta_j\) are the row and column effects, respectively, and the constraints are imposed for identifiability.
Observation-probability estimation must account for the training--calibration split within \(\mathcal I_T\). Let \(B_{ij}:=\mathbf 1\{(i,j)\in\itra\}\) for \((i, j) \in [n] \times [m]\). In the actual procedure, the calibration entries are sampled without replacement, so exactly
\[
N_{T,\tra}
:=
N_{T,\obs} - N_\cal
=
N_{T,\obs}
-
r\left\lfloor\frac{cN_{T,\obs}}{r}\right\rfloor
\]
of the \(N_{T,\obs}\) observed \(T\)-relevant entries remain in the training set. Thus, the indicators \(B_{ij}\) within \(\mathcal I_T\) are not independent. Following \citet{liang2026structured}, we approximate this fixed-size sampling scheme by assuming that \(B_{ij}\mid A_{ij}=1\sim\operatorname{Bernoulli}(1-c)\). Marginally, this gives \(B_{ij}\sim\operatorname{Bernoulli}((1-c) p_{ij})\) for \((i, j) \in \mathcal I_T\).
Since all observed entries outside \(\mathcal I_T\) are used as training entries, \(B_{ij} = A_{ij}\) for \((i, j) \notin \mathcal I_T\).
Accordingly, \(B_{ij}\) is approximately distributed as
\[
B_{ij} \sim \begin{cases}
    \operatorname{Bernoulli}((1-c) p_{ij}), & (i, j) \in \mathcal I_T, \\
    \operatorname{Bernoulli}(p_{ij}), & (i, j) \notin \mathcal I_T.
\end{cases}
\]
Treating the indicators \(B_{ij}\) according to the working approximation above, their likelihood is
\begin{align}
L(\tau,\gamma,\delta)
={}&
\prod_{(i,j)\notin\mathcal I_T}
p_{ij}^{B_{ij}}
(1-p_{ij})^{1-B_{ij}}
\nonumber\\
&\times
\prod_{(i,j)\in\mathcal I_T}
\bigl\{(1-c)p_{ij}\bigr\}^{B_{ij}}
\bigl\{1-(1-c)p_{ij}\bigr\}^{1-B_{ij}},
\end{align}
where \(p_{ij}=\operatorname{expit}(\tau+\gamma_i+\delta_j)\).
Writing \(\eta_{ij}:=\tau+\gamma_i+\delta_j\), the corresponding log-likelihood is
\begin{align}
\ell(\tau,\gamma,\delta)
=& \, {(const)} \, + 
\sum_{(i,j)\notin\mathcal I_T}
\left[
B_{ij}\eta_{ij}
-
\log\{1+\exp(\eta_{ij})\}
\right]
\nonumber\\
&+
\sum_{(i,j)\in\mathcal I_T}
\left[
B_{ij}\eta_{ij}
+
(1-B_{ij})
\log\{1+c\exp(\eta_{ij})\}
-
\log\{1+\exp(\eta_{ij})\}
\right].
\end{align}
We estimate the parameters using a ridge-penalized maximum-likelihood estimator
\[
(\widehat\tau,\widehat\gamma,\widehat\delta)
=
\argmin_{\substack{
\tau,\gamma,\delta:\\
\sum_i\gamma_i=0,\ \sum_j\delta_j=0
}}
\left\{
-\ell(\tau,\gamma,\delta)
+
\lambda
\left(
\|\gamma\|_2^2+\|\delta\|_2^2
\right)
\right\},
\]
where \(\tau\) is not penalized and we use \(\lambda=1\) in practice for numerical stability. Optimization is performed using a gradient-based numerical optimization algorithm, and the final estimates are
\[
\widehat p_{ij}
=
\operatorname{expit}
\left(
\widehat\tau+\widehat\gamma_i+\widehat\delta_j
\right)
=
\frac{
\exp\left(
\widehat\tau+\widehat\gamma_i+\widehat\delta_j
\right)
}{
1+
\exp\left(
\widehat\tau+\widehat\gamma_i+\widehat\delta_j
\right)
}.
\]

Because the calibration entries are sampled without replacement, the likelihood above is a working approximation to the actual fixed-size training--calibration split. Nevertheless, the validity guarantee of MFCP is reduced only by the expected observation-probability estimation error term. Under correct specification of the logistic missingness model, this term is shown to be small both theoretically and empirically in Appendix~\ref{sec-prob-simul}.

\subsection{Model-Based ALS Baseline}

In this subsection, we describe the construction of the ALS method, which relies on the low-rank asymptotic theory of \citet{chen2019inference}.
ALS first derives the joint asymptotic distribution of the $T$-relevant missing entries and then uses it to construct an asymptotic confidence interval for $T(X)$.

\subsubsection{Joint Asymptotic Distribution of $\widehat X_{T, \mis} - X_{T, \mis}$}

Let $\widehat X \in \mathbb R^{n \times m}$ denote the matrix completed using $\itra$, and let $X^* = LF^\top \in \mathbb R^{n \times m}$ denote the true low-rank matrix used to generate $X = X^* + E$.
Writing the SVD of $X^*$ as $X^* = U^*\Sigma^*V^{*\top}$, we have $L = U^* (\Sigma^*)^{1/2}$ and $F = V^*(\Sigma^*)^{1/2}$.
Since \citet{chen2019inference} considers the square-matrix setting, we assume $n=m$ throughout this subsection.
In addition, they assume homogeneous missingness, with $A_{ij} \iid \mathrm{Bernoulli}(p)$.
By Theorem~1 of \citet{chen2019inference}, there exist
\begin{align*}
    Z_X^\top e_i &\iid \mathcal N\left(\mathbf 0, \frac{\sigma^2}{p}(\Sigma^*)^{-1}\right), \qquad i = 1, \dots, n, \\
    Z_Y^\top e_j &\iid \mathcal N\left(\mathbf 0, \frac{\sigma^2}{p}(\Sigma^*)^{-1}\right), \qquad j = 1, \dots, n,
\end{align*}
such that for any $i, j$,
\begin{equation*} 
    \widehat X_{ij} - X^*_{ij} \approx e_i^\top Z_X F^\top e_j + e_i^\top L Z_Y^\top e_j.
\end{equation*}
Moreover, by Remark~4 of \citet{chen2019inference}, for any given $i, j$, the two random vectors $Z_X^\top e_i$ and $Z_Y^\top e_j$ are nearly independent.
Combining these results, we obtain
\begin{align*}
&\operatorname{Cov}\left(\widehat X_{ij} - X^*_{ij}, \, \widehat X_{i'j'} - X^*_{i'j'} \right) \\
&\approx \operatorname{Cov}\left( (e_j^\top F) Z_X^\top e_i + (e_i^\top L) Z_Y^\top e_j, \, (e_{j'}^\top F) Z_X^\top e_{i'} + (e_{i'}^\top L) Z_Y^\top e_{j'} \right) \\
&\approx \frac{\sigma^2}{p} \left\{ e_j^\top F(\Sigma^*)^{-1}F^\top e_{j'} \cdot \mathbb I(i = i') + e_i^\top L (\Sigma^*)^{-1} L^\top e_{i'} \cdot \mathbb I(j = j')  \right\} \\
&= \frac{\sigma^2}{p} \left\{ e_j^\top V^*V^{* \top} e_{j'} \cdot \mathbb I(i = i') + e_i^\top U^*U^{* \top} e_{i'} \cdot \mathbb I(j = j')  \right\}.
\end{align*}
This characterizes the joint asymptotic distribution of $\widehat X_{T, \mis} - X^*_{T, \mis}$.
However, our objective is to obtain the joint asymptotic distribution of $\widehat X_{T, \mis} - X_{T, \mis}$.
Since $\widehat X$ is estimated using $\itra$, and the noise terms $E_{ij}$ in $\itra$ and $\itmis$ are independent, for $(i, j) \in \itmis$ we have $\widehat X_{ij} - X^*_{ij} \indep E_{ij}$.
Since $E_{ij} = X_{ij} - X^*_{ij}$, it follows that
\begin{align*}
\Omega_{(i,j),(i',j')} &:= \operatorname{Cov}\left(\widehat X_{ij} - X_{ij}, \widehat X_{i'j'} - X_{i'j'} \right) \\
&= \operatorname{Cov}\left(\widehat X_{ij} - X^*_{ij} - E_{ij}, \widehat X_{i'j'} - X^*_{i'j'} - E_{i'j'} \right) \\
&= \sigma^2 \mathbb I(i = i', j = j') + \operatorname{Cov}\left(\widehat X_{ij} - X^*_{ij}, \widehat X_{i'j'} - X^*_{i'j'} \right) \\
&\approx \sigma^2 \mathbb I(i = i', j = j') + \frac{\sigma^2}{p} \left\{ e_j^\top V^*V^{* \top} e_{j'} \cdot \mathbb I(i = i') + e_i^\top U^*U^{*\top} e_{i'} \cdot \mathbb I(j = j')  \right\}.
\end{align*}
This provides an expression for the joint asymptotic covariance $\Omega$ of $\widehat X_{T, \mis} - X_{T, \mis}$.
In practice, we estimate $\widehat p = N_\obs/(N_\obs + N_\mis)$ and estimate $U^*$ and $V^*$ by $\widehat U$ and $\widehat V$, respectively, where $\widehat X = \widehat U \widehat \Sigma \widehat V^\top$.
We also estimate the noise variance by
\[
\widehat \sigma^2 = \frac{1}{|\itra|} \sum_{(i, j) \in \itra} \left(X_{ij} - \widehat X_{ij}\right)^2.
\]

\subsubsection{Construction of the ALS Confidence Interval}

We next use the estimated asymptotic distribution $\mathcal N(0, \widehat \Omega)$ to construct the ALS confidence interval for $T(X)$.
We focus here on linear and quadratic functionals, including $T_{\rm mean}(X)$ and $T_{\rm var}(X)$ considered in the main experiments.
Define
\begin{equation} \label{eqn:als}
\Xi := \widehat X_{T, \mis} - X_{T, \mis} \overset{\cdot}{\sim} \mathcal N(0, \widehat \Omega ),
\end{equation}
and let $\widetilde X$ denote the imputed matrix with $\widetilde X_\obs = X_\obs$ and $\widetilde X_\mis = \widehat X_\mis$.
Moreover, let $g$ and $H$ denote the gradient and Hessian of $T(X)$ with respect to the entries in $\itmis$, evaluated at $\widetilde X$, respectively.
Then, for linear and quadratic functionals, it follows that
\[
T(\widetilde X) - T(X) = g^\top \Xi - \frac12 \Xi^\top H\Xi.
\]
Using \eqref{eqn:als}, we can explicitly characterize the asymptotic distribution of $T(\widetilde X) - T(X)$: it is normal for linear $T$ and generalized non-central chi-square for quadratic $T$.
We then compute $q_{\alpha/2}$ and $q_{1-\alpha/2}$, the $\alpha/2$ and $1-\alpha/2$ quantiles of this distribution, respectively, and define the ALS interval as
\[
\widehat C_T^{\rm ALS}(X_\obs) := \left[T(\widetilde X) - q_{1-\alpha/2}, \, T(\widetilde X) - q_{\alpha/2}\right].
\]

\subsection{Subset Sampling and Experimental Details}
\label{sec-experiment-setup}

\subsubsection{Subset Sampling}

As described in Section~4.3 of the main paper, we sample \(\nsub\) subsets \(\mathcal B_1, \dots, \mathcal B_{\nsub}\) such that
\[
\Pb(\mathcal B_\ell = \mathcal S \mid \iobs) = \frac{1}{|\amis|}, \quad \forall \ell = 1, \dots, \nsub, \ \forall \mathcal S \in \amis \quad \text{and} \quad \left|\bigcup_{\ell = 1}^{\nsub} \mathcal B_\ell\right| = \min\{N_{T, \mis}, \nsub r\}.
\]
We now provide a sampling procedure that satisfies these conditions. First, draw a uniformly random permutation \((\pi_1,\ldots,\pi_{N_{T, \mathrm{mis}}})\) of the elements of \(\itmis\).

\begin{enumerate}
    \item \textbf{(Disjoint regime).} \  If \(\nsub r\le N_{T, \mathrm{mis}}\), define
    \[
    \mathcal B_\ell
    =
    \left\{
    \pi_{(\ell-1)r+1},
    \ldots,
    \pi_{\ell r}
    \right\},
    \qquad \ell=1,\ldots,\nsub.
    \]
    Thus, the sampled subsets \(\mathcal B_1,\ldots,\mathcal B_{\nsub}\) are pairwise disjoint and marginally uniform over \(\amis\), and exactly \(\nsub r\) missing entries are included in the sampled subset family.
    
    \item \textbf{(Covering regime).} \ If \(\nsub r > N_{T, \mathrm{mis}}\), first assign every \(T\)-relevant missing entry to one of the \(\nsub\) subsets in a round-robin fashion by defining
    \[
    \mathcal B_\ell^{(0)}
    =
    \left\{
    \pi_t:
    1+\bigl((t-1)\bmod \nsub\bigr)=\ell
    \right\},
    \qquad \ell=1,\ldots,\nsub.
    \]
    This initial assignment guarantees that
    \[
    \bigcup_{\ell=1}^{\nsub}\mathcal B_\ell^{(0)}=\itmis
    \quad \text{and} \quad
    \left|\mathcal B_\ell^{(0)}\right| \le r,
    \quad \ell = 1, \dots, \nsub.
    \]
    For each \(\ell\), independently sample
    \(\mathcal C_\ell\subseteq\itmis\setminus\mathcal B_\ell^{(0)}\)
    uniformly without replacement, with
    \(\lvert\mathcal C_\ell\rvert=r-\lvert\mathcal B_\ell^{(0)}\rvert\), and define
    \(\mathcal B_\ell=\mathcal B_\ell^{(0)}\cup\mathcal C_\ell\).
    Consequently, \(\lvert\mathcal B_\ell\rvert=r\) for every \(\ell\), and
    \[
    \bigcup_{\ell=1}^{\nsub}\mathcal B_\ell=\itmis.
    \]
    To verify marginal uniformity, fix \(\ell\) and let
    \(k_\ell=\lvert\mathcal B_\ell^{(0)}\rvert\).
    Since \(\mathcal B_\ell^{(0)}\) consists of the elements occupying a fixed set of \(k_\ell\) positions in a uniformly random permutation of \(\itmis\), it is uniformly distributed over all \(k_\ell\)-element subsets of \(\itmis\).
    Hence, for every \(\mathcal S\in\amis\),
    \[
    \begin{aligned}
    \Pb(\mathcal B_\ell=\mathcal S\mid\iobs)
    &=
    \sum_{\substack{\mathcal S_0\subseteq\mathcal S\\
    |\mathcal S_0|=k_\ell}}
    \Pb\left(
    \mathcal B_\ell^{(0)}=\mathcal S_0
    \mid\iobs
    \right)
    \Pb\left(
    \mathcal C_\ell=\mathcal S\setminus\mathcal S_0
    \mid
    \mathcal B_\ell^{(0)}=\mathcal S_0,\iobs
    \right)
    \\
    &=
    \binom{r}{k_\ell}
    \frac{1}{\binom{N_{T,\mathrm{mis}}}{k_\ell}}
    \frac{1}{\binom{N_{T,\mathrm{mis}}-k_\ell}{r-k_\ell}}
    \\
    &=
    \frac{1}{\binom{N_{T,\mathrm{mis}}}{r}}
    =
    \frac{1}{|\amis|}.
    \end{aligned}
    \]
\end{enumerate}

\subsubsection{Experimental Details}

All projection problems were solved using Gurobi 13.0.2.
Each problem was allocated eight CPU threads, with
\texttt{MIPFocus}=3, \texttt{NumericFocus}=2, \texttt{OBBT}=2, and
\texttt{NonConvex}=2. All experiments were conducted on a server running Ubuntu 24.04 LTS, equipped with two Intel Xeon Gold 6530 processors with \(64\) physical CPU cores in total and approximately \(252\) GiB of memory.

\section{Extensions to More General Functionals}
\label{sec:functional-extensions}

\subsection{Regression-Based Functional} \label{sec:regression-based}

In this section, we apply the proposed MFCP framework to a regression-based functional.
As in the main experiments, we consider a setting with 500 \(T\)-relevant entries.
Because the regression-based functional depends on all entries of \(X\), we generate
\(X = uv^\top + E \in \mathbb R^{100 \times 5}\), so that all 500 entries of \(X\) are \(T\)-relevant.
Here, \(u \in \mathbb R^{100}\), \(v \in \mathbb R^5\), \(u_i, v_j \iid \mathcal N(0, 1)\), and \(E_{ij} \iid \mathcal N(0, 0.1^2)\).
We then clip the entries of \(X\) to \([-10, 10]\) and generate \(Y = X\beta + \epsilon\), where
\[
\beta = (1, 2, -1, 0, 0)^\top, \qquad \epsilon_i \iid \mathcal N(0, 0.1^2).
\]
We treat the generated \(X\) and \(Y\) as fixed and define the target functional as
\[
T_{\widehat \beta_1}(X) := (\widehat \beta(X))_1 = \left((X^\top X)^{-1} X^\top Y\right)_1,
\]
where \(Y\) is held fixed.
This functional is the first coefficient of the regression estimator computed from the complete matrix \(X\).
We consider the homogeneous settings \(p_{ij} \equiv 0.8\) and \(p_{ij} \equiv 0.98\).
Because constructing an ALS confidence interval for \(T_{\widehat \beta_1}(X)\) is not straightforward, we compare the MFCP methods only with Bound and CMC-Bonf.
For matrix completion, we use Algorithm~\ref{alg:als-rank-selection}, which selects the rank by 5-fold cross-validation rather than fixing a hypothesized rank in advance.
We use only the \(\ell_2\) and grad-\(\ell_2\) scores, which yield substantially more efficient intervals than the grad score for nonlinear functionals, and set $c = 0.4$ for sufficient training entries.

\begin{table*}[!htbp]
\vspace{2mm}
\centering
\resizebox{\textwidth}{!}{%
\begin{tabular}{@{}c|c|ccc|ccc|c@{}}
\toprule

\multirow{2}{*}{Score}
& \multirow{2}{*}{Method}
& \multicolumn{3}{c|}{Coverage}
& \multicolumn{3}{c|}{Length}
& \multirow{2}{*}{\shortstack{Projection\\runtime (s)}} \\

\cmidrule(r){3-5}
\cmidrule(r){6-8}

&
& \texttt{incumbent}
& \texttt{midpoint}
& \texttt{objbound}
& \texttt{incumbent}
& \texttt{midpoint}
& \texttt{objbound}
& \\

\midrule

\multirow{2}{*}{Base}
& Bound
& $1.00 \pm 0.00$
& $1.00 \pm 0.00$
& $1.00 \pm 0.00$
& $30.62 \pm 26.67$
& $31.32 \pm 27.26$
& $32.02 \pm 27.91$
& $600.074$ \\

& CMC-Bonf
& $1.00 \pm 0.00$
& $1.00 \pm 0.00$
& $1.00 \pm 0.00$
& $30.62 \pm 26.67$
& $31.32 \pm 27.26$
& $32.02 \pm 27.91$
& $600.074$ \\

\midrule

\multirow{2}{*}{\(\ell_2\)}
& MFCP-Full
& $1.00 \pm 0.00$
& $1.00 \pm 0.00$
& $1.00 \pm 0.00$
& $30.62 \pm 26.67$
& $31.32 \pm 27.26$
& $32.02 \pm 27.91$
& $600.074$ \\

& MFCP-Maj
& $0.90 \pm 0.03$
& $0.90 \pm 0.03$
& $0.90 \pm 0.03$
& $\mathbf{20.75 \pm 21.28}$
& $\mathbf{23.52 \pm 23.75}$
& $\mathbf{26.29 \pm 26.57}$
& $480.771$ \\

\midrule

\multirow{2}{*}{grad-\(\ell_2\)}
& MFCP-Full
& $1.00 \pm 0.00$
& $1.00 \pm 0.00$
& $1.00 \pm 0.00$
& $30.62 \pm 26.67$
& $31.32 \pm 27.26$
& $32.02 \pm 27.91$
& $600.074$ \\

& MFCP-Maj
& $0.88 \pm 0.03$
& $0.89 \pm 0.03$
& $0.89 \pm 0.03$
& $21.66 \pm 22.22$
& $24.16 \pm 24.57$
& $26.67 \pm 27.21$
& $476.358$ \\

\bottomrule
\end{tabular}%
}

\caption{
Empirical results for \(T_{\widehat \beta_1}(X)\) under homogeneous missingness with \(p_{ij}\equiv0.8\) at \(\alpha=0.1\), using the \texttt{300s+tol} rule and \(100\) independent generations.
Bold entries indicate the method with the shortest mean interval length among CMC-Bonf and the four MFCP methods for each endpoint approximation.
}
\label{tab:beta1-endpoint-comparison-p08}
\end{table*}

\begin{table*}[!htbp]
\centering
\resizebox{\textwidth}{!}{%
\begin{tabular}{@{}c|c|ccc|ccc|c@{}}
\toprule

\multirow{2}{*}{Score}
& \multirow{2}{*}{Method}
& \multicolumn{3}{c|}{Coverage}
& \multicolumn{3}{c|}{Length}
& \multirow{2}{*}{\shortstack{Projection\\runtime (s)}} \\

\cmidrule(r){3-5}
\cmidrule(r){6-8}

&
& \texttt{incumbent}
& \texttt{midpoint}
& \texttt{objbound}
& \texttt{incumbent}
& \texttt{midpoint}
& \texttt{objbound}
& \\

\midrule

\multirow{2}{*}{Base}
& Bound
& $1.00 \pm 0.00$
& $1.00 \pm 0.00$
& $1.00 \pm 0.00$
& $3.30 \pm 3.38$
& $3.86 \pm 3.88$
& $4.42 \pm 4.53$
& $546.126$ \\

& CMC-Bonf
& $1.00 \pm 0.00$
& $1.00 \pm 0.00$
& $1.00 \pm 0.00$
& $1.44 \pm 0.97$
& $1.53 \pm 1.07$
& $1.63 \pm 1.19$
& $331.915$ \\

\midrule

\multirow{2}{*}{\(\ell_2\)}
& MFCP-Full
& $0.93 \pm 0.03$
& $0.93 \pm 0.03$
& $0.93 \pm 0.03$
& $\mathbf{0.80 \pm 0.52}$
& $\mathbf{0.83 \pm 0.56}$
& $\mathbf{0.87 \pm 0.61}$
& $214.055$ \\

& MFCP-Maj
& $0.92 \pm 0.03$
& $0.92 \pm 0.03$
& $0.92 \pm 0.03$
& $1.04 \pm 0.68$
& $1.23 \pm 0.87$
& $1.43 \pm 1.08$
& $414.198$ \\

\midrule

\multirow{2}{*}{grad-\(\ell_2\)}
& MFCP-Full
& $0.93 \pm 0.03$
& $0.93 \pm 0.03$
& $0.93 \pm 0.03$
& $0.92 \pm 0.73$
& $0.98 \pm 0.79$
& $1.03 \pm 0.87$
& $246.835$ \\

& MFCP-Maj
& $0.85 \pm 0.04$
& $0.85 \pm 0.04$
& $0.85 \pm 0.04$
& $1.16 \pm 0.92$
& $1.39 \pm 1.16$
& $1.62 \pm 1.42$
& $435.331$ \\

\bottomrule
\end{tabular}%
}

\caption{
Empirical results for \(T_{\widehat \beta_1}(X)\) under homogeneous missingness with \(p_{ij}\equiv0.98\) at \(\alpha=0.1\), using the \texttt{300s+tol} rule and \(100\) independent generations.
Bold entries indicate the method with the shortest mean interval length among CMC-Bonf and the four MFCP methods for each endpoint approximation.
}
\label{tab:beta1-endpoint-comparison-p098}
\end{table*}

Table~\ref{tab:beta1-endpoint-comparison-p08} shows that projection is computationally challenging under moderate missingness.
The substantial differences between the \texttt{incumbent} and \texttt{objbound} interval lengths indicate large optimization gaps, while the projection runtimes are close to the combined lower- and upper-endpoint time limit of \(600\) seconds.
Under the small missing fraction in Table~\ref{tab:beta1-endpoint-comparison-p098}, projection is comparatively more tractable.
The \(\ell_2\) score performs better than the grad-\(\ell_2\) score, with MFCP-Full producing the shortest intervals, followed by MFCP-Maj and then CMC-Bonf.
Nevertheless, optimization for MFCP-Maj remains challenging, as reflected by the noticeable differences between its \texttt{incumbent} and \texttt{objbound} interval lengths.

\subsection{Spectral Functional}

% 3 choices 같이 보고. 0.8일 때는 당연히 Maj만 된다. 근데 최적화가 거의 안된다. 0.98일 때는 midpoint만 보면 bonferroni가 제일 짧은데, Full이랑 Maj 모두 최적화가 거의 안 되어 그런 결과인 거 같다. incumbent 길이는 bonf보다 짧다. 그래서 spectral functional의 경우 다른 optimizer를 이용하는 게...  coverage는 ok (이건 종료 끝)

We also apply MFCP to the spectral functional given by the maximum singular value,
\[
T_{\sigma_{\max}}(X) := \sigma_{\max}(X).
\]
The experimental setup is identical to that in Appendix~\ref{sec:regression-based}.

\begin{table*}[!htbp]
\vspace{2mm}
\centering
\resizebox{\textwidth}{!}{%
\begin{tabular}{@{}c|c|ccc|ccc|c@{}}
\toprule

\multirow{2}{*}{Score}
& \multirow{2}{*}{Method}
& \multicolumn{3}{c|}{Coverage}
& \multicolumn{3}{c|}{Length}
& \multirow{2}{*}{\shortstack{Projection\\runtime (s)}} \\

\cmidrule(r){3-5}
\cmidrule(r){6-8}

&
& \texttt{incumbent}
& \texttt{midpoint}
& \texttt{objbound}
& \texttt{incumbent}
& \texttt{midpoint}
& \texttt{objbound}
& \\

\midrule

\multirow{2}{*}{Base}
& Bound
& $1.00 \pm 0.00$
& $1.00 \pm 0.00$
& $1.00 \pm 0.00$
& $53.96 \pm 5.11$
& $54.00 \pm 5.21$
& $54.04 \pm 5.31$
& $112.188$ \\

& CMC-Bonf
& $1.00 \pm 0.00$
& $1.00 \pm 0.00$
& $1.00 \pm 0.00$
& $53.96 \pm 5.11$
& $54.00 \pm 5.21$
& $54.04 \pm 5.31$
& $112.188$ \\

\midrule

\multirow{2}{*}{\(\ell_2\)}
& MFCP-Full
& $1.00 \pm 0.00$
& $1.00 \pm 0.00$
& $1.00 \pm 0.00$
& $53.96 \pm 5.11$
& $54.00 \pm 5.21$
& $\mathbf{54.04 \pm 5.31}$
& $112.188$ \\

& MFCP-Maj
& $0.80 \pm 0.04$
& $0.94 \pm 0.02$
& $0.94 \pm 0.02$
& $\mathbf{19.16 \pm 9.46}$
& $\mathbf{39.52 \pm 20.74}$
& $59.89 \pm 34.13$
& $494.373$ \\

\midrule

\multirow{2}{*}{grad-\(\ell_2\)}
& MFCP-Full
& $1.00 \pm 0.00$
& $1.00 \pm 0.00$
& $1.00 \pm 0.00$
& $53.96 \pm 5.11$
& $54.00 \pm 5.21$
& $\mathbf{54.04 \pm 5.31}$
& $112.188$ \\

& MFCP-Maj
& $0.80 \pm 0.04$
& $0.96 \pm 0.02$
& $0.96 \pm 0.02$
& $19.38 \pm 9.45$
& $40.10 \pm 20.27$
& $60.82 \pm 33.53$
& $503.498$ \\

\bottomrule
\end{tabular}%
}

\caption{
Empirical results for \(T_{\sigma_{\max}}(X)\) under homogeneous missingness with \(p_{ij}\equiv0.8\) at \(\alpha=0.1\), using the \texttt{300s+tol} rule and \(100\) independent generations.
Bold entries indicate the method with the shortest mean interval length among CMC-Bonf and the four MFCP methods for each endpoint approximation.
}
\label{tab:sigma-max-endpoint-comparison-p08}
\end{table*}

\begin{table*}[!htbp]
\centering
\resizebox{\textwidth}{!}{%
\begin{tabular}{@{}c|c|ccc|ccc|c@{}}
\toprule

\multirow{2}{*}{Score}
& \multirow{2}{*}{Method}
& \multicolumn{3}{c|}{Coverage}
& \multicolumn{3}{c|}{Length}
& \multirow{2}{*}{\shortstack{Projection\\runtime (s)}} \\

\cmidrule(r){3-5}
\cmidrule(r){6-8}

&
& \texttt{incumbent}
& \texttt{midpoint}
& \texttt{objbound}
& \texttt{incumbent}
& \texttt{midpoint}
& \texttt{objbound}
& \\

\midrule

\multirow{2}{*}{Base}
& Bound
& $1.00 \pm 0.00$
& $1.00 \pm 0.00$
& $1.00 \pm 0.00$
& $8.58 \pm 3.50$
& $8.58 \pm 3.50$
& $8.58 \pm 3.50$
& $6.297$ \\

& CMC-Bonf
& $1.00 \pm 0.00$
& $1.00 \pm 0.00$
& $1.00 \pm 0.00$
& $0.89 \pm 0.67$
& $\mathbf{0.89 \pm 0.67}$
& $\mathbf{0.89 \pm 0.67}$
& $3.676$ \\

\midrule

\multirow{2}{*}{\(\ell_2\)}
& MFCP-Full
& $0.93 \pm 0.03$
& $0.94 \pm 0.02$
& $0.94 \pm 0.02$
& $0.31 \pm 0.28$
& $1.84 \pm 3.44$
& $3.37 \pm 6.93$
& $5.007$ \\

& MFCP-Maj
& $0.85 \pm 0.04$
& $0.88 \pm 0.03$
& $0.88 \pm 0.03$
& $0.88 \pm 1.01$
& $1.49 \pm 2.51$
& $2.10 \pm 4.60$
& $135.733$ \\

\midrule

\multirow{2}{*}{grad-\(\ell_2\)}
& MFCP-Full
& $0.92 \pm 0.03$
& $0.93 \pm 0.03$
& $0.93 \pm 0.03$
& $\mathbf{0.23 \pm 0.22}$
& $1.76 \pm 3.50$
& $3.29 \pm 7.00$
& $14.050$ \\

& MFCP-Maj
& $0.84 \pm 0.04$
& $0.88 \pm 0.03$
& $0.88 \pm 0.03$
& $0.77 \pm 0.95$
& $1.42 \pm 2.58$
& $2.07 \pm 4.67$
& $175.827$ \\

\bottomrule
\end{tabular}%
}

\caption{
Empirical results for \(T_{\sigma_{\max}}(X)\) under homogeneous missingness with \(p_{ij}\equiv0.98\) at \(\alpha=0.1\), using the \texttt{300s+tol} rule and \(100\) independent generations.
Bold entries indicate the method with the shortest mean interval length among CMC-Bonf and the four MFCP methods for each endpoint approximation.
}
\label{tab:sigma-max-endpoint-comparison-p098}
\end{table*}

As in Appendix~\ref{sec:regression-based}, Table~\ref{tab:sigma-max-endpoint-comparison-p08} shows that projection is difficult under moderate missingness.
In Table~\ref{tab:sigma-max-endpoint-comparison-p098}, CMC-Bonf produces the shortest intervals when the \texttt{midpoint} or \texttt{objbound} endpoints are used, whereas MFCP-Full yields substantially shorter intervals under the \texttt{incumbent} approximation.
This is likely due to the difficulty of optimizing MFCP-Full for \(T_{\sigma_{\max}}(X)\), which prevents the solver from fully closing the gap between the incumbent solutions and the certified bounds.

Overall, these results indicate that, for complex functionals such as \(T_{\widehat \beta_1}(X)\) and \(T_{\sigma_{\max}}(X)\), the difficulty of the projection optimization can limit the practical applicability of MFCP.
However, this limitation could be overcome with more effective optimization algorithms.

\subsection{Vector-Valued Functional}

In this section, we extend the proposed MFCP framework to a vector-valued functional \(\mathbf T(X) \in \mathbb R^k\).
The only modification arises in the projection step: instead of a confidence interval, we must specify the geometry of a confidence region, such as a hyperrectangle or an \(\ell_2\)-ball.
Here, we use an \(\ell_2\)-ball centered at the plug-in estimate \(\mathbf T(\widetilde X)\), where \(\widetilde X\) is the imputed matrix satisfying \(\widetilde X_\obs = X_\obs\) and \(\widetilde X_\mis = \widehat X_\mis\).
Specifically, we construct
\[
\widehat C_{\mathbf T}(X_\obs)
=
\left\{
\mathbf t\in\mathbb R^k:
\left\lVert
\mathbf t-\mathbf T(\widetilde X)
\right\rVert_2
\le q_{\mathbf T}
\right\},
\]
where \(q_{\mathbf T}\) denotes the radius of the confidence region.
Given the joint confidence region \(\mathcal R_{\mathbf T}(X_\obs)\) for \(X_{\mathbf T, \mis}\), the radius is obtained by projection as
\[
q_{\mathbf T} = \sup_{Z \in \mathcal R_{\mathbf T}(X_\obs)} \left\|\mathbf T(Z) - \mathbf T(\widetilde X)\right\|_2.
\]
In this simulation, we consider
\[
\mathbf T(X) = \left(T_{\rm mean}(X), T_{\rm var}(X)\right)^\top \in \mathbb R^2,
\]
where \(T_{\rm mean}(X)\) and \(T_{\rm var}(X)\) are the group-difference functionals used in the main experiments.
We use the same homogeneous settings, and evaluate MFCP-Full and MFCP-Maj with the \(\ell_\infty\) and \(\ell_2\) scores, since the grad and grad-\(\ell_2\) scores are not defined for vector-valued functionals.
We use the \texttt{60s} rule for \(p_{ij} \equiv 0.98\) and the \texttt{300s+tol} rule for \(p_{ij} \equiv 0.8\).

\begin{table*}[!htbp]
\centering
\resizebox{\textwidth}{!}{%
\begin{tabular}{@{}c|c|c|ccc|ccc|c@{}}
\toprule

\multirow{2}{*}{\shortstack{ALS\\rank}}
& \multirow{2}{*}{Score}
& \multirow{2}{*}{Method}
& \multicolumn{3}{c|}{Coverage}
& \multicolumn{3}{c|}{Radius}
& \multirow{2}{*}{\shortstack{Projection\\runtime (s)}} \\

\cmidrule(r){4-6}
\cmidrule(r){7-9}

&
&
& \texttt{incumbent}
& \texttt{midpoint}
& \texttt{objbound}
& \texttt{incumbent}
& \texttt{midpoint}
& \texttt{objbound}
& \\

\midrule

Base
& \multicolumn{2}{c|}{Bound}
& $1.00 \pm 0.00$
& $1.00 \pm 0.00$
& $1.00 \pm 0.00$
& $21.594 \pm 2.225$
& $21.595 \pm 2.225$
& $21.596 \pm 2.225$
& $27.635$ \\

\midrule

\multirow{5}{*}{20}
& \multicolumn{2}{c|}{CMC-Bonf}
& $1.00 \pm 0.00$
& $1.00 \pm 0.00$
& $1.00 \pm 0.00$
& $21.250 \pm 1.991$
& $21.251 \pm 1.991$
& $21.252 \pm 1.991$
& $32.070$ \\

\cmidrule(r){2-10}

& \multirow{2}{*}{$\ell_\infty$}
& MFCP-Full
& $1.00 \pm 0.00$
& $1.00 \pm 0.00$
& $1.00 \pm 0.00$
& $21.250 \pm 1.991$
& $21.251 \pm 1.991$
& $21.252 \pm 1.991$
& $31.653$ \\

&
& MFCP-Maj
& $1.00 \pm 0.00$
& $1.00 \pm 0.00$
& $1.00 \pm 0.00$
& $6.188 \pm 2.198$
& $\mathbf{6.207 \pm 2.222}$
& $\mathbf{6.226 \pm 2.252}$
& $67.793$ \\

\cmidrule(r){2-10}

& \multirow{2}{*}{\(\ell_2\)}
& MFCP-Full
& $1.00 \pm 0.00$
& $1.00 \pm 0.00$
& $1.00 \pm 0.00$
& $21.250 \pm 1.991$
& $21.251 \pm 1.991$
& $21.252 \pm 1.991$
& $31.640$ \\

&
& MFCP-Maj
& $1.00 \pm 0.00$
& $1.00 \pm 0.00$
& $1.00 \pm 0.00$
& $\mathbf{4.360 \pm 1.937}$
& $6.413 \pm 3.387$
& $8.466 \pm 4.946$
& $289.188$ \\

\midrule

\multirow{5}{*}{40}
& \multicolumn{2}{c|}{CMC-Bonf}
& $1.00 \pm 0.00$
& $1.00 \pm 0.00$
& $1.00 \pm 0.00$
& $21.237 \pm 1.981$
& $21.238 \pm 1.981$
& $21.239 \pm 1.981$
& $31.267$ \\

\cmidrule(r){2-10}

& \multirow{2}{*}{$\ell_\infty$}
& MFCP-Full
& $1.00 \pm 0.00$
& $1.00 \pm 0.00$
& $1.00 \pm 0.00$
& $21.229 \pm 2.007$
& $21.230 \pm 2.007$
& $21.231 \pm 2.007$
& $33.215$ \\

&
& MFCP-Maj
& $1.00 \pm 0.00$
& $1.00 \pm 0.00$
& $1.00 \pm 0.00$
& $14.550 \pm 5.948$
& $14.570 \pm 5.933$
& $14.591 \pm 5.924$
& $77.103$ \\

\cmidrule(r){2-10}

& \multirow{2}{*}{\(\ell_2\)}
& MFCP-Full
& $1.00 \pm 0.00$
& $1.00 \pm 0.00$
& $1.00 \pm 0.00$
& $21.229 \pm 2.007$
& $21.230 \pm 2.007$
& $21.231 \pm 2.007$
& $33.229$ \\

&
& MFCP-Maj
& $1.00 \pm 0.00$
& $1.00 \pm 0.00$
& $1.00 \pm 0.00$
& $\mathbf{8.977 \pm 4.448}$
& $\mathbf{10.822 \pm 4.897}$
& $\mathbf{12.666 \pm 5.819}$
& $292.477$ \\

\bottomrule
\end{tabular}%
}

\caption{
Empirical results for \(\mathbf T(X)\) under homogeneous missingness with \(p_{ij}\equiv0.8\) at \(\alpha=0.1\), using the \texttt{300s+tol} rule.
Bold entries indicate the method with the smallest mean radius among CMC-Bonf and the four MFCP methods for each approximation and hypothesized rank.
}
\label{tab:vector-valued-endpoint-comparison-p08}
\end{table*}

\begin{table*}[!htbp]
\centering
\resizebox{\textwidth}{!}{%
\begin{tabular}{@{}c|c|c|ccc|ccc|c@{}}
\toprule

\multirow{2}{*}{\shortstack{ALS\\rank}}
& \multirow{2}{*}{Score}
& \multirow{2}{*}{Method}
& \multicolumn{3}{c|}{Coverage}
& \multicolumn{3}{c|}{Radius}
& \multirow{2}{*}{\shortstack{Projection\\runtime (s)}} \\

\cmidrule(r){4-6}
\cmidrule(r){7-9}

&
&
& \texttt{incumbent}
& \texttt{midpoint}
& \texttt{objbound}
& \texttt{incumbent}
& \texttt{midpoint}
& \texttt{objbound}
& \\

\midrule

Base
& \multicolumn{2}{c|}{Bound}
& $1.00 \pm 0.00$
& $1.00 \pm 0.00$
& $1.00 \pm 0.00$
& $2.500 \pm 0.879$
& $2.500 \pm 0.879$
& $2.500 \pm 0.879$
& $1.878$ \\

\midrule

\multirow{5}{*}{20}
& \multicolumn{2}{c|}{CMC-Bonf}
& $1.00 \pm 0.00$
& $1.00 \pm 0.00$
& $1.00 \pm 0.00$
& $0.235 \pm 0.124$
& $0.235 \pm 0.124$
& $0.235 \pm 0.124$
& $0.048$ \\

\cmidrule(r){2-10}

& \multirow{2}{*}{$\ell_\infty$}
& MFCP-Full
& $1.00 \pm 0.00$
& $1.00 \pm 0.00$
& $1.00 \pm 0.00$
& $0.228 \pm 0.124$
& $0.228 \pm 0.124$
& $0.228 \pm 0.124$
& $0.048$ \\

&
& MFCP-Maj
& $1.00 \pm 0.00$
& $1.00 \pm 0.00$
& $1.00 \pm 0.00$
& $0.272 \pm 0.150$
& $0.272 \pm 0.150$
& $0.272 \pm 0.150$
& $0.377$ \\

\cmidrule(r){2-10}

& \multirow{2}{*}{\(\ell_2\)}
& MFCP-Full
& $0.98 \pm 0.01$
& $0.98 \pm 0.01$
& $0.98 \pm 0.01$
& $\mathbf{0.110 \pm 0.048}$
& $\mathbf{0.111 \pm 0.048}$
& $\mathbf{0.111 \pm 0.049}$
& $35.260$ \\

&
& MFCP-Maj
& $1.00 \pm 0.00$
& $1.00 \pm 0.00$
& $1.00 \pm 0.00$
& $0.130 \pm 0.059$
& $0.144 \pm 0.071$
& $0.158 \pm 0.090$
& $43.769$ \\

\midrule

\multirow{5}{*}{40}
& \multicolumn{2}{c|}{CMC-Bonf}
& $1.00 \pm 0.00$
& $1.00 \pm 0.00$
& $1.00 \pm 0.00$
& $0.941 \pm 0.954$
& $0.941 \pm 0.954$
& $0.941 \pm 0.954$
& $0.122$ \\

\cmidrule(r){2-10}

& \multirow{2}{*}{$\ell_\infty$}
& MFCP-Full
& $1.00 \pm 0.00$
& $1.00 \pm 0.00$
& $1.00 \pm 0.00$
& $0.840 \pm 0.869$
& $0.840 \pm 0.869$
& $0.840 \pm 0.869$
& $0.103$ \\

&
& MFCP-Maj
& $1.00 \pm 0.00$
& $1.00 \pm 0.00$
& $1.00 \pm 0.00$
& $1.251 \pm 1.090$
& $1.251 \pm 1.090$
& $1.251 \pm 1.090$
& $0.693$ \\

\cmidrule(r){2-10}

& \multirow{2}{*}{\(\ell_2\)}
& MFCP-Full
& $1.00 \pm 0.00$
& $1.00 \pm 0.00$
& $1.00 \pm 0.00$
& $\mathbf{0.365 \pm 0.386}$
& $\mathbf{0.366 \pm 0.388}$
& $\mathbf{0.368 \pm 0.390}$
& $37.571$ \\

&
& MFCP-Maj
& $1.00 \pm 0.00$
& $1.00 \pm 0.00$
& $1.00 \pm 0.00$
& $0.660 \pm 0.654$
& $0.676 \pm 0.657$
& $0.693 \pm 0.662$
& $36.334$ \\

\bottomrule
\end{tabular}%
}

\caption{
Empirical results for \(\mathbf T(X)\) under homogeneous missingness with \(p_{ij}\equiv0.98\) at \(\alpha=0.1\), using the \texttt{60s} rule.
Bold entries indicate the method with the smallest mean radius among CMC-Bonf and the four MFCP methods for each approximation and hypothesized rank.
}
\label{tab:vector-valued-endpoint-comparison-p098}
\end{table*}

Tables~\ref{tab:vector-valued-endpoint-comparison-p08} and~\ref{tab:vector-valued-endpoint-comparison-p098} show a different pattern from that observed for the more complex nonlinear functionals.
When \(p_{ij}\equiv0.8\), the MFCP-Maj projection problems are solved comparatively well and yield substantially shorter regions than Bound.
In particular, MFCP-Maj reduces the mean radius considerably, although the differences among the \texttt{incumbent}, \texttt{midpoint}, and \texttt{objbound} radii are more pronounced for the \(\ell_2\) score, reflecting the remaining optimization gaps.
Under small missingness with \(p_{ij}\equiv0.98\), MFCP-Full with the \(\ell_2\) score yields markedly shorter regions than CMC-Bonf.
For example, at hypothesized ranks \(20\) and \(40\), its mean \texttt{midpoint} radii are \(0.111\) and \(0.366\), compared with \(0.235\) and \(0.941\) for CMC-Bonf, respectively.
Across both missingness levels and both hypothesized ranks, the \(\ell_2\) score generally produces substantially shorter regions than the $\ell_\infty$ score.

\end{document}